\pdfoutput=1
\documentclass[11pt, oneside]{amsart}

\usepackage{tabularx,array,adjustbox}
\newcolumntype{Y}{>{\centering\arraybackslash}X}

\usepackage[letterpaper,top=2.1cm, bottom=2.1cm, left=1.8cm, right=1.8cm]{geometry}

\usepackage[utf8]{inputenc}
\usepackage[T1]{fontenc}
\usepackage[english]{babel}
\usepackage[foot]{amsaddr}

\usepackage[dvipsnames]{xcolor} %

\usepackage[colorlinks]{hyperref}
\hypersetup{
  linkcolor=blue,
  citecolor=blue,
  urlcolor=blue!50!black
}

\usepackage{xurl}
\usepackage{amssymb}
\usepackage{amsmath}
\usepackage{stackengine}
\usepackage{amsfonts}
\usepackage{amsthm}
\usepackage{mathtools}
\usepackage{mathrsfs}
\usepackage[thinc]{esdiff}

\usepackage{graphicx}
\usepackage{overpic}
\usepackage{caption, subcaption}
\usepackage{placeins}

\usepackage{enumerate}
\usepackage{enumitem}
\usepackage[normalem]{ulem}

\usepackage{latexsym}
\usepackage{bm}
\usepackage{bbm}
\usepackage{soul}

\usepackage{empheq}
\usepackage{dirtytalk}
\usepackage[symbol]{footmisc}
\usepackage{csquotes}
\usepackage[makeroom]{cancel}
\usepackage{cleveref}

\definecolor{lime}{RGB}{89,223,0}
\definecolor{celestino}{RGB}{102,178,255}
\definecolor{bordeaux}{RGB}{140,0,0}

\newcommand{\hide}[1]{}

\makeatletter
\newcommand{\vastt}{\bBigg@{3}}
\newcommand{\vast}{\bBigg@{3.3}}
\newcommand{\Vast}{\bBigg@{4}}
\makeatother

\def\cH{\mathscr H}

\def\cU{\mathcal{U}}
\def\cD{\mathcal{D}}

\def\bu{\boldsymbol{u}}
\def\bv{\boldsymbol{v}}

\DeclareMathOperator{\Id}{Id}

\newcommand{\E}{\mathbb{E}}
\newcommand{\R}{\mathbb{R}}

\newcommand{\eps}{\varepsilon}

\newcommand{\Kop}{\boldsymbol{K}_\alpha}

\newcommand{\Kadj}{\boldsymbol{K}_\alpha^{*}}

\usepackage{commath}

\newcommand*{\crosssymbol}{%
    \text{%
      \raise 1ex\hbox{%
        \rlap{\vrule height.2pt depth.2pt width .75ex}%
        \hbox to .75ex{\hss\vrule height .5ex depth 1ex\hss}%
      }%
    }%
}
\newcommand*{\crossupsidedown}{%
    \text{%
      \raise .5ex\hbox{%
        \rlap{\vrule height.2pt depth.2pt width .75ex}%
        \hbox to .75ex{\hss\vrule height 1ex depth .5ex\hss}%
      }%
    }%
}

\def\ignore#1{}

\theoremstyle{plain}
\newtheorem{theorem}{Theorem}[section]
\newtheorem{proposition}[theorem]{Proposition}
\newtheorem{lemma}[theorem]{Lemma}
\newtheorem{corollary}[theorem]{Corollary}

\theoremstyle{definition}
\newtheorem{definition}[theorem]{Definition}

\newtheorem{remark}[theorem]{Remark}

\theoremstyle{definition}

\numberwithin{equation}{section}

\title[Power-Law Execution Games]{Optimal Execution Games with Power-Law Transient Impact}

\author{Steven Campbell}
\address[SC]{Department of Statistics, Columbia University, New York, NY, USA}
\email{sc5314@columbia.edu}
\thanks{S. Campbell was supported by an NSERC Postdoctoral Fellowship (PDF‑599675-2025) and a CDFT Research Grant.}

\author{Marcel Nutz}
\address[MN]{Departments of Statistics and Mathematics, Columbia University, New York, NY, USA}
\email{mnutz@columbia.edu}
\thanks{M. Nutz was supported by NSF Grants DMS-2606731, DMS-2407074 and a CDFT Research Grant.}

\author{Alessandro Prosperi}
\address[AP]{Department of Statistics, Columbia University, New York, NY, USA}
\email{alessandro.prosperi@columbia.edu}


\date{\today}

\begin{document}

\begin{abstract}
We study $N$-player optimal execution games with transient price impact generated by the power-law kernel $K_\alpha(t)=t^{-\alpha}$, $\alpha\in(0,1)$. In contrast to bounded-kernel models like Obizhaeva--Wang, the power singularity induces an admissible class that rules out block trades endogenously. For $N\ge2$ risk-neutral traders with arbitrary initial inventories, we derive in closed form the unique Nash equilibrium, without imposing additional regularizing trading costs. This contrasts with previous nonexistence results for the unregularized Obizhaeva--Wang model. We then compare two regularizations that coincide for a single trader but give rise to different trading incentives in the $N$-player game. The first imposes a quadratic instantaneous cost on each trader's own trading rate. The second adds a Dirac mass to the impact kernel, which is equivalent to an instantaneous price impact and thus makes the common execution price depend on the current average trading rate. We show that both regularizations recover the unregularized equilibrium as the regularization parameter tends to zero and that the additional costs vanish for every trader. Moreover, equilibrium inventories converge uniformly and trading rates converge strongly in a suitable ``energy norm,'' even when the limiting rates fail to be square-integrable. Finally, we exhibit a surprising relation between the two regularized equilibria through a parameter rescaling for the average and deviation components and analyze their relationship with the limit. %
\end{abstract}

\maketitle

\section{Introduction}\label{sec:introduction}

Transaction costs are a central consideration for institutional investors. For large equity orders, \emph{price impact} often accounts for the lion's share of these costs. That is to say, buy orders tend to raise the price of an asset while sell orders tend to lower it, and this results in less favourable execution prices. Following~\cite{almgren.chriss.01}, price impact is commonly modeled in reduced form by specifying how a trade affects the price. In a limit order market, part of the price change induced by a trade is typically reversed as new limit orders replenish the order book, a phenomenon known as \emph{market resilience}. Models of \emph{transient} price impact account for the dissipation of this effect over time. In these models investors are incentivised to reduce execution costs by splitting large orders into smaller trades as this allows the liquidity to recover between successive trades~\cite{GatheralSchied.13}. The classical problem of \emph{optimal execution} is to determine how best to spread these trades over a given time interval.  

A central question in transient price impact modeling is how much of the impact of previous trades is felt by those that follow. The way in which this price impact dissipates over time is described by a \emph{decay kernel}. One particularly tractable specification is the Obizhaeva--Wang model~\cite{ObizhaevaWang.13}, which assumes exponential decay. In this paper, we study price impact that decays according to a power law. This alternate specification is motivated by two empirical observations. Namely, order flow exhibits long-range dependence, whereas successive price changes are nearly uncorrelated. As shown in~\cite{BouchaudGefenPottersWyart.04}, a suitable choice of power-law decay for the impact of individual trades can reconcile these two observations.  Economically, a natural explanation for the persistence of order flow is precisely the presence of order splitting since the tendency to break up individual large orders gives rise to sequences of trades in the same direction~\cite{BouchaudFarmerLillo.09}. 

Markets are governed by trader interactions, and so this work considers an \emph{optimal execution game} in which $N\ge2$ risk-neutral traders must liquidate their positions in the same asset over a common time horizon. Here, the traders interact through the execution price, which depends on their average order flow. In a setting with multiple traders, the single-trader optimal execution problem naturally extends to the search for a \emph{Nash equilibrium}. For early work on such strategic interactions, see~\cite{CarlinLoboViswanathan.07,PedersenBrunnermeier.05,Schoneborn.08,SchonebornSchied.09}.

When there is a single risk-neutral trader, a unique optimal liquidation strategy exists under both exponential and power-law decay kernels~\cite[Theorems~2.20 and~2.24]{GatheralSchiedSlynko.12}. 
With several traders, however, the choice of decay kernel can determine whether a Nash equilibrium exists at all. We call the game \emph{unregularized} if traders incur no costs other than those that arise from price impact. In~\cite[Theorem~4.5 and Remark~4.6]{CampbellNutz2026}, the authors show that the unregularized Obizhaeva--Wang game admits no Nash equilibrium outside of the trivial case where all initial inventories are zero. To restore existence for arbitrary initial inventories, they add quadratic costs on initial and terminal block trades with specific coefficients.

Consider now the power-law kernel $K_\alpha(t)=t^{-\alpha}$, $0<\alpha<1$. As noted above, a principal empirical motivation for power-law decay is the behavior of the kernel at longer lags. On the other hand, the singular nature of the kernel at the origin turns out to be particularly relevant to ensuring the existence of an equilibrium. We see that the self-impact cost of executing a fixed nonzero volume at a constant rate over an interval of length $\delta$ is proportional to $\delta^{-\alpha}$. A macroscopic block trade would therefore have infinite cost. As observed in~\cite[Section~6]{campbell2026randomization}, the exclusion of block trades removes one of the mechanisms behind the nonexistence of equilibria in the Obizhaeva--Wang game. For a general class of singular kernels, including the power-law kernel considered here, the authors establish that there is at most one Nash equilibrium within their class of admissible strategies~\cite[Theorems~5.1 and~6.8]{campbell2026randomization}. Nonetheless, they leave open the question of existence in the absence of additional trading costs.

We resolve this question for power-law impact. For every $0<\alpha<1$, every finite number $N\ge2$ of traders, and arbitrary initial inventories, the unregularized game admits a unique Nash equilibrium in the class of trading rates with a (suitably defined) finite expected ``energy.'' We derive this equilibrium in closed form. As shown in Remark~\ref{rem:equilibrium_bounded_variation}, the corresponding inventories also form the unique Nash equilibrium under the admissibility conditions of~\cite[Section~6]{campbell2026randomization}, which allow for singular continuous trading strategies.

Although the singularity of the power-law kernel rules out block trades, the equilibrium trading rates may still be unbounded near the initial and terminal dates. A common way of discouraging rapid trading is to introduce a quadratic instantaneous cost on the trading rate, as in~\cite{GraeweHorst.17,HorstKivman.24} for a single trader and~\cite{Strehle.17,NeumanVoss.23} for several traders. We might then ask whether the unregularized equilibrium is recovered as the cost coefficient tends to zero and whether the additional costs incurred by the traders vanish in the limit. The latter question is particularly relevant in light of the results of~\cite[Theorem~5.1]{CampbellNutz2026}. 
There, in the Obizhaeva--Wang game (which admits no unregularized equilibrium), we see that as the instantaneous cost coefficient tends to zero, the instantaneous costs incurred by each trader converge precisely to the costs associated with their initial and terminal block trades in the limiting equilibrium.

For a single trader, charging a quadratic instantaneous cost or price impact is equivalent to adding a Dirac mass at zero lag to the impact kernel. With several traders, there is a distinction between whether the cost is borne only by the trader placing the order or by all traders in the market. The latter case would correspond to a notion of instantaneous price impact with a Dirac mass which affects all traders executing at the same time~\cite{Strehle.17}. We study both regularizations. Let $u_t^i$ denote trader~$i$'s trading rate, with sales counted positively, and $\bar u_t$ the average rate of traders in the market. For $\eps>0$, the additional costs to trader~$i$ under the instantaneous-cost and Dirac regularizations are, respectively,
\[
    \eps\int_0^T (u_t^i)^2\,dt
    \qquad\text{and}\qquad
    \eps\int_0^T u_t^i\bar u_t\,dt.
\]
The second expression arises from an adjustment of $-\eps\bar u_t$ to the common execution price. When the initial inventories sum to zero, purchases and sales offset one another at every date in the Dirac equilibrium. The price adjustment therefore vanishes identically. Yet the Dirac mass changes the strategy of every trader with a nonzero initial inventory. Each trader must take into account that a unilateral change in the trading rate alters the average order flow and hence the execution price. By our Theorem~\ref{thm:regularized_equilibrium}, the corresponding rate is now bounded for every $\eps>0$. 

Our second main result establishes the consistency of both regularizations under power-law impact. For every $\eps>0$, each regularized game admits a unique Nash equilibrium in square-integrable trading rates. We recall that in the Obizhaeva--Wang game, the limit of vanishing instantaneous trading costs selects the equilibrium with endpoint block costs. Under power-law impact, however, both regularizations recover the unregularized equilibrium as $\eps\downarrow0$, and the additional costs vanish for every trader.

We also establish strong convergence of the equilibrium trading rates in an energy norm induced by the self-impact cost. This holds for every $0<\alpha<1$, even when the limiting rates fail to be square-integrable. The energy norm controls both cumulative net sales up to any date and the impact of one trader's orders on another's proceeds. We thus obtain uniform convergence of inventories on $[0,T]$ and convergence of each trader's equilibrium payoff.

To the best of our knowledge, previous works have generally made a choice between instantaneous cost and instantaneous impact as regularizations (largely based on mathematical convenience), but not directly compared them. Surprisingly, the relation between the two equilibria turns out to be explicit. At a fixed $\eps>0$, each trader's equilibrium inventory is the sum of a component proportional to the average initial inventory and a component proportional to the trader's initial deviation from that average. To obtain the Dirac equilibrium from the instantaneous-cost equilibrium, one replaces $\eps$ by $(N+1)\eps/(2N)$ in the average component and by $\eps/(2N)$ in the deviation component.

Notably, both effective cost coefficients are smaller than $\eps$. This motivates an analysis of the error in the regularized solution relative to the one arising in the limit $\eps\downarrow 0$. We show that the Dirac regularization yields a strictly smaller $L^2$ error for each normalized trading-rate profile whose unregularized counterpart is square-integrable. The normalized deviation inventory component is also strictly closer to its unregularized counterpart at every intermediate date. For the normalized average inventory component, numerical evidence suggests that the ordering can be reversed near the liquidation date.

Finally, we compare the power-law equilibrium with the Obizhaeva--Wang equilibrium with block costs. Matching the total mass and mean lag of the two kernels over $[0,T]$ ensures that each trader incurs the same transient-impact cost in both models when all traders follow a time-weighted average price (TWAP) strategy. In the Obizhaeva--Wang equilibrium, the normalized average inventory component has an initial block and the deviation component a terminal block. Under power-law impact, both components are continuous. The average trading-rate profile is unbounded at both endpoints while the deviation profile is unbounded only at the terminal date.

While finalizing this paper, we became aware of the recently posted preprint~\cite{Ouyang2026}, which studies existence and uniqueness of equilibria for a class of singular kernels that includes power-law impact. The two papers overlap in their characterization of the equilibrium in the power-law setting. Our results were obtained independently over the course of the past year. While~\cite{Ouyang2026} focuses on a general theory for singular kernels, the present paper explores the special structure afforded by power-law kernels and uses it to compare the two regularizations (i.e., instantaneous cost and instantaneous price impact).

The remainder of the paper is organized as follows. Section~\ref{sec:prob.formulation} formulates the games and establishes uniqueness. Section~\ref{sec:equilibria_powerlaw} derives the explicit power-law equilibrium. Section~\ref{sec:regularized_game} solves the regularized games and proves convergence as $\eps\downarrow0$. Section~\ref{sec:regularization_numerical_comparison} compares the two regularizations at a fixed $\eps>0$, and Section~\ref{sec:ow_powerlaw_numerical_comparison} compares the power-law and Obizhaeva--Wang equilibria. The appendices contain the proofs and describe the numerical method.

\section{\texorpdfstring{$N$-Player Game Formulation}{N-Player Game Formulation}}\label{sec:prob.formulation}
We consider $N\ge2$ agents who must liquidate their positions in a single risky asset over $[0,T]$, where $T>0$. We work on a filtered probability space $(\Omega,\mathcal F,(\mathcal F_t)_{t\ge0},\mathbb P)$ satisfying the usual conditions. 

Each trader $i\in\{1,\dots,N\}$ starts with an inventory $x^i\in\R$ and chooses a progressively measurable trading rate $u^i=(u_t^i)_{0\le t\le T}$. We adopt the convention that positive trading rates correspond to sales, so the trader's remaining inventory at time $t$ is
\begin{equation}\label{eq:inventory_def}
    X_t^i=x^i-\int_0^t u_s^i\,ds,
    \qquad 0\le t\le T.
\end{equation}
The agents' trades generate transient price impact governed by the power-law \emph{decay kernel} $K_\alpha:(0,T]\to\R_+$ given by
\begin{equation*}
    K_\alpha(t):=t^{-\alpha},
\end{equation*}
where $0<\alpha<1$ is fixed.

\subsection{Admissible trading rates}
We first define the \emph{power-law energy} of a Borel measurable function $f:[0,T]\to\R$ and extend it pathwise to a jointly measurable stochastic process $u$ by
\begin{align}\label{eq:fin_energy}
E_\alpha(f) := \int_0^T\int_0^T |t-s|^{-\alpha}|f_t|\,|f_s|\,ds\,dt, \qquad E_\alpha(u)(\omega) := E_\alpha(u(\omega,\cdot)).   
\end{align}
To account for the singularity of $K_\alpha$ at the origin, we require finite expected energy in addition to terminal liquidation. Moreover, to ensure the well-definedness of the two additional trading costs introduced below, we may also require square-integrable trading rates.

\begin{definition}[Admissible trading rates]\label{def:admissible_rates}
For a progressively measurable process $u^i:\Omega\times[0,T]\to\R$, consider the conditions:
\begin{enumerate}[label=(\roman*),ref=(\roman*)]
    \item\label{def-item:liquidation}
        The inventory process $X^i$ defined by \eqref{eq:inventory_def} satisfies $X_T^i=0$ $\mathbb P$-a.s.
    \item\label{def-item:finite-energy}
        $\E[E_\alpha(u^i)]<\infty$.
    \item\label{def-item:square-integrability}
        $\E[\int_0^T |u_t^i|^2\,dt]<\infty$.
\end{enumerate}
We denote by $\mathcal A_\alpha(x^i)$ the class of processes satisfying \ref{def-item:liquidation} and \ref{def-item:finite-energy}, and by $\mathcal A_2(x^i)$ the class satisfying \ref{def-item:liquidation} and \ref{def-item:square-integrability}. Their deterministic subclasses are denoted by $\mathcal A_\alpha^{\mathrm{det}}(x^i)$ and $\mathcal A_2^{\mathrm{det}}(x^i)$, respectively.
\end{definition}

By Lemma~\ref{lem:wellposedness_interaction}\ref{lem:wellposedness_interaction_L2} in Appendix~\ref{app:kernel_estimates}, condition~\ref{def-item:square-integrability} implies~\ref{def-item:finite-energy}. Hence $\mathcal A_2(x^i)\subseteq\mathcal A_\alpha(x^i)$ for every $\alpha\in(0,1)$. We identify deterministic rates that agree Lebesgue-a.e. and stochastic rates that agree $(\mathbb P\otimes dt)$-a.e.

The kernel $K_\alpha$ determines how the price impact of past trades decays over time.  For any progressively measurable trading rate $u$ satisfying the finite-energy condition~\ref{def-item:finite-energy}, we define the associated causal Volterra operator pathwise by
\begin{equation}\label{eq:price_impact_op}
    (\Kop u)_t(\omega):=\int_0^t(t-s)^{-\alpha}u_s(\omega)\,ds,
    \qquad\text{for }(\mathbb P\otimes dt)\text{-a.e. }(\omega,t).
\end{equation}
By Lemma~\ref{lem:wellposedness_interaction}\ref{lem:well_posedness_Volt_integral} in Appendix~\ref{app:kernel_estimates}, the finite-energy condition ensures that the integral in \eqref{eq:price_impact_op} is well defined.

\subsection{Price impact model}

We assume that the \emph{unaffected price process} $P=(P_t)_{t\ge0}$, that is, the price of the asset in the absence of trading by the $N$ agents, is a c\`adl\`ag local martingale with $P_0\in L^2(\Omega)$ and $\E[[P,P]_T]<\infty$. 

Given an admissible profile $\bu=(u^1,\dots,u^N)\in\prod_{i=1}^N\mathcal A_\alpha(x^i)$, let
\begin{equation*}
    \bar u_t:=N^{-1}\sum_{j=1}^N u_t^j,
    \qquad 0\le t\le T,
\end{equation*}
denote the average order flow. This flow generates the transient price dislocation
\begin{equation*}
    I_t:=(\Kop\bar u)_t
    =\int_0^t(t-s)^{-\alpha}\bar u_s\,ds.
\end{equation*}
By Lemma~\ref{lem:wellposedness_interaction} in Appendix~\ref{app:kernel_estimates}, the integral defining $I_t$ is finite $(\mathbb P\otimes dt)$-a.e. All traders face the same execution price
\begin{equation*}
    S_t:=P_t-I_t.
\end{equation*}
Under our sign convention, a sale lowers subsequent execution prices.

For fixed opponents' rates $\bu^{-i}:=(u^1,\dots,u^{i-1},u^{i+1},\dots,u^N)$, trader $i$ chooses an admissible rate $u^i$ to maximize expected profit and loss. The profit and loss is given by
\begin{equation}\label{eq:pnl_def}
    \Pi^i(u^i;\bu^{-i})
    :=\int_0^T S_tu_t^i\,dt.
\end{equation}
The following proposition gives an expression for expected profit and loss. Its proof is given in Appendix~\ref{app:mtg_red_app}.

\begin{proposition}[Expected profit and loss]
\label{prop:martingale_reduction}
For every admissible profile $\bu\in\prod_{j=1}^N\mathcal A_\alpha(x^j)$ and every $i\in\{1,\dots,N\}$, the random variable $\Pi^i(u^i;\bu^{-i})$ is integrable and
\begin{equation}\label{eq:martingale_reduction}
    \E[\Pi^i(u^i;\bu^{-i})]
    =
    x^i\E[P_0]
    -\E\Big[\int_0^T u_t^i(\Kop\bar u)_t\,dt\Big].
\end{equation}
\end{proposition}

\subsection{Objective functionals and Nash equilibrium}
On top of the impact cost, we consider two additional trading costs.

\medskip
\noindent\textbf{Instantaneous trading cost.}
In this formulation, each trader pays an additional fee that does not affect the execution price for other traders. The fee can be interpreted as a transaction tax and penalizes fast trading through a quadratic cost,
\begin{equation}\label{eq:additional_cost_private}
    \mathscr{C}_{\mathrm C}(u^i)
    :=\eps\int_0^T |u_t^i|^2\,dt,
\end{equation}
where $\eps>0$. An instantaneous quadratic cost of this form also appears in \cite{Strehle.17,NeumanVoss.23,CampbellNutz2026}. 

\medskip
\noindent\textbf{Dirac price impact cost.}
In this formulation, we replace \eqref{eq:additional_cost_private} with the additional trading cost
\begin{equation}\label{eq:additional_cost_dirac}
    \mathscr{C}_{\mathrm D}(u^i):=\eps\int_0^T u_t^i\bar u_t\,dt.
\end{equation}
This cost arises from an instantaneous change in the common execution price, proportional to the average order flow:
\begin{equation}\label{eq:dirac_execution_price}
    S_t^\eps:=S_t-\eps\bar u_t
        =P_t-(\Kop\bar u)_t-\eps\bar u_t.
\end{equation}
All traders therefore face the adjusted execution price $S_t^\eps$. In the instantaneous-cost model, only the trader placing the order pays the additional fee. The term \emph{Dirac} refers to adding an instantaneous component of size $\eps$ to the impact operator, corresponding formally to a Dirac mass at zero lag.

Both additional costs are well defined and integrable for profiles in $\prod_{j=1}^N\mathcal A_2(x^j)$. For \eqref{eq:additional_cost_private}, this follows directly from condition~\ref{def-item:square-integrability}, while for \eqref{eq:additional_cost_dirac}, it follows from Cauchy--Schwarz and the square integrability of $u^i$ and $\bar u$. We therefore take $\mathcal A_2(x^i)$ as trader $i$'s admissible class in both games with additional cost.

We write $\mathscr{C}_\cdot$ for either of the additional trading costs. By Proposition~\ref{prop:martingale_reduction}, maximizing expected profit and loss over the corresponding admissible class is equivalent to maximizing the impact payoff, since the two criteria differ only by the constant $x^i\E[P_0]$, which is independent of $u^i$. We therefore use the impact payoff as the objective functional, subtracting the expected additional cost when imposed.

\begin{definition}[Objective functionals]
\label{def:objective_functional}
For \(\bu=(u^1,\dots,u^N)\in\prod_{i=1}^N\mathcal A_\alpha(x^i)\), define
\begin{equation}\label{eq:objective_def}
    J(u^i;\bu^{-i})
    :=-\E\Big[\int_0^T u_t^i(\Kop\bar u)_t\,dt\Big].
\end{equation}
For either additional trading cost and \(\bu\in\prod_{i=1}^N\mathcal A_2(x^i)\), we set
\[
    J_\cdot(u^i;\bu^{-i})
    :=J(u^i;\bu^{-i})-\E[\mathscr{C}_\cdot(u^i)].
\]
We write $J_{\mathrm C}$ and $J_{\mathrm D}$ for the instantaneous-cost and Dirac objectives, respectively.
\end{definition}

\begin{definition}[Nash equilibrium]\label{def:nash_equilibrium}
Fix one of the three formulations and let $J_\cdot$ denote its objective. An admissible profile $\bu^*=(u^{1,*},\dots,u^{N,*})$ is a \emph{Nash equilibrium} if, for every $i\in\{1,\dots,N\}$ and every feasible deviation $u^i$, 
\[
    J_\cdot(u^i;\bu^{*,-i})
    \le
    J_\cdot(u^{i,*};\bu^{*,-i}).
\]
A deterministic admissible profile is a \emph{deterministic Nash equilibrium} if the same inequality holds for every admissible deterministic deviation.
\end{definition}

\subsection{Positivity, uniqueness, and deterministic reduction}

For any progressively measurable trading rate $u$ satisfying the finite-energy condition~\ref{def-item:finite-energy} of Definition~\ref{def:admissible_rates}, we define the quadratic form associated with $K_\alpha$ pathwise by
\begin{equation}\label{eq:powerlaw_quadratic_form}
    Q_\alpha(u)(\omega)
    :=\frac12\int_0^T\int_0^T
    |t-s|^{-\alpha}u_t(\omega)u_s(\omega)\,ds\,dt.
\end{equation}
Since $E_\alpha(u)<\infty$ almost surely, the double integral is absolutely convergent for $\mathbb P$-a.e. $\omega$. By symmetry,
\[
    Q_\alpha(u)=\int_0^T u_t(\Kop u)_t\,dt
    \qquad \mathbb P\text{-a.s.}
\]
For a deterministic rate $f$ of finite energy, we write $Q_\alpha(f)$ for the value obtained by taking $u_t(\omega)=f_t$.

The following result shows that $Q_\alpha$ is strictly positive. The proof is detailed in Appendix~\ref{app:pos}. 

\begin{proposition}[Strict positivity of the power-law quadratic form]
\label{prop:powerlaw_admissible}
Let $\alpha\in(0,1)$.
\begin{enumerate}[label=(\roman*), ref=(\roman*)]
    \item\label{prop:strict_pos_quad_form_i}
    Let $f:[0,T]\to\R$ be Borel measurable with $E_\alpha(f)<\infty$. If $f$ is nonzero on a set of positive Lebesgue measure, then
    \[
        Q_\alpha(f)>0.
    \]

    \item\label{prop:strict_pos_quad_form_ii}
    Let $u$ be a progressively measurable trading rate satisfying the finite-energy condition~\ref{def-item:finite-energy} of Definition~\ref{def:admissible_rates}. Then, for $\mathbb P$-a.e. $\omega$,
    \[
        Q_\alpha(u)(\omega)\ge 0,
    \]
    with equality if and only if $u_t(\omega)=0$ for Lebesgue-a.e. $t\in[0,T]$.
\end{enumerate}
\end{proposition}

For fixed opponents, player $i$'s own rate enters the average order flow with weight $N^{-1}$. We write the opponents' contribution to the average order flow as
\[
    \bar u^{-i}:=N^{-1}\sum_{j\ne i}u^j,
    \qquad
    \bar u=N^{-1} u^i+\bar u^{-i}.
\]
Under this convention, for feasible \(u^i\) and feasible opponents \(\bu^{-i}\), we obtain
\begin{equation}\label{eq:objective_split_for_concavity}
    J(u^i;\bu^{-i})
    =
    -N^{-1}\E\Big[\int_0^T u_t^i (\Kop u^i)_t\,dt\Big]
    -\E\Big[\int_0^T u_t^i (\Kop\bar u^{-i})_t\,dt\Big].
\end{equation}
The first term is strictly concave in \(u^i\) by Proposition~\ref{prop:powerlaw_admissible}, the cross-impact term is linear, and the feasible set is affine. Both additional costs are convex in $u^i$. This is immediate for $\mathscr{C}_{\mathrm C}$; for $\mathscr{C}_{\mathrm D}$, it follows from the decomposition
\[
    \mathscr{C}_{\mathrm D}(u^i)
    =
    \eps N^{-1}\int_0^T |u_t^i|^2\,dt
    +
    \eps N^{-1}\sum_{j\ne i}\int_0^T u_t^iu_t^j\,dt.
\]
Subtracting their expectations therefore preserves strict concavity. The following lemma is proved in Appendix~\ref{app:strict_conc_app}.

\begin{lemma}[Strict concavity in the first argument]
\label{lem:strict_concavity}
For each of the three formulations and fixed admissible opponents' rates $\bu^{-i}$, the map
\[
    u^i\longmapsto J_\cdot(u^i;\bu^{-i})
\]
is strictly concave on trader $i$'s corresponding admissible class. More precisely, if $u^{i,0}$ and $u^{i,1}$ are distinct admissible trading rates, then, for every $\theta\in(0,1)$,
\[
    J_\cdot((1-\theta)u^{i,0}+\theta u^{i,1};\bu^{-i})
    >
    (1-\theta)J_\cdot(u^{i,0};\bu^{-i})
    +\theta J_\cdot(u^{i,1};\bu^{-i}).
\]
\end{lemma}

Strict concavity implies that each trader has at most one best response. We next establish uniqueness of Nash equilibrium for each formulation.

\begin{proposition}[Uniqueness of Nash equilibrium]\label{prop:uniqueness_NE}
Each of the three games defined in Definition~\ref{def:objective_functional} admits at most one Nash equilibrium in its corresponding admissible class.
\end{proposition}

A uniqueness result for a general class of singular impact kernels is established in~\cite[Theorems~5.1 and~6.8]{campbell2026randomization} under different admissibility assumptions. We give a direct proof in Appendix~\ref{app:uniqueness_and_det_reduction}. The proof uses an interpolation argument analogous to those in~\cite[Appendix~C.2]{CampbellNutz2026} and~\cite[Section~4.3]{SchiedStrehleZhang.17}.

We next show that deterministic equilibria remain equilibria against admissible stochastic deviations.

\begin{proposition}[Deterministic reduction]
\label{prop:deterministic_reduction}
For each of the three formulations of Definition~\ref{def:objective_functional}, every deterministic Nash equilibrium is also a Nash equilibrium in the corresponding stochastic admissible class.
\end{proposition}
The proof is given in Appendix~\ref{app:uniqueness_and_det_reduction} and follows the pathwise argument in \cite[Lemma~4.9]{SchiedStrehleZhang.17}; see also \cite[Lemma~2.6]{CampbellNutz2026}.

\section{Explicit Nash Equilibrium Under Power-Law Transient Price Impact} \label{sec:equilibria_powerlaw}
We now construct an explicit deterministic Nash equilibrium for the game with objective $J$ introduced in Section~\ref{sec:prob.formulation}. For a deterministic admissible profile $\bu$, trader $i$'s objective \eqref{eq:objective_def} becomes
\[
    J(u^i;\bu^{-i})
    =-\int_0^T u_t^i(\Kop\bar u)_t\,dt.
\]
To describe the first-order conditions below, it is convenient to define the adjoint of $\Kop$ by
\begin{equation}\label{eq:adj_op_defn}
        (\Kadj f)_t:=\int_t^T(s-t)^{-\alpha}f_s\,ds,
    \qquad \text{for a.e. }t\in[0,T],
\end{equation}
where $f$ is of finite energy.  
The following proposition, proved in Appendix~\ref{app:hard_equilibrium_proofs_stat}, gives a sufficient condition for a deterministic profile to be a Nash equilibrium.

\begin{proposition}[Sufficient stationarity condition]\label{prop:hard_sufficient_stationarity}
Let \(\bv=(v^1,\dots,v^N)\in\prod_{i=1}^N\mathcal A_\alpha^{\mathrm{det}}(x^i)\). Suppose that, for each \(i\), there exists a constant \(m_i\in\R\) such that
\begin{equation}\label{eq:hard_stationarity_condition}
    (\Kop\bar v)_t+N^{-1}(\Kadj v^i)_t=m_i,
    \qquad \text{for a.e. }t\in[0,T].
\end{equation}
Then \(\bv\) is a deterministic Nash equilibrium.
\end{proposition}

Next, we construct the explicit deterministic profile satisfying \eqref{eq:hard_stationarity_condition}. The proof is detailed in Appendix~\ref{app:equilibrium_powerlaw_identities}.

\begin{theorem}[Explicit equilibrium]
\label{thm:hard_equilibrium_explicit}
The unique Nash equilibrium in $\prod_{i=1}^N\mathcal A_\alpha(x^i)$ is the deterministic profile $\bu^*=(u^{1,*},\dots,u^{N,*})$ given by
\[
    u_t^{i,*}
    =\bar x\phi_{\alpha,\sigma}(t)
     +(x^i-\bar x)\psi_\alpha(t),
    \qquad t\in(0,T),\quad i=1,\dots,N,
\]
where $\bar x:=N^{-1}\sum_{j=1}^N x^j$ and
\begin{equation}\label{eq:powerlaw_basis_functions}
    \phi_{\alpha,\sigma}(t)
    :=\frac{t^{-\sigma}(T-t)^{\alpha+\sigma-1}}
            {T^\alpha B(1-\sigma,\alpha+\sigma)},
    \qquad
    \psi_\alpha(t)
    :=\frac{\alpha}{T^\alpha}(T-t)^{\alpha-1},
    \qquad t\in(0,T).
\end{equation}
Here $B$ denotes the beta function, and $\sigma\in(0,1-\alpha)$ is the unique solution of
\begin{equation}\label{eq:sigma_equation_equilibria}
    \frac{\sin(\pi(\alpha+\sigma))}{\sin(\pi\sigma)}
    =\frac1N.
\end{equation}
\end{theorem}

To see how the equilibrium formula arises, average the stationarity conditions \eqref{eq:hard_stationarity_condition} across traders. This shows that $(\Kop+N^{-1}\Kadj)\bar v$ must be constant in time. Subtracting the averaged condition from trader $i$'s condition shows that $\Kadj(v^i-\bar v)$ must also be constant. The power-law kernel allows us to solve these two equations explicitly. For $\Kadj$, a rate proportional to $(T-t)^{\alpha-1}$ is sent to a constant, which gives the profile $\psi_\alpha$ after normalization. 

For the average rate, we seek a profile of the form $t^{-\sigma}(T-t)^{\alpha+\sigma-1}$, with power singularities at both endpoints. Applying $\Kop$ and $\Kadj$ gives complementary incomplete beta functions, and their time-dependent terms cancel in the weighted sum $\Kop+N^{-1}\Kadj$ precisely when $\sigma$ satisfies \eqref{eq:sigma_equation_equilibria}. This determines $\sigma$ and gives $\phi_{\alpha,\sigma}$ after normalization. 

Finally, since both profiles integrate to one, the liquidation constraints determine the coefficients $\bar x$ and $x^i-\bar x$ of the average and deviation profiles, respectively, for trader $i$. Proposition~\ref{prop:deterministic_reduction} then extends the equilibrium to the stochastic admissible class, and Proposition~\ref{prop:uniqueness_NE} gives uniqueness.

The equilibrium also persists when traders are allowed to use strategies of bounded variation, including singular continuous strategies. More precisely, the inventories induced by Theorem~\ref{thm:hard_equilibrium_explicit} form the unique Nash equilibrium in the framework of \cite[Section~6]{campbell2026randomization}, under full liquidation and without additional trading costs. We establish this extension in Remark~\ref{rem:equilibrium_bounded_variation}.

The final result of this section gives the value of the objective at equilibrium. See Appendix~\ref{app:equilibrium_powerlaw_identities} for the corresponding proof.

\begin{corollary}[Equilibrium objective value]
\label{cor:hard_objective_explicit}
For each $i=1,\dots,N$,
\begin{equation}\label{eq:hard_objective_explicit}
    J(u^{i,*};\bu^{*,-i})
    =-\frac{\alpha N B(\alpha,\sigma)}{(N+1)T^\alpha}\,\bar x^2
     +\frac{\alpha B(\alpha,1-\alpha)}{T^\alpha}\,
        \bar x(\bar x-x^i).
\end{equation}
\end{corollary}

\section{Regularized Games}\label{sec:regularized_game}

We now study the games with objectives $J_{\mathrm C}$ and $J_{\mathrm D}$ introduced in Section~\ref{sec:prob.formulation}. For every $\eps>0$, we construct their unique deterministic Nash equilibria in $\prod_{i=1}^N\mathcal A_2(x^i)$ and prove that they converge to the equilibrium of Theorem~\ref{thm:hard_equilibrium_explicit} as $\eps\downarrow0$. The additional costs vanish, the equilibrium objective values converge, and the inventory paths converge uniformly on $[0,T]$.

We refer to the game with objective $J$ as the \emph{unregularized game}. In some games, adding trading frictions can restore equilibrium existence, which motivates the term \emph{regularization}. For example, as seen in \cite{CampbellNutz2026}, the Obizhaeva--Wang game without instantaneous or block costs has no equilibrium unless all initial inventories are zero, whereas adding a positive instantaneous quadratic trading cost, analogous to our $\mathscr{C}_{\mathrm{C}}$, yields a unique equilibrium. Here, the power-law game already admits an equilibrium, so our aim is to establish consistency of the regularizations as $\eps\downarrow0$ with the unregularized equilibrium.

The formulation $J_{\mathrm C}$ penalizes the square of the trader's own rate, while $J_{\mathrm D}$ adds the instantaneous term $-\eps\bar u_t$ to the common execution price. Both introduce positive instantaneous coefficients into the equilibrium equations, making the associated operators invertible on $L^2(0,T)$. We therefore refer to both formulations as \emph{regularized games}.

As in Section~\ref{sec:equilibria_powerlaw}, strict concavity allows us to characterize deterministic best responses through the first-order conditions. The following proposition gives this characterization for both regularized games; its proof is given in Appendix~\ref{app:reg_equilibrium_construction}.

\begin{proposition}[First-order conditions]\label{prop:regularized_first_order_conditions}
Fix $\eps>0$, a trader $i$, and $\bu^{-i}\in\prod_{j\ne i}\mathcal A_2^{\mathrm{det}}(x^j)$. For $\ell\in\{\mathrm C,\mathrm D\}$, a rate $u^i\in\mathcal A_2^{\mathrm{det}}(x^i)$ is a best response among deterministic admissible rates for $J_\ell$ if and only if there exists $m_i\in\R$ such that the corresponding condition holds for a.e. $t\in[0,T]$:
\begin{align}
    (\Kop\bar u)_t+N^{-1}(\Kadj u^i)_t+2\eps u_t^i
    &=m_i
    &&\text{for }\ell=\mathrm C,
    \label{eq:reg_hard_foc}\\
    (\Kop\bar u)_t+N^{-1}(\Kadj u^i)_t+\eps\bar u_t+\frac{\eps}{N}u_t^i
    &=m_i
    &&\text{for }\ell=\mathrm D.
    \label{eq:dirac_hard_foc}
\end{align}
\end{proposition}

We now construct profiles satisfying these conditions. Proposition~\ref{prop:deterministic_reduction} then extends them to Nash equilibria in the stochastic admissible class, and Proposition~\ref{prop:uniqueness_NE} gives uniqueness. The following theorem gives both profiles.

\begin{theorem}[Regularized equilibria]
\label{thm:regularized_equilibrium}
For every $\eps>0$, the games with objectives $J_{\mathrm C}$ and $J_{\mathrm D}$ each admit a unique Nash equilibrium in $\prod_{i=1}^N\mathcal A_2(x^i)$. These equilibria are deterministic and are given, for a.e. $t\in[0,T]$, by
\begin{align}
    u_t^{i,\eps,\mathrm C,*}
    &=\bar x\mathfrak{f}_{2\eps}(t)
      +(x^i-\bar x)\mathfrak{g}_{2N\eps}(t),
      \label{eq:regularized_equilibrium_strategy}\\
    u_t^{i,\eps,\mathrm D,*}
    &=\bar x\mathfrak{f}_{(1+N^{-1})\eps}(t)
      +(x^i-\bar x)\mathfrak{g}_{\eps}(t),
      \qquad i=1,\dots,N.
      \label{eq:dirac_equilibrium_strategy}
\end{align}
For each $\eta>0$, the average profile $\mathfrak{f}_\eta$ is the unique function in $L^2(0,T)$ such that
\begin{equation}\label{eq:regularized_normalized_average}
    \eta\mathfrak{f}_\eta+\Kop\mathfrak{f}_\eta+N^{-1}\Kadj\mathfrak{f}_\eta
    \quad\text{is constant a.e. on }[0,T],
    \qquad
    \int_0^T\mathfrak{f}_\eta(t)\,dt=1.
\end{equation}
The deviation profile $\mathfrak{g}_\eta$ is the unique function in $L^2(0,T)$ such that
\begin{equation}\label{eq:regularized_deviation_equation}
    \eta\mathfrak{g}_\eta+\Kadj\mathfrak{g}_\eta
    \quad\text{is constant a.e. on }[0,T],
    \qquad
    \int_0^T\mathfrak{g}_\eta(t)\,dt=1.
\end{equation}
The latter is given explicitly by
\begin{equation}\label{eq:regularized_normalized_deviation}
    \mathfrak{g}_\eta(t)
    =
    \frac{
        E_{1-\alpha,1}\big(-\Gamma(1-\alpha)(T-t)^{1-\alpha}/\eta\big)}
        {T E_{1-\alpha,2}\big(-\Gamma(1-\alpha)T^{1-\alpha}/\eta\big)},
    \qquad t\in[0,T],
\end{equation}
where
\begin{equation}\label{eq:mittag-leffler-fcts}
    E_{\beta,\gamma}(z)
    :=\sum_{n=0}^\infty\frac{z^n}{\Gamma(\beta n+\gamma)},
    \qquad \beta,\gamma>0,
\end{equation}
is the two-parameter Mittag--Leffler function. The function $\mathfrak{g}_\eta$ is strictly positive on $[0,T]$ and continuous.
\end{theorem}

The equilibrium constructions are proved in Appendix~\ref{app:reg_equilibrium_construction}. To explain the parameters in the two representations, we average the corresponding first-order conditions \eqref{eq:reg_hard_foc} and \eqref{eq:dirac_hard_foc} across traders. This gives the equation for the average rate. The corresponding normalized profile satisfies \eqref{eq:regularized_normalized_average}, with $\eta=2\eps$ for $J_{\mathrm C}$ and $\eta=(1+N^{-1})\eps$ for $J_{\mathrm D}$. Subtracting the averaged condition from each player's condition and multiplying by $N$ gives the equation for the deviation rate. The corresponding normalized profile satisfies \eqref{eq:regularized_deviation_equation}, with $\eta=2N\eps$ for $J_{\mathrm C}$ and $\eta=\eps$ for $J_{\mathrm D}$.

For each fixed constant on the right-hand side, the unconstrained version of \eqref{eq:regularized_normalized_average} admits a unique solution in $L^2(0,T)$ since $\eta>0$ and $Q_\alpha$ is nonnegative. Taking the constant equal to one gives a solution with strictly positive integral. Normalizing this solution yields $\mathfrak{f}_\eta$. The backward Volterra equation \eqref{eq:regularized_deviation_equation} can be solved explicitly by reversing time, applying the Laplace-transform identity in \cite[eq.~(2.11)]{FrancescoMainardi2014DiscreteandContinuousDynamicalSystems-B}, and normalizing the resulting function to get $\mathfrak{g}_\eta$ as in \eqref{eq:regularized_normalized_deviation}. The liquidation constraints then determine the coefficients $\bar x$ and $x^i-\bar x$ in \eqref{eq:regularized_equilibrium_strategy}--\eqref{eq:dirac_equilibrium_strategy}. The resulting profiles satisfy the conditions of Proposition~\ref{prop:regularized_first_order_conditions}.

We next show that both regularizations recover the equilibrium of the original game as $\eps\downarrow0$. We express convergence of the trading rates through the quadratic form $Q_\alpha$ defined in \eqref{eq:powerlaw_quadratic_form}.

\begin{theorem}[Consistency of the regularizations]
\label{thm:regularized_zero_friction_limit}
\label{thm:dirac_eps_equilibrium_convergence}
Let $\ell\in\{\mathrm C,\mathrm D\}$, and let $\bu^{\eps,\ell,*}$ denote the corresponding equilibrium in Theorem~\ref{thm:regularized_equilibrium}. For every $i=1,\dots,N$, as $\eps\downarrow0$,
\begin{equation}\label{eq:regularized_equilibrium_energy_convergence}
    Q_\alpha(u^{i,\eps,\ell,*}-u^{i,*})\longrightarrow0,
    \qquad
    \eps\int_0^T|u_t^{i,\eps,\ell,*}|^2\,dt\longrightarrow0,
\end{equation}
where $\bu^*$ is the equilibrium of Theorem~\ref{thm:hard_equilibrium_explicit}. Moreover, the additional costs vanish and the objective values converge:
\begin{align}
    \mathscr C_\ell(u^{i,\eps,\ell,*})&\longrightarrow0,
        \label{eq:regularized_additional_cost_vanishes}\\
    J_\ell(u^{i,\eps,\ell,*};\bu^{\eps,\ell,*,-i})
        &\longrightarrow J(u^{i,*};\bu^{*,-i}).
        \label{eq:regularized_equilibrium_objective_value_convergence}
\end{align}
Finally, set
\[
    X_t^{i,\eps,\ell,*}:=x^i-\int_0^t u_s^{i,\eps,\ell,*}\,ds,
    \qquad
    X_t^{i,*}:=x^i-\int_0^t u_s^{i,*}\,ds.
\]
There is a constant $C_{\alpha,T}>0$ such that
\begin{equation}\label{eq:inventory_uniform_bound_regularized}
    \sup_{0\le t\le T}|X_t^{i,\eps,\ell,*}-X_t^{i,*}|
    \le C_{\alpha,T}
        Q_\alpha(u^{i,\eps,\ell,*}-u^{i,*})^{1/2}.
\end{equation}
In particular,
\begin{equation}\label{eq:inventory_uniform_convergence_regularized}
    \sup_{0\le t\le T}|X_t^{i,\eps,\ell,*}-X_t^{i,*}|
    \longrightarrow0.
\end{equation}
\end{theorem}

The proof is given in Appendix~\ref{app:proof_sec_regularized}, where we show that $Q_\alpha^{1/2}$ defines a norm on the space of deterministic rates satisfying the finite-energy condition~\ref{def-item:finite-energy} of Definition~\ref{def:admissible_rates}. In the Hilbert completion of this space, energy estimates give uniform bounds for $\mathfrak{f}_\eta$ and $\mathfrak{g}_\eta$ as $\eta\downarrow0$, and hence weakly convergent subsequences. Passing to the limit shows that every weak subsequential limit satisfies the corresponding unregularized equation and normalization constraint. Uniqueness of these normalized solutions identifies the limits as $\phi_{\alpha,\sigma}$ and $\psi_\alpha$, respectively. The energy identities then give convergence of the norms, upgrading weak convergence to norm convergence. The same identities show that the quadratic regularization terms vanish. Since each equilibrium rate is a linear combination of the two profiles, these limits imply \eqref{eq:regularized_equilibrium_energy_convergence}.

The continuity estimates in Appendix~\ref{app:proof_sec_regularized} transfer this convergence to the inventory paths and the transient-impact payoffs. For the Dirac game, Cauchy--Schwarz also gives
\[
    |\mathscr C_{\mathrm D}(u^{i,\eps,\mathrm D,*})|
    \le
    \Big(\eps\int_0^T|u_t^{i,\eps,\mathrm D,*}|^2\,dt\Big)^{1/2}
    \Big(\eps\int_0^T|\bar u_t^{\eps,\mathrm D,*}|^2\,dt\Big)^{1/2}
    \longrightarrow0.
\]

\section{Prelimit Comparison of the Two Regularizations}
\label{sec:regularization_numerical_comparison}

Theorem~\ref{thm:regularized_zero_friction_limit} shows that both regularizations recover the same equilibrium as $\eps\downarrow0$. We now compare their prelimit equilibria at the same positive value of $\eps$. We first relate the two formulations by exact parameter rescalings, then compare their inventory components and trading-rate profiles.

The equilibrium representations in Theorems~\ref{thm:hard_equilibrium_explicit} and~\ref{thm:regularized_equilibrium} separate each trader's rate into an average component, proportional to $\bar x$, and a deviation component, proportional to $x^i-\bar x$. Integrating preserves this decomposition, so it is natural to compare the two inventory components separately. This decomposition is used to analyze equilibrium trading strategies in \cite{SchiedZhang.19,LuoSchied.19} and inventory convergence in \cite{SchiedStrehleZhang.17,CampbellNutz2026,nutz2025high}.

Using the normalized rate profiles $\mathfrak f_\eta$ and $\mathfrak g_\eta$ from \eqref{eq:regularized_normalized_average}--\eqref{eq:regularized_normalized_deviation}, we define the average inventory components $V_\eps^\ell$ and deviation inventory components $W_\eps^\ell$ by
\begin{equation}\label{eq:component_definitions}
\begin{aligned}
    V_\eps^{\mathrm C}(t)&:=\int_t^T\mathfrak f_{2\eps}(s)\,ds,
    & W_\eps^{\mathrm C}(t)&:=\int_t^T\mathfrak g_{2N\eps}(s)\,ds,\\
    V_\eps^{\mathrm D}(t)&:=\int_t^T\mathfrak f_{(1+N^{-1})\eps}(s)\,ds,
    & W_\eps^{\mathrm D}(t)&:=\int_t^T\mathfrak g_\eps(s)\,ds,
\end{aligned}
\end{equation}
for $t\in[0,T]$. The equilibrium inventories defined in Theorem~\ref{thm:regularized_zero_friction_limit} then take the form
\[
    X_t^{i,\eps,\ell,*}=\bar xV_\eps^\ell(t)+(x^i-\bar x)W_\eps^\ell(t),
    \qquad \ell\in\{\mathrm C,\mathrm D\}.
\]
The corresponding unregularized components, obtained from the profiles in \eqref{eq:powerlaw_basis_functions}, are
\begin{equation}\label{eq:comparison_limiting_inventories}
\begin{aligned}
    V_0(t)&:=\int_t^T\phi_{\alpha,\sigma}(s)\,ds
    =1-\frac{B_{t/T}(1-\sigma,\alpha+\sigma)}{B(1-\sigma,\alpha+\sigma)},\\
    W_0(t)&:=\int_t^T\psi_\alpha(s)\,ds
    =\left(\frac{T-t}{T}\right)^\alpha,
\end{aligned}
\end{equation}
where $B_z$ is the incomplete beta function defined in \eqref{eq:incomplete_beta} in Appendix~\ref{app:equilibrium_powerlaw_identities}. The definitions in \eqref{eq:component_definitions} immediately give the following identities; see Appendix~\ref{app:proof_sec_regularization_comparison} for the proof.

\begin{corollary}[Exact component rescalings]\label{cor:cost_dirac_exact_rescalings}
For every $\eps>0$,
\[
    V_\eps^{\mathrm D}=V_{\frac{(N+1)\eps}{2N}}^{\mathrm C},
    \qquad
    W_\eps^{\mathrm D}=W_{\frac{\eps}{2N}}^{\mathrm C}.
\]
\end{corollary}

\begin{figure}[!t]
\centering
\includegraphics{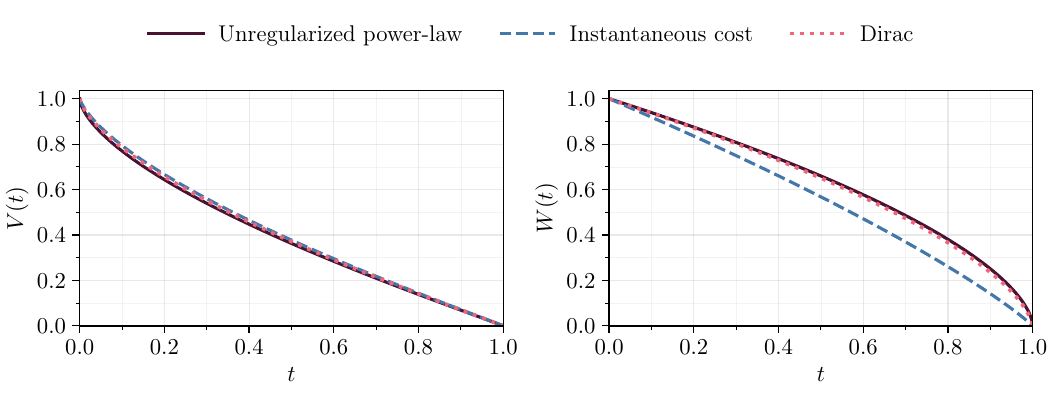}
\caption{Average (left) and deviation (right) inventory components for $T=1$, $\alpha=0.6$, $N=10$, and $\eps=0.1$, computed with $M=65{,}536$. Burgundy solid curves show the unregularized components; blue dashed and coral dotted curves show the instantaneous-cost and Dirac regularizations, respectively. By Corollary~\ref{cor:cost_dirac_exact_rescalings}, the effective instantaneous-cost parameters for the Dirac components are $0.55\eps$ and $0.05\eps$, respectively.}
\label{fig:cost_dirac_component_comparison}
\end{figure}

The Dirac formulation thus has a smaller effective regularization parameter in each component. The instantaneous cost penalizes each trader's own trading rate, whereas Dirac impact operates through the common execution price. Because this price responds to average order flow, each trader influences it with weight $N^{-1}$, giving the marginal term $\eps(\bar u+N^{-1}u^i)$ compared with $2\eps u^i$ for the instantaneous cost; see \eqref{eq:reg_hard_foc}--\eqref{eq:dirac_hard_foc}. The common price term disappears when the average first-order condition is subtracted, explaining the especially small effective parameter for the deviation component. Figure~\ref{fig:cost_dirac_component_comparison} illustrates the two inventory components. The regularized trading rates are approximated by piecewise-constant collocation at cell midpoints, and the inventory components are obtained by integrating these approximations. The numerical scheme and its convergence are detailed in Appendix~\ref{app:regularized_numerics}.

\FloatBarrier

\subsection{Comparison of equilibrium inventories}

Figure~\ref{fig:cost_dirac_component_comparison} suggests that, for the same regularization parameter, the Dirac regularization can give a smaller inventory error. The following proposition establishes a pointwise ordering for the deviation component. For the average component, Remark~\ref{rem:comparison_average_pointwise} gives numerical evidence that this ordering need not hold.

\begin{proposition}[Deviation inventory sandwich]\label{prop:comparison_deviation_sandwich}
For every $\eps>0$ and $t\in(0,T)$,
\begin{equation}\label{eq:comparison_deviation_sandwich}
    1-\frac{t}{T}<W_\eps^{\mathrm C}(t)<W_\eps^{\mathrm D}(t)<W_0(t).
\end{equation}
Hence, for every $p\in[1,\infty]$,
\[
    \|W_\eps^{\mathrm D}-W_0\|_{L^p(0,T)}
    <\|W_\eps^{\mathrm C}-W_0\|_{L^p(0,T)}.
\]
\end{proposition}

The proof is given in Appendix~\ref{app:proof_sec_regularization_comparison}. After reversing time, the deviation inventory is the normalized cumulative integral of the Mittag--Leffler profile in \eqref{eq:regularized_normalized_deviation}. Strict concavity of this cumulative integral gives the comparison with the linear profile. A maximum principle for its fractional equation shows that it strictly decreases as the regularization parameter increases. Combining this monotonicity with Corollary~\ref{cor:cost_dirac_exact_rescalings} and the limit in Theorem~\ref{thm:regularized_zero_friction_limit} gives the remaining inequalities.

\begin{figure}[!htbp]
\centering
\includegraphics{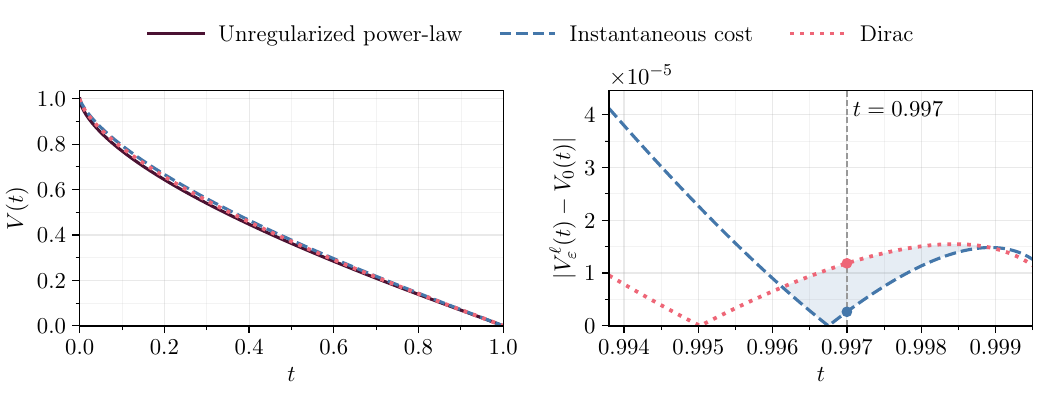}
\caption{Average inventory components (left) and their absolute errors relative to $V_0$ near $T$ (right), for $T=1$, $\alpha=0.6$, $N=10$, $\eps=0.1$, and $M=65{,}536$. The burgundy solid curve shows $V_0$; blue dashed and coral dotted curves correspond to the instantaneous-cost and Dirac regularizations, respectively. Blue shading marks where the computed instantaneous-cost error is smaller than the Dirac error. The vertical line and points indicate the comparison at $t=0.997$.}
\label{fig:cost_dirac_average_pointwise}
\end{figure}

\begin{remark}[Pointwise comparison in the average component]\label{rem:comparison_average_pointwise}
We use the configuration of Figure~\ref{fig:cost_dirac_component_comparison}: $N=10$, $\alpha=0.6$, $T=1$, and $\eps=0.1$. The table below compares the absolute inventory errors at $t=0.997$. Here $\widehat V_{\eps,M}^\ell$ denotes the discrete inventory computed with $M$ uniform cells as in Appendix~\ref{app:regularized_numerics}. Only $M$ varies; the regularization parameter remains fixed.
\begin{center}
\renewcommand{\arraystretch}{1.2}
\begin{tabular}{rcc}
\hline
$M$ & $|\widehat V_{\eps,M}^{\mathrm C}(0.997)-V_0(0.997)|$ & $|\widehat V_{\eps,M}^{\mathrm D}(0.997)-V_0(0.997)|$ \\
\hline
$2{,}048$ & $3.860\times10^{-6}$ & $1.370\times10^{-5}$ \\
$4{,}096$ & $3.162\times10^{-6}$ & $1.263\times10^{-5}$ \\
$8{,}192$ & $2.861\times10^{-6}$ & $1.215\times10^{-5}$ \\
$16{,}384$ & $2.736\times10^{-6}$ & $1.195\times10^{-5}$ \\
$32{,}768$ & $2.688\times10^{-6}$ & $1.187\times10^{-5}$ \\
$65{,}536$ & $2.668\times10^{-6}$ & $1.184\times10^{-5}$ \\
\hline
\end{tabular}
\end{center}
The ordering persists under refinement, providing numerical evidence that the Dirac regularization need not have the smaller pointwise inventory error in the average component. Figure~\ref{fig:cost_dirac_average_pointwise} illustrates this comparison.
\end{remark}

\subsection{Comparison of trading-rate profiles}

For the trading-rate profiles, the Dirac regularization has the smaller $L^2$ error whenever the corresponding unregularized profile is square-integrable.

\begin{proposition}[Comparison of rates in $L^2$]\label{prop:comparison_L2_rates}
Set $\alpha_c(N):=\pi^{-1}\arccos(N^{-1})$. For every $\eps>0$,
\begin{align*}
    \|\mathfrak f_{(1+N^{-1})\eps}-\phi_{\alpha,\sigma}\|_2
    &<\|\mathfrak f_{2\eps}-\phi_{\alpha,\sigma}\|_2,
    &&\alpha>\alpha_c(N),\\
    \|\mathfrak g_\eps-\psi_\alpha\|_2
    &<\|\mathfrak g_{2N\eps}-\psi_\alpha\|_2,
    &&\alpha>\frac12.
\end{align*}
These conditions are exactly those for $\phi_{\alpha,\sigma}$ and $\psi_\alpha$, respectively, to belong to $L^2(0,T)$. At or below the corresponding threshold, both errors have infinite $L^2$ norm.
\end{proposition}

The proof is given in Appendix~\ref{app:proof_sec_regularization_comparison}. For each profile, we compare its normalized equations at two positive regularization parameters. When the unregularized profile belongs to $L^2(0,T)$, we use the strict positivity of the power-law quadratic form to show that the $L^2$ error is strictly increasing in the regularization parameter. Applying this monotonicity at the displayed parameters gives the inequalities. The thresholds follow from the endpoint powers in \eqref{eq:powerlaw_basis_functions} and the relation \eqref{eq:sigma_equation_equilibria}.

For the parameters of Figure~\ref{fig:cost_dirac_component_comparison} and Remark~\ref{rem:comparison_average_pointwise}, both comparisons apply: $\alpha=0.6>\alpha_c(10)\approx0.468$ and $\alpha>1/2$. Thus both Dirac trading-rate profiles have smaller $L^2$ errors, while the computed average-inventory error at $t=0.997$ is smaller for the instantaneous-cost regularization. An $L^2$ comparison of rate errors does not imply a pointwise comparison of their cumulative integrals.

\FloatBarrier

\section{Comparison with the Obizhaeva--Wang Equilibrium}
\label{sec:ow_powerlaw_numerical_comparison}

We now compare the unregularized power-law equilibrium of Theorem~\ref{thm:hard_equilibrium_explicit} with the exponential Obizhaeva--Wang equilibrium with block costs in \cite[Theorem~4.5]{CampbellNutz2026}. The exponential game has no equilibrium without additional costs unless all initial inventories are zero; suitable costs on initial and terminal block trades restore existence. In the power-law game, the singularity of $K_\alpha$ at the origin can be viewed as an intrinsic regularization: nonzero block trades would have infinite self-impact cost, and an equilibrium exists without additional trading costs. This difference motivates comparing the resulting liquidation paths. To compare the equilibrium inventories on a common basis, we first calibrate the kernels to represent comparable overall strength and persistence of price impact over $[0,T]$. We then compare their average and deviation inventory components.

\subsection{Kernel calibration}

We use the subscript $\mathrm{OW}$ to denote quantities associated with the Obizhaeva--Wang game. We retain the power-law kernel $K_\alpha(t)=t^{-\alpha}$ from Section~\ref{sec:prob.formulation}, with decay exponent $\alpha$, and write the exponential kernel as
\begin{equation}\label{eq:ow_comparison_kernel}
    K_{\mathrm{OW}}(t):=\lambda_{\mathrm{OW}}e^{-\rho t},\qquad t\in[0,T],
\end{equation}
where $\rho>0$ is the exponential decay rate and $\lambda_{\mathrm{OW}}>0$ is the impact scale. For either kernel $G$, define its total mass and mean lag by
\begin{equation}\label{eq:ow_kernel_moments}
    M_G:=\int_0^T G(t)\,dt,\qquad m_G:=\frac{\int_0^T tG(t)\,dt}{M_G}.
\end{equation}
The mean lag averages the elapsed time $t$ with weights $G(t)/M_G$, providing a measure of how long impact persists over $[0,T]$. We choose $\rho$ and $\lambda_{\mathrm{OW}}$ so that $M_{K_{\mathrm{OW}}}=M_{K_\alpha}$ and $m_{K_{\mathrm{OW}}}=m_{K_\alpha}$. The mean-lag condition determines the exponential decay rate $\rho$, and mass matching then fixes the impact scale $\lambda_{\mathrm{OW}}$:
\begin{equation}\label{eq:ow_kernel_calibration}
    \frac1\rho-\frac{T}{e^{\rho T}-1}=T\frac{1-\alpha}{2-\alpha},\qquad \lambda_{\mathrm{OW}}=\frac{\rho T^{1-\alpha}}{(1-\alpha)(1-e^{-\rho T})}.
\end{equation}
The calibration conditions in \eqref{eq:ow_kernel_calibration} determine a unique positive pair $(\rho,\lambda_{\mathrm{OW}})$. The calibration formulas and the OW inventory components are detailed in Appendix~\ref{app:ow_powerlaw_comparison_details}.

This calibration provides a common execution-cost benchmark: when all traders follow the time-weighted average price (TWAP) trading profile $u_t^i=x^i/T$, each trader incurs the same transient-impact cost under both kernels. Under the average-order-flow convention of \eqref{eq:objective_def}, this cost for trader $i$ is
\begin{equation}\label{eq:ow_twap_impact_comparison}
    \frac{x^i\bar x}{T^2}\int_0^T(T-t)G(t)\,dt=\frac{x^i\bar x}{T^2}M_G(T-m_G).
\end{equation}
Thus matching the two moments in \eqref{eq:ow_kernel_moments} gives the same value in \eqref{eq:ow_twap_impact_comparison} for both kernels. TWAP incurs no endpoint block costs and we use its normalized inventory $L(t):=1-t/T$ as a reference in the comparison.

For the parameters $\alpha=0.6$, $T=1$, and $N=10$ used in Figure~\ref{fig:cost_dirac_component_comparison}, \eqref{eq:ow_kernel_calibration} gives
\begin{equation}\label{eq:ow_calibrated_parameters}
    \rho\approx2.915,\qquad \lambda_{\mathrm{OW}}\approx7.706.
\end{equation}
The common kernel mass is $2.5$, the common mean lag is $2/7$, and the common factor $\int_0^T(T-t)G(t)\,dt$ in \eqref{eq:ow_twap_impact_comparison} is $25/14$.

\subsection{Comparison of inventory components}

We retain the power-law components $V_0,W_0$ from \eqref{eq:comparison_limiting_inventories} and denote the corresponding OW components by $V_{\mathrm{OW}},W_{\mathrm{OW}}$. The OW equilibrium inventories then have the decomposition
\begin{equation}\label{eq:ow_inventory_decomposition}
    X_t^{i,\mathrm{OW},*}=\bar xV_{\mathrm{OW}}(t)+(x^i-\bar x)W_{\mathrm{OW}}(t),\qquad t\in[0,T].
\end{equation}
We use the endpoint block costs prescribed in \cite[Theorem~4.5]{CampbellNutz2026}. Since \cite{CampbellNutz2026} uses aggregate order flow, its impact coefficient is $\lambda_{\mathrm{OW}}/N$ under our average-order-flow convention. The component $V_{\mathrm{OW}}$ has an initial block, while $W_{\mathrm{OW}}$ has a terminal block. Values at $0$ are taken after the initial block; both components equal one at $0-$ and zero after liquidation at $T$.

\begin{figure}[!htbp]
\centering
\includegraphics{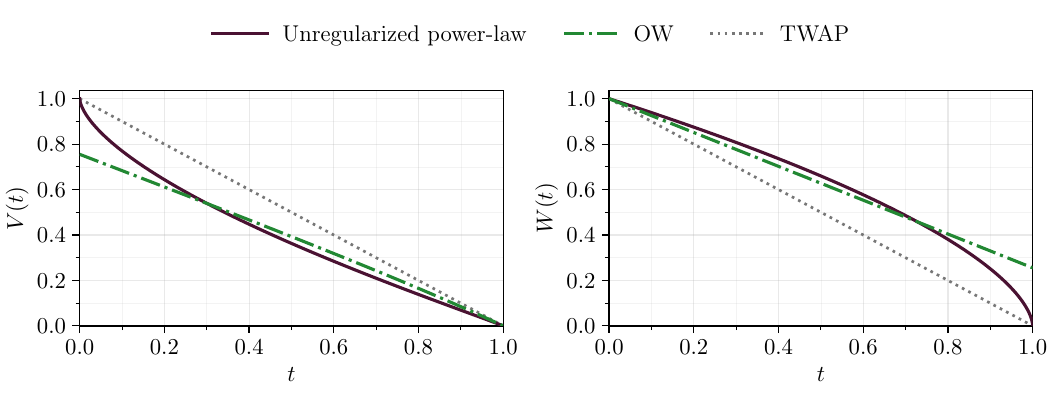}
\caption{Normalized average (left) and deviation (right) inventory components for $\alpha=0.6$, $T=1$, and $N=10$, with the OW parameters in \eqref{eq:ow_calibrated_parameters}. Burgundy solid curves show the unregularized power-law components; green dash-dotted curves show the OW components; gray dotted lines show the TWAP reference $L(t)=1-t/T$. 
}
\label{fig:ow_powerlaw_component_comparison}
\end{figure}

Figure~\ref{fig:ow_powerlaw_component_comparison} compares these components with $V_0,W_0$ and the TWAP reference $L$. 

In this calibrated example, both average components retain less inventory than TWAP over most of the horizon. The OW component achieves this through its initial block, while the power-law component uses the integrable initial singularity of $\phi_{\alpha,\sigma}$ in \eqref{eq:powerlaw_basis_functions}. Moreover, although Figure~\ref{fig:ow_powerlaw_component_comparison} may suggest that the power-law average component lies below the TWAP inventory throughout $(0,T)$, it exceeds it sufficiently close to $T$. Indeed, $V_0(t)$ is asymptotically proportional to $(T-t)^{\alpha+\sigma}$ as $t\uparrow T$, whereas $L(t)=(T-t)/T$. Since $\sigma\in(0,1-\alpha)$, we have $\alpha+\sigma<1$.

Both deviation components retain more inventory than TWAP on $(0,T)$. The OW component liquidates its remaining deviation through a terminal block, whereas $W_0$ reaches zero continuously with the integrable terminal singularity of $\psi_\alpha$ in \eqref{eq:powerlaw_basis_functions}. These differences reflect both the kernel shapes and the additional endpoint block costs in the OW game.
\FloatBarrier
\appendix
\section{Finite-energy spaces and notation}\label{app:notation}

This appendix provides a common reference for the unrestricted spaces of trading rates and the notation used throughout the paper.

\noindent\textbf{Unrestricted spaces.}
With $E_\alpha$ as in \eqref{eq:fin_energy}, we introduce the following spaces of trading rates without imposing terminal liquidation:
\begin{align*}
    \cD_\alpha
    &:= \{f:[0,T]\to\R \text{ Borel measurable}:
        E_\alpha(f)<\infty\},\\
    \cU_\alpha
    &:= \{u:\Omega\times[0,T]\to\R
        \text{ progressively measurable}:
        \E[E_\alpha(u)]<\infty\},\\
    \cU_2
    &:= \{u:\Omega\times[0,T]\to\R
        \text{ progressively measurable}:
        \E[{\textstyle\int_0^T |u_t|^2\,dt}]<\infty\}.
\end{align*}
By Lemma~\ref{lem:wellposedness_interaction}\ref{lem:wellposedness_interaction_L2} in Appendix~\ref{app:kernel_estimates}, square integrability implies finite power-law energy. In particular, $L^2(0,T)\subseteq\cD_\alpha$ and $\cU_2\subseteq\cU_\alpha$ for any $\alpha\in(0,1)$. We regard each $f\in\cD_\alpha$ as a deterministic element of $\cU_\alpha$ by setting $u_t(\omega)=f_t$. The deterministic subclass of $\cU_2$ is identified with $L^2(0,T)$. For initial inventory $x\in\R$, imposing the terminal liquidation constraint on these spaces gives the corresponding admissible classes introduced in Definition~\ref{def:admissible_rates}.

\medskip
\noindent\textbf{Bracket and norm notation.}
For measurable functions $f,g:[0,T]\to\R$ such that $fg\in L^1(0,T)$, we write
\[
    \langle f,g\rangle:=\int_0^T f_tg_t\,dt.
\]
For $f,g\in L^2(0,T)$, this is the usual inner product, and we write $\|f\|_2:=\langle f,f\rangle^{1/2}$ for the associated norm.

For jointly measurable processes $u$ and $v$, we use the same brackets pathwise whenever $u(\omega,\cdot)v(\omega,\cdot)\in L^1(0,T)$ for $\mathbb P$-a.e. $\omega$.

\medskip
\noindent\textbf{Symmetric energy form.}
For $f,g\in\cD_\alpha$, define
\begin{equation}\label{eq:symmetric_energy_form}
    (f,g)_\alpha:=\frac12\int_0^T\int_0^T|t-s|^{-\alpha}f_tg_s\,ds\,dt.
\end{equation}
The integral is absolutely convergent by \eqref{eq:deterministic_mixed_energy_bound}. Proposition~\ref{prop:reg_energy_space} establishes that this form is an inner product on $\cD_\alpha$.

\medskip
\noindent\textbf{Fourier-transform convention.}
For $h\in L^1(\R)$, we use
\begin{equation}\label{eq:fourier_convention}
    \widehat h(\xi):=\int_\R e^{-i\xi t}h(t)\,dt,\qquad \xi\in\R.
\end{equation}

\section{Energy estimates for the power-law kernel}
\label{app:kernel_estimates}

We derive the energy estimates used in the analysis of the game and its regularizations. Since these estimates do not require terminal liquidation, we state them on the unrestricted spaces introduced in Appendix~\ref{app:notation}.

Recall the definition of $Q_\alpha$ in \eqref{eq:powerlaw_quadratic_form}. For every $u\in\cU_\alpha$, symmetry of the kernel gives
\[
    Q_\alpha(u)
    = \frac12\int_0^T\int_0^T |t-s|^{-\alpha}u_tu_s\,ds\,dt
    = \langle u,\Kop u\rangle
    \qquad \mathbb P\text{-a.s.}
\]

The mixed-energy estimate below uses the strict positivity of $Q_\alpha$ established in Proposition~\ref{prop:powerlaw_admissible}, whose proof is given in Appendix~\ref{app:pos}.

\begin{lemma}[Energy estimates and vector space structure]\label{lem:wellposedness_interaction}
Let $u,v\in\cU_\alpha$.
\begin{enumerate}[label=(\roman*), ref=(\roman*)]
    \item\label{lem:wellposedness_interaction_L1}
    We have $\cD_\alpha\subset L^1(0,T)$ and $u(\omega,\cdot)\in\cD_\alpha$ for $\mathbb P$-a.e. $\omega$. Moreover,
    \begin{equation}\label{eq:L2_turnover_bound}
        \E\Big[\Big(\int_0^T |u_t|\,dt\Big)^2\Big]
        \le T^\alpha\E[E_\alpha(u)]<\infty.
    \end{equation}

    \item\label{lem:well_posedness_Volt_integral}
    The Volterra integral in \eqref{eq:price_impact_op} satisfies
    \[
        \int_0^t (t-s)^{-\alpha}|u_s(\omega)|\,ds<\infty
        \qquad\text{for }(\mathbb P\otimes dt)\text{-a.e. }(\omega,t).
    \]

    \item\label{lem:wellposedness_interaction_L2}
    The operators $\Kop$ and $\Kadj$ are bounded on $L^2(0,T)$. For every $f\in L^2(0,T)$,
    \begin{equation}\label{eq:regularized_young_bound}
        \max\{\|\Kop f\|_2,\|\Kadj f\|_2\}
        \le
        \frac{T^{1-\alpha}}{1-\alpha}\|f\|_2
    \end{equation}
    and
    \begin{equation}\label{eq:L2_controls_energy_regularized}
        E_\alpha(f)
        \le
        \frac{2T^{1-\alpha}}{1-\alpha}\|f\|_2^2.
    \end{equation}
    In particular, $L^2(0,T)\subseteq\cD_\alpha$. Applying the estimate pathwise and taking expectations gives $\cU_2\subseteq\cU_\alpha$. Indeed, for every $w\in\cU_2$,
    \[
        \E[E_\alpha(w)]
        \le
        \frac{2T^{1-\alpha}}{1-\alpha}
        \E\Big[\int_0^T |w_t|^2\,dt\Big]
        <\infty.
    \]
    \item\label{lem:wellposedness_interaction_cross}
    The interaction term $\langle u,\Kop v\rangle$ is well defined a.s. and belongs to $L^1(\Omega)$. More precisely,
    \begin{equation}\label{eq:kernel_CS_main}
        |\langle u,\Kop v\rangle|
        \le
        \int_0^T\int_0^T |t-s|^{-\alpha}|u_t|\,|v_s|\,ds\,dt
        \le
        \sqrt{E_\alpha(u)E_\alpha(v)}
        \qquad\text{a.s.},
    \end{equation}
    and therefore
    \begin{equation}\label{eq:L1_bound_energy}
        \E[|\langle u,\Kop v\rangle|]
        \le
        \sqrt{\E[E_\alpha(u)]\,\E[E_\alpha(v)]}<\infty.
    \end{equation}

    \item\label{lem:wellposedness_interaction_convex}
    The classes $\cD_\alpha$, $\cU_\alpha$, and $\cU_2$ are vector spaces. In particular, for $(u^1,\dots,u^N)\in\cU_\alpha^N$,
    \[
        N^{-1}\sum_{j=1}^N u^j\in\cU_\alpha,
    \]
    and the same statement holds with $\cU_\alpha$ replaced by $\cU_2$. Moreover, for every $x\in\R$, the admissible classes $\mathcal A_\alpha^{\mathrm{det}}(x)$, $\mathcal A_\alpha(x)$, $\mathcal A_2^{\mathrm{det}}(x)$, and $\mathcal A_2(x)$ are affine and hence convex.

\end{enumerate}
\end{lemma}

\begin{proof}[Proof of Lemma~\ref{lem:wellposedness_interaction}]
For part~\ref{lem:wellposedness_interaction_L1}, the bound $|t-s|^{-\alpha}\ge T^{-\alpha}$ for $s\ne t$ and Tonelli's theorem give, for every $f\in\cD_\alpha$,
\begin{equation}\label{eq:L1_control_by_energy}
    \Big(\int_0^T |f_t|\,dt\Big)^2
    \le T^\alpha E_\alpha(f)<\infty.
\end{equation}
Thus $\cD_\alpha\subset L^1(0,T)$. Since $\E[E_\alpha(u)]<\infty$, the paths of $u$ belong to $\cD_\alpha$ almost surely. Applying \eqref{eq:L1_control_by_energy} pathwise and taking expectations proves \eqref{eq:L2_turnover_bound}.

For part~\ref{lem:well_posedness_Volt_integral}, fix $f\in\cD_\alpha$. Tonelli's theorem gives
\[
    \int_0^T\int_0^t (t-s)^{-\alpha}|f_s|\,ds\,dt
    =\frac{1}{1-\alpha}\int_0^T (T-s)^{1-\alpha}|f_s|\,ds<\infty,
\]
where finiteness follows from $f\in L^1(0,T)$ by part~\ref{lem:wellposedness_interaction_L1}. Thus the inner integral is finite for a.e. $t$. Applying this to the paths of $u$ gives the assertion for $(\mathbb P\otimes dt)$-a.e. $(\omega,t)$.

For part~\ref{lem:wellposedness_interaction_L2}, fix $f\in L^2(0,T)$ and denote its zero extension to $\R$ by $f_e$. Set $k(r):=r^{-\alpha}\mathbf 1_{(0,T)}(r)$, so that
\[
    \|k\|_{L^1(\R)}
    =\frac{T^{1-\alpha}}{1-\alpha}.
\]
On $(0,T)$, the convolution $k*f_e$ agrees with the integral defining $\Kop f$. Young's convolution inequality therefore gives
\[
    \|\Kop f\|_2
    \le \|k*f_e\|_{L^2(\R)}
    \le \|k\|_{L^1(\R)}\|f\|_2
    =\frac{T^{1-\alpha}}{1-\alpha}\|f\|_2.
\]
Applying the same estimate to $f(T-\cdot)$ and reversing time gives the bound for $\Kadj f$, proving \eqref{eq:regularized_young_bound}. By Tonelli's theorem, symmetry, and Cauchy--Schwarz,
\begin{align*}
    E_\alpha(f)
    =2\int_0^T |f_t|(\Kop|f|)_t\,dt
    \le 2\|f\|_2\|\Kop|f|\|_2
    \le \frac{2T^{1-\alpha}}{1-\alpha}\|f\|_2^2.
\end{align*}
This proves \eqref{eq:L2_controls_energy_regularized} and $L^2(0,T)\subseteq\cD_\alpha$. Applying the estimate pathwise and taking expectations gives the stated bound for $w\in\cU_2$.
For part~\ref{lem:wellposedness_interaction_cross}, fix $f,g\in\cD_\alpha$ and set $a_n:=|f|\wedge n$ and $b_n:=|g|\wedge n$. For every $z\in\R$, the function $a_n+zb_n$ is bounded and therefore has finite energy. Proposition~\ref{prop:powerlaw_admissible} gives
\[
    (a_n+zb_n,a_n+zb_n)_\alpha=Q_\alpha(a_n+zb_n)\ge0,
\]
where $(\cdot,\cdot)_\alpha$ is the symmetric form defined in \eqref{eq:symmetric_energy_form}.
The discriminant of this quadratic polynomial in $z$ is nonpositive, so
\[
    (a_n,b_n)_\alpha^2\le(a_n,a_n)_\alpha(b_n,b_n)_\alpha.
\]
Letting $n\uparrow\infty$ and using monotone convergence yields
\begin{equation}\label{eq:deterministic_mixed_energy_bound}
    \int_0^T\int_0^T |t-s|^{-\alpha}|f_t|\,|g_s|\,ds\,dt
    \le \sqrt{E_\alpha(f)E_\alpha(g)}.
\end{equation}
For $u,v\in\cU_\alpha$, part~\ref{lem:wellposedness_interaction_L1} gives $u(\omega,\cdot),v(\omega,\cdot)\in\cD_\alpha$ for $\mathbb P$-a.e. $\omega$. By the definition of $\Kop$ and \eqref{eq:deterministic_mixed_energy_bound},
\begin{align*}
    \int_0^T |u_t(\Kop v)_t|\,dt
    &\le \int_0^T\int_0^t (t-s)^{-\alpha}|u_t|\,|v_s|\,ds\,dt\\
    &\le \int_0^T\int_0^T |t-s|^{-\alpha}|u_t|\,|v_s|\,ds\,dt\\
    &\le \sqrt{E_\alpha(u)E_\alpha(v)}
    \qquad\text{a.s.}
\end{align*}
Thus $\langle u,\Kop v\rangle$ is well defined and satisfies \eqref{eq:kernel_CS_main}. Taking expectations and applying Cauchy--Schwarz gives \eqref{eq:L1_bound_energy}.

For part~\ref{lem:wellposedness_interaction_convex}, let $f,g\in\cD_\alpha$ and $a,b\in\R$. Applying the triangle inequality gives
\begin{align*}
    |af_t+bg_t|\,|af_s+bg_s|
    &\le (|a||f_t|+|b||g_t|)
         (|a||f_s|+|b||g_s|)\\
    &= a^2|f_t||f_s|
       +|ab|(|f_t||g_s|+|g_t||f_s|)
       +b^2|g_t||g_s|.
\end{align*}
We multiply by $|t-s|^{-\alpha}$ and integrate over $[0,T]^2$. By \eqref{eq:fin_energy}, the first and last terms give $a^2E_\alpha(f)$ and $b^2E_\alpha(g)$, respectively. The two mixed terms have the same integral by symmetry of the kernel under interchange of $s$ and $t$. Hence
\begin{align*}
    E_\alpha(af+bg)
    &\le a^2E_\alpha(f)
         +2|ab|\int_0^T\!\int_0^T |t-s|^{-\alpha}|f_t||g_s|\,ds\,dt
         +b^2E_\alpha(g)\\
    &\le a^2E_\alpha(f)
         +2|ab|\sqrt{E_\alpha(f)E_\alpha(g)}
         +b^2E_\alpha(g)\\
    &= \Big(|a|\sqrt{E_\alpha(f)}+|b|\sqrt{E_\alpha(g)}\Big)^2,
\end{align*}
where the second inequality follows from \eqref{eq:deterministic_mixed_energy_bound}. Taking square roots yields
\[
    \sqrt{E_\alpha(af+bg)}
    \le |a|\sqrt{E_\alpha(f)}+|b|\sqrt{E_\alpha(g)}.
\]
Thus $af+bg\in\cD_\alpha$, so $\cD_\alpha$ is a vector space. Now let $u,v\in\cU_\alpha$. By part~\ref{lem:wellposedness_interaction_L1}, their paths belong to $\cD_\alpha$ almost surely. Applying the preceding estimate to these paths gives
\[
    \sqrt{E_\alpha(au+bv)}
    \le |a|\sqrt{E_\alpha(u)}+|b|\sqrt{E_\alpha(v)}
    \qquad\text{a.s.}
\]
Taking $L^2(\Omega)$-norms and applying the triangle inequality yields
\[
    (\E[E_\alpha(au+bv)])^{1/2}
    \le |a|(\E[E_\alpha(u)])^{1/2}
       +|b|(\E[E_\alpha(v)])^{1/2}
    <\infty.
\]
Since $au+bv$ is also progressively measurable, it belongs to $\cU_\alpha$. Thus $\cU_\alpha$ is a vector space and contains the average of any $N$ of its elements.

For $u,v\in\cU_2$ and $a,b\in\R$, we also have
\[
    \E\Big[\int_0^T |au_t+bv_t|^2\,dt\Big]
    \le
    2a^2\E\Big[\int_0^T |u_t|^2\,dt\Big]
    +2b^2\E\Big[\int_0^T |v_t|^2\,dt\Big]
    <\infty.
\]
Thus $\cU_2$ is also a vector space.

Finally, the terminal liquidation constraint fixes the value of the linear map $f\mapsto\int_0^T f_t\,dt$ on $\cD_\alpha$ and $L^2(0,T)$, and of its pathwise counterpart on $\cU_\alpha$ and $\cU_2$. For every $x\in\R$, the constant rate $x/T$ has finite energy, is square-integrable, and integrates to $x$. The corresponding level sets at $x$ are therefore nonempty and affine.
\end{proof}

\section{Proofs for Section~\ref{sec:prob.formulation}}\label{app:proof_sec_one}

\subsection{Expected profit and loss}\label{app:mtg_red_app}

\begin{proof}[Proof of Proposition~\ref{prop:martingale_reduction}]
Fix $i\in\{1,\dots,N\}$ and an admissible profile $\bu=(u^1,\dots,u^N)\in\prod_{j=1}^N\mathcal A_\alpha(x^j)$. Recall that the profit and loss in \eqref{eq:pnl_def} can be written as
\[
    \Pi^i(u^i;\bu^{-i})
    =\int_0^T u_t^i P_t\,dt
     -\int_0^T u_t^i(\Kop\bar u)_t\,dt.
\]
By Lemma~\ref{lem:wellposedness_interaction}, $\bar u\in\cU_\alpha$ and the impact term $-\int_0^T u_t^iI_t\,dt=-\langle u^i,\Kop\bar u\rangle$ belongs to $L^1(\Omega)$.

To evaluate the first term, recall that the assumptions on $P$ imply that it is a square-integrable martingale on $[0,T]$. By Cauchy--Schwarz, Doob's inequality, and \eqref{eq:L2_turnover_bound},
\[
    \E\Big[\sup_{0\le t\le T}|P_t|\int_0^T |u_t^i|\,dt\Big]
    \le
    \Big(\E\Big[\sup_{0\le t\le T}|P_t|^2\Big]\Big)^{1/2}
    \Big(\E\Big[\Big(\int_0^T |u_t^i|\,dt\Big)^2\Big]\Big)^{1/2}
    <\infty.
\]
This bound gives the integrability of $\Pi^i(u^i;\bu^{-i})$ and justifies the use of Fubini's theorem below. Since $u_t^i$ is $\mathcal F_t$-measurable and $P_t=\E[P_T\mid\mathcal F_t]$, we have $\E[u_t^iP_t]=\E[u_t^iP_T]$ for Lebesgue-a.e. $t$. Using the liquidation constraint $\int_0^T u_t^i\,dt=x^i$ a.s., we obtain
\[
    \E\Big[\int_0^T u_t^iP_t\,dt\Big]
    =\int_0^T \E[u_t^iP_T]\,dt
    =\E\Big[P_T\int_0^T u_t^i\,dt\Big]
    =x^i\E[P_T]
    =x^i\E[P_0].
\]
Substituting this identity into the expected profit and loss gives \eqref{eq:martingale_reduction}.
\end{proof}

\subsection{Strict positivity of the power-law quadratic form}\label{app:pos}

\begin{proof}[Proof of Proposition~\ref{prop:powerlaw_admissible}]
We start with part~\ref{prop:strict_pos_quad_form_i}. Let $f\in\cD_\alpha\setminus\{0\}$. By \eqref{eq:L1_control_by_energy}, $f\in L^1(0,T)$. Denote by $f_e$ the zero extension of $f$ to $\R$ and define the finite signed measure \( \mu(dt):=f_e(t)\,dt \) on $\R$. Since $f\in\cD_\alpha$,
\begin{equation}\label{eq:proof_appendix_finite_energy}
    \int_\R\int_\R |t-s|^{-\alpha}\,|\mu|(dt)|\mu|(ds)
    =
    E_\alpha(f)
    <\infty.
\end{equation}
Moreover, $|\mu|\otimes|\mu|$ does not charge the diagonal because $\mu$ is absolutely continuous with respect to Lebesgue measure. We use the Laplace representation of the power kernel
\begin{equation}\label{eq:laplace_power_kernel}
    r^{-\alpha}
    =
    \frac1{\Gamma(\alpha)}
    \int_0^\infty e^{-xr}x^{\alpha-1}\,dx,
    \qquad r>0.
\end{equation}
By \eqref{eq:proof_appendix_finite_energy}, \eqref{eq:laplace_power_kernel}, and Fubini's theorem,
\begin{align}
    2Q_\alpha(f)
    &=
    \int_\R\int_\R |t-s|^{-\alpha}\,\mu(dt)\mu(ds)
    \nonumber\\
    &=
    \frac1{\Gamma(\alpha)}
    \int_0^\infty x^{\alpha-1}
    \left(
        \int_\R\int_\R e^{-x|t-s|}\,\mu(dt)\mu(ds)
    \right)dx .
    \label{eq:laplace_reduction_Q_alpha}
\end{align}

Fix $x>0$ and set $g_x(r):=e^{-x|r|}$. Using the Fourier-transform convention \eqref{eq:fourier_convention} and splitting the integral at the origin gives
\begin{align}
    \widehat g_x(\xi)
    &=
    \int_{-\infty}^0 e^{-i\xi r}e^{xr}\,dr
    +
    \int_0^\infty e^{-i\xi r}e^{-xr}\,dr
    \nonumber\\
    &=
    \int_0^\infty e^{-(x-i\xi)y}\,dy
    +
    \int_0^\infty e^{-(x+i\xi)r}\,dr
    \nonumber\\
    &=
    \frac1{x-i\xi}+\frac1{x+i\xi}
    =
    \frac{2x}{x^2+\xi^2}.
    \label{eq:fourier_transform_gx}
\end{align}
Here, in the first integral, we used the change of variables $y=-r$. In particular, $\widehat g_x(\xi)>0$ for every $\xi\in\R$, and $\widehat g_x\in L^1(\R)$.

Since $\widehat g_x\in L^1(\R)$, Fourier inversion gives
\begin{equation}\label{eq:fourier_inversion_gx}
    g_x(t-s)
    =
    \frac1{2\pi}
    \int_\R e^{i\xi(t-s)}\widehat g_x(\xi)\,d\xi .
\end{equation}
Because $\mu$ is finite and $\widehat g_x\in L^1(\R)$, we may integrate \eqref{eq:fourier_inversion_gx} with respect to $\mu(dt)\mu(ds)$ and use Fubini:
\begin{align}
    \int_\R\int_\R g_x(t-s)\,\mu(dt)\mu(ds)
    &=
    \frac1{2\pi}
    \int_\R
    \widehat g_x(\xi)
    \left(
        \int_\R\int_\R e^{i\xi(t-s)}\,\mu(dt)\mu(ds)
    \right)d\xi
    \nonumber\\
    &=
    \frac1{2\pi}
    \int_\R
    \widehat g_x(\xi)
    \Big(
        \int_\R e^{i\xi t}\,\mu(dt)
    \Big)
    \Big(
        \int_\R e^{-i\xi s}\,\mu(ds)
    \Big)d\xi .
    \label{eq:fourier_product_step}
\end{align}
Define \( \widehat\mu(\xi):=\int_\R e^{-i\xi t}\,\mu(dt) \). Since $\mu$ is real-valued, \( \int_\R e^{i\xi t}\,\mu(dt)=\widehat\mu(-\xi) =\overline{\widehat\mu(\xi)} \). Combining this identity with \eqref{eq:fourier_transform_gx} and \eqref{eq:fourier_product_step}, we obtain
\begin{align}
    \int_\R\int_\R g_x(t-s)\,\mu(dt)\mu(ds)
    &=
    \frac1{2\pi}
    \int_\R
    \widehat g_x(\xi)|\widehat\mu(\xi)|^2\,d\xi
    \nonumber\\
    &=
    \frac1{2\pi}
    \int_\R
    \frac{2x}{x^2+\xi^2}
    |\widehat\mu(\xi)|^2\,d\xi
    \ge0.
    \label{eq:fourier_positive_definite_step}
\end{align}

We now show that the inequality is strict. If the quantity in \eqref{eq:fourier_positive_definite_step} were zero for some $x>0$, then $\widehat\mu(\xi)=0$ for Lebesgue-a.e. $\xi$, because \(2x/(x^2+\xi^2)>0\) for every \(\xi\in\R\). Since $\mu$ is finite, $\widehat\mu$ is continuous; hence $\widehat\mu\equiv0$. By uniqueness of Fourier transforms of finite signed measures, $\mu=0$. This contradicts $f\ne0$ in \(L^1(0,T)\). Therefore
\begin{equation}\label{eq:strict_positive_exponential_kernel}
    \int_\R\int_\R e^{-x|t-s|}\,\mu(dt)\mu(ds)>0,
    \qquad x>0.
\end{equation}
Using \eqref{eq:strict_positive_exponential_kernel} in \eqref{eq:laplace_reduction_Q_alpha} yields \(Q_\alpha(f)>0\). This proves part~\ref{prop:strict_pos_quad_form_i}.

For part~\ref{prop:strict_pos_quad_form_ii}, let $u\in\cU_\alpha$. Since $\E[E_\alpha(u)]<\infty$, we have \(E_\alpha(u)<\infty\) a.s.; hence \(u(\omega,\cdot)\in\cD_\alpha\) for a.e. \(\omega\). Applying part~\ref{prop:strict_pos_quad_form_i} pathwise gives \(Q_\alpha(u)(\omega)\ge0\) a.s., with strict positivity for a.e. \(\omega\) such that \(u(\omega,\cdot)\ne0\) in \(L^1(0,T)\).
\end{proof}

\subsection{Strict concavity}\label{app:strict_conc_app}

\begin{proof}[Proof of Lemma~\ref{lem:strict_concavity}]
Fix $i$ and admissible opponents $\bu^{-i}\in\prod_{j\ne i}\mathcal A_\alpha(x^j)$. For $w\in\mathcal A_\alpha(x^i)$, \eqref{eq:objective_split_for_concavity} gives
\[
    J(w;\bu^{-i})
    =
    -N^{-1}\E[Q_\alpha(w)]
    -\E[\langle w,\Kop\bar u^{-i}\rangle].
\]
Let $u^{i,0},u^{i,1}\in\mathcal A_\alpha(x^i)$ be distinct and set
\[
    \delta^i:=u^{i,1}-u^{i,0},
    \qquad
    u^{i,\theta}:=(1-\theta)u^{i,0}+\theta u^{i,1},
    \qquad \theta\in(0,1).
\]
By Lemma~\ref{lem:wellposedness_interaction}, $\delta^i\in\cU_\alpha$ and $u^{i,\theta}\in\mathcal A_\alpha(x^i)$. Expanding the quadratic form gives
\[
    Q_\alpha(u^{i,\theta})
    =
    (1-\theta)Q_\alpha(u^{i,0})
    +\theta Q_\alpha(u^{i,1})
    -\theta(1-\theta)Q_\alpha(\delta^i).
\]
Also, 
\[
    \langle u^{i,\theta},\Kop\bar u^{-i}\rangle
    =
    (1-\theta)\langle u^{i,0},\Kop\bar u^{-i}\rangle
    +
    \theta\langle u^{i,1},\Kop\bar u^{-i}\rangle.
\]
Combining these two identities, we obtain
\begin{align*}
    J(u^{i,\theta};\bu^{-i})
    &=
    (1-\theta)J(u^{i,0};\bu^{-i})
    +\theta J(u^{i,1};\bu^{-i})\\
    &\quad+
    \frac{\theta(1-\theta)}{N}\E[Q_\alpha(\delta^i)].
\end{align*}
The two rates are distinct, so $\delta^i(\omega,\cdot)$ is nonzero in $L^1(0,T)$ on a set of positive probability. Proposition~\ref{prop:powerlaw_admissible} therefore gives
\[
    Q_\alpha(\delta^i)\ge0\quad\text{a.s.},
    \qquad
    \E[Q_\alpha(\delta^i)]>0.
\]
This proves strict concavity of $J$.

For the two games with additional costs, fix $\bu^{-i}\in\prod_{j\ne i}\mathcal A_2(x^j)$. The preceding argument applies on the affine subclass $\mathcal A_2(x^i)$. The instantaneous cost $\mathscr{C}_{\mathrm C}$ is convex in the trader's own rate. For the Dirac cost, the decomposition
\[
    \mathscr{C}_{\mathrm D}(w)
    =
    \frac{\eps}{N}\int_0^T |w_t|^2\,dt
    +\eps\int_0^T w_t\bar u_t^{-i}\,dt
\]
also gives convexity in $w$, since the first term is quadratic with a positive coefficient and the second is linear. Their expectations are finite and convex on $\mathcal A_2(x^i)$. Subtracting either expected cost from $J$ therefore preserves strict concavity, proving the result for $J_{\mathrm C}$ and $J_{\mathrm D}$.
\end{proof}

\subsection{Uniqueness and deterministic reduction}\label{app:uniqueness_and_det_reduction}

\begin{proof}[Proof of Proposition~\ref{prop:uniqueness_NE}]
Fix one of the three games and denote its objective by $J_\cdot$. Suppose that $\bu=(u^1,\dots,u^N)$ and $\bv=(v^1,\dots,v^N)$ are two Nash equilibria in the corresponding admissible class. Set
\[
    \delta^i:=v^i-u^i,
    \qquad
    \bar\delta:=N^{-1}\sum_{j=1}^N\delta^j.
\]
For $\theta\in[0,1]$, define
\[
    u^{i,\theta}:=u^i+\theta\delta^i,
    \qquad
    v^{i,\theta}:=v^i-\theta\delta^i.
\]
By Lemma~\ref{lem:wellposedness_interaction}, the admissible classes are affine, so these rates are feasible deviations.

Define
\[
    \Phi(\theta)
    :=
    \sum_{i=1}^N
    \Big(
        J_\cdot(u^{i,\theta};\bu^{-i})
        +
        J_\cdot(v^{i,\theta};\bv^{-i})
    \Big).
\]
The Nash equilibrium inequalities give $\Phi(\theta)\le\Phi(0)$ for every $\theta\in[0,1]$. Taking the right derivative at zero, we obtain
\[
    \Phi_+'(0)
    \le0.
\]

We first compute the contribution from the original objective $J$. Differentiating at \(\theta=0\) and using bilinearity, the self-interaction terms contribute
\[
    2N^{-1}\sum_{i=1}^N\E[Q_\alpha(\delta^i)].
\]
The cross-interaction terms contribute
\begin{align*}
    \sum_{i=1}^N
    \E[\langle\delta^i,\Kop(\bar v^{-i}-\bar u^{-i})\rangle]
    &=
    \sum_{i=1}^N
    \E[
        \langle\delta^i,
        \Kop(\bar\delta-N^{-1}\delta^i)\rangle
    ] 
    =
    N\E[Q_\alpha(\bar\delta)]
    -
    N^{-1}\sum_{i=1}^N\E[Q_\alpha(\delta^i)].
\end{align*}
Combining these two contributions, the part of $\Phi_+'(0)$ coming from $J$ is
\[
    N^{-1}\sum_{i=1}^N\E[Q_\alpha(\delta^i)]
    +N\E[Q_\alpha(\bar\delta)].
\]
For $J_{\mathrm C}$, differentiating the additional terms $-\E[\mathscr{C}_{\mathrm C}]$ contributes
\[
    2\eps\sum_{i=1}^N
    \E\Big[\int_0^T|\delta_t^i|^2\,dt\Big]\ge0.
\]
For $J_{\mathrm D}$, the corresponding contribution is
\begin{align*}
    &\eps\sum_{i=1}^N
    \E\Big[
        \int_0^T\delta_t^i
        (\bar\delta_t+N^{-1}\delta_t^i)\,dt
    \Big]=
    \eps N\E\Big[\int_0^T|\bar\delta_t|^2\,dt\Big]
    +\frac{\eps}{N}\sum_{i=1}^N
    \E\Big[\int_0^T|\delta_t^i|^2\,dt\Big]
    \ge0.
\end{align*}
These quantities are finite because the rates in both modified games belong to $\cU_2$.

Therefore, in all three games,
\begin{equation}\label{eq:Phi_derivative_final_split}
    0\ge\Phi_+'(0)
    \ge
    N^{-1}\sum_{i=1}^N\E[Q_\alpha(\delta^i)]
    +N\E[Q_\alpha(\bar\delta)].
\end{equation}
Every term on the right-hand side is nonnegative by Proposition~\ref{prop:powerlaw_admissible}. Hence $\E[Q_\alpha(\delta^i)]=0$ for every $i$. Strict positivity then implies that $\delta^i=0$ $(\mathbb P\otimes dt)$-a.e. for every $i$. Thus $\bu=\bv$, proving uniqueness.
\end{proof}

\begin{proof}[Proof of Proposition~\ref{prop:deterministic_reduction}]
Fix one of the three games and denote its objective by $J_\cdot$. Let $\bu^*$ be a deterministic Nash equilibrium in the corresponding deterministic admissible class. Fix $i$ and an arbitrary admissible stochastic deviation $u^i$. For the original game, admissibility and Lemma~\ref{lem:wellposedness_interaction} give
\[
    u^i(\omega,\cdot)\in\mathcal A_\alpha^{\mathrm{det}}(x^i)
    \qquad\text{for }\mathbb P\text{-a.e. }\omega.
\]
For either modified game, the additional condition $\E[\int_0^T|u_t^i|^2\,dt]<\infty$ implies that almost every path is square-integrable. Hence
\[
    u^i(\omega,\cdot)\in\mathcal A_2^{\mathrm{det}}(x^i)
    \qquad\text{for }\mathbb P\text{-a.e. }\omega.
\]

Viewing each such path as a deterministic rate, the deterministic Nash equilibrium property gives
\[
    J_\cdot(u^i(\omega,\cdot);\bu^{*,-i})
    \le
    J_\cdot(u^{i,*};\bu^{*,-i})
    \qquad\text{for }\mathbb P\text{-a.e. }\omega.
\]
The pathwise payoffs are integrable by the mixed-energy estimate and, for the additional costs, square integrability and Cauchy--Schwarz. Since the opponents are deterministic, taking expectations yields
\[
    J_\cdot(u^i;\bu^{*,-i})
    =
    \E\big[J_\cdot(u^i(\omega,\cdot);\bu^{*,-i})\big]
    \le
    J_\cdot(u^{i,*};\bu^{*,-i}).
\]
Since $i$ and $u^i$ were arbitrary, $\bu^*$ is a Nash equilibrium in the corresponding stochastic admissible class.
\end{proof}

\section{Proofs for Section~\ref{sec:equilibria_powerlaw}}\label{app:proof_sec_two}

\subsection{Sufficient stationarity condition}\label{app:hard_equilibrium_proofs_stat}

For \(f,g\in\cD_\alpha\), the mixed-energy estimate \eqref{eq:deterministic_mixed_energy_bound} gives absolute integrability of the corresponding double integrals. Hence the adjoint relation
\begin{equation}\label{eq:lem_power_identities_op_adjoint}
    \langle f,\Kop g\rangle=\langle \Kadj f,g\rangle,
    \qquad
    \langle f,\Kadj g\rangle=\langle \Kop f,g\rangle
\end{equation}
follows from Fubini's theorem.

\begin{proof}[Proof of Proposition~\ref{prop:hard_sufficient_stationarity}]
Fix player \(i\) and let \(h\in\cD_\alpha\) be a deterministic feasible direction, meaning \(\int_0^T h_t\,dt=0\). For every \(\eta\in\R\), the control \(v^i+\eta h\) remains in \(\mathcal A_\alpha^{\mathrm{det}}(x^i)\). Differentiating the deterministic objective at \(v^i\) in the direction \(h\) and using the adjoint identity \eqref{eq:lem_power_identities_op_adjoint} gives
\begin{equation*}
    -\langle h,
        \Kop\bar v+N^{-1}\Kadj v^i
    \rangle .
\end{equation*}
By \eqref{eq:hard_stationarity_condition}, this derivative is \(-m_i\int_0^T h_t\,dt=0\). Since the objective is strictly concave on the feasible affine space by Lemma~\ref{lem:strict_concavity}, \(v^i\) is the unique best response to \(\bv^{-i}\). This holds for every player, so \(\bv\) is a deterministic Nash equilibrium.
\end{proof}

\subsection{Explicit equilibrium construction}\label{app:equilibrium_powerlaw_identities}

In this section, we record the identities used in the construction of the equilibrium. The map \( \sigma\mapsto \sin(\pi(\alpha+\sigma))/\sin(\pi\sigma) \) is strictly decreasing on \((0,1-\alpha)\), because
\begin{equation*}
    \frac{d}{d\sigma}
    \Big(
        \frac{\sin(\pi(\alpha+\sigma))}{\sin(\pi\sigma)}
    \Big)
    =
    -\frac{\pi\sin(\pi\alpha)}{\sin^2(\pi\sigma)}
    <0.
\end{equation*}
Its limits at the endpoints are \(+\infty\) and \(0\), respectively. Hence \eqref{eq:sigma_equation_equilibria} has a unique solution \(\sigma\in(0,1-\alpha)\).

\begin{lemma}[Power-law basis identities]
\label{lem:powerlaw_basis_identities}
The functions $\phi_{\alpha,\sigma}$ and $\psi_\alpha$ defined in \eqref{eq:powerlaw_basis_functions} belong to $\cD_\alpha$ and satisfy
\begin{equation}\label{eq:mass_phi_psi}
    \int_0^T\phi_{\alpha,\sigma}(t)\,dt
    =
    \int_0^T\psi_\alpha(t)\,dt
    =1.
\end{equation}
For every $t\in(0,T)$,
\begin{equation}\label{eq:phi_constant_identity}
    (\Kop\phi_{\alpha,\sigma})_t
    +N^{-1}(\Kadj\phi_{\alpha,\sigma})_t
    =
    \frac{\alpha}{T^\alpha}B(\alpha,\sigma),
\end{equation}
and
\begin{equation}\label{eq:psi_adjoint_constant_identity}
    (\Kadj\psi_\alpha)_t
    =
    \frac{\alpha}{T^\alpha}B(\alpha,1-\alpha).
\end{equation}
Therefore,
\begin{equation}\label{eq:interaction_constants}
    \begin{aligned}
        \langle\phi_{\alpha,\sigma},
            \Kop\phi_{\alpha,\sigma}\rangle
        =
        \frac{\alpha N}{(N+1)T^\alpha}B(\alpha,\sigma),\qquad
        \langle\psi_\alpha,\Kop\phi_{\alpha,\sigma}\rangle
        =
        \frac{\alpha}{T^\alpha}B(\alpha,1-\alpha).
    \end{aligned}
\end{equation}
\end{lemma}

\begin{proof}
For better readability of the proof, let $\phi=\phi_{\alpha,\sigma}$ and $\psi=\psi_\alpha$. The change of variables $t=Tr$ gives
\begin{align*}
    \int_0^T\phi(t)\,dt
    &=
    \frac{1}{B(1-\sigma,\alpha+\sigma)}
    \int_0^1 r^{-\sigma}(1-r)^{\alpha+\sigma-1}\,dr
    =1,\\
    \int_0^T\psi(t)\,dt
    &=
    \frac{\alpha}{T^\alpha}
    \int_0^T(T-t)^{\alpha-1}\,dt
    =1,
\end{align*}
which proves \eqref{eq:mass_phi_psi}.

By Euler's reflection formula, \eqref{eq:sigma_equation_equilibria} is equivalent to
\begin{equation}\label{eq:sigma_gamma_equivalence}
    \frac{1}{N}
    =
    \frac{\Gamma(1-\sigma)\Gamma(\sigma)}
         {\Gamma(1-\alpha-\sigma)\Gamma(\alpha+\sigma)}.
\end{equation}

Fix $t\in(0,T)$ and set $x=t/T$. In the integral defining $(\Kop\phi)_t$, the substitution $s=tr$ gives
\begin{align}
    (\Kop\phi)_t
    =
    \frac{x^{1-\alpha-\sigma}}
         {T^\alpha B(1-\sigma,\alpha+\sigma)}
    \int_0^1
        r^{-\sigma}(1-r)^{-\alpha}
        (1-xr)^{\alpha+\sigma-1}\,dr
    =
    \frac{\alpha B(\alpha,\sigma)}{T^\alpha}
    \frac{B_x(1-\alpha-\sigma,\sigma)}
         {B(1-\alpha-\sigma,\sigma)},
    \label{eq:left_abel_phi_equilibria}
\end{align}
where the second equality follows by applying the first integral representation in \cite[p.~12, Sec.~II.A]{GuptaNadarajah2004} with $a=1-\alpha-\sigma$ and $b=\sigma$ and simplifying the beta factors. Here $B_z(p,q)$ denotes the incomplete beta function, defined by
\begin{equation}\label{eq:incomplete_beta}
    B_z(p,q):=\int_0^z r^{p-1}(1-r)^{q-1}\,dr,
    \qquad p,q>0,\quad z\in[0,1].
\end{equation}

For $(\Kadj\phi)_t$, we instead substitute $s=T-(T-t)r$. The same integral representation, together with \eqref{eq:sigma_gamma_equivalence}, yields
\begin{align}
    N^{-1}(\Kadj\phi)_t
    &=
    \frac{(1-x)^\sigma}
         {NT^\alpha B(1-\sigma,\alpha+\sigma)}
    \int_0^1
        r^{\alpha+\sigma-1}(1-r)^{-\alpha}
        (1-(1-x)r)^{-\sigma}\,dr
    \nonumber\\
    &=
    \frac{\alpha B(\alpha,\sigma)}{T^\alpha}
    \frac{B_{1-x}(\sigma,1-\alpha-\sigma)}
         {B(1-\alpha-\sigma,\sigma)}.
    \label{eq:right_abel_phi_equilibria}
\end{align}
Since
\[
    B_x(1-\alpha-\sigma,\sigma)
    +B_{1-x}(\sigma,1-\alpha-\sigma)
    =
    B(1-\alpha-\sigma,\sigma),
\]
adding these two expressions proves \eqref{eq:phi_constant_identity}.

For $\psi$, the substitution $s=t+(T-t)r$ gives
\begin{align*}
    (\Kadj\psi)_t
    &=
    \frac{\alpha}{T^\alpha}
    \int_t^T(s-t)^{-\alpha}(T-s)^{\alpha-1}\,ds
    =
    \frac{\alpha}{T^\alpha}
    \int_0^1r^{-\alpha}(1-r)^{\alpha-1}\,dr
    =
    \frac{\alpha}{T^\alpha}B(\alpha,1-\alpha),
\end{align*}
which proves \eqref{eq:psi_adjoint_constant_identity}.

We next verify finite energy. All beta parameters in \eqref{eq:left_abel_phi_equilibria} and \eqref{eq:right_abel_phi_equilibria} are positive, so the incomplete beta functions are bounded by their complete counterparts. Hence $\Kop\phi$ and $\Kadj\phi$ are bounded. Since both profiles are nonnegative and integrate to one, Tonelli's theorem gives
\begin{align*}
    E_\alpha(\phi)
    &=
    \int_0^T\phi(t)
        ((\Kop\phi)_t+(\Kadj\phi)_t)\,dt
    <\infty,\\
    E_\alpha(\psi)
    &=
    2\int_0^T\psi(t)(\Kadj\psi)_t\,dt
    =
    \frac{2\alpha}{T^\alpha}B(\alpha,1-\alpha)
    <\infty.
\end{align*}
Thus $\phi,\psi\in\cD_\alpha$.

Finally, multiplying \eqref{eq:phi_constant_identity} by $\phi$ and integrating, the adjoint relation \eqref{eq:lem_power_identities_op_adjoint} gives
\[
    (1+N^{-1})\langle\phi,\Kop\phi\rangle
    =
    \frac{\alpha}{T^\alpha}B(\alpha,\sigma).
\]
Similarly,
\[
    \langle\psi,\Kop\phi\rangle
    =
    \langle\Kadj\psi,\phi\rangle
    =
    \frac{\alpha}{T^\alpha}B(\alpha,1-\alpha).
\]
These are the two identities in \eqref{eq:interaction_constants}.
\end{proof}

\begin{proof}[Proof of Theorem~\ref{thm:hard_equilibrium_explicit}]
By Lemma~\ref{lem:powerlaw_basis_identities}, both $\phi_{\alpha,\sigma}$ and $\psi_\alpha$ belong to $\cD_\alpha$. Since $\cD_\alpha$ is a vector space by Lemma~\ref{lem:wellposedness_interaction}, each rate $u^{i,*}$ also belongs to $\cD_\alpha$. Moreover, \eqref{eq:mass_phi_psi} gives
\[
    \int_0^T u_t^{i,*}\,dt
    =
    \bar x+(x^i-\bar x)
    =
    x^i.
\]
Thus $u^{i,*}\in\mathcal A_\alpha^{\mathrm{det}}(x^i)$ for every $i$.

Since $\sum_{i=1}^N(x^i-\bar x)=0$, the average rate is
\begin{equation}\label{eq:average_equilibrium_rate_proof}
    \bar u_t^*=\bar x\phi_{\alpha,\sigma}(t).
\end{equation}
Using \eqref{eq:phi_constant_identity} and \eqref{eq:psi_adjoint_constant_identity}, we obtain
\begin{align*}
    (\Kop\bar u^*)_t+N^{-1}(\Kadj u^{i,*})_t
    &=
    \bar x[
        (\Kop\phi_{\alpha,\sigma})_t
        +N^{-1}(\Kadj\phi_{\alpha,\sigma})_t
    ]
    +N^{-1}(x^i-\bar x)(\Kadj\psi_\alpha)_t\\
    &=
    \frac{\alpha\bar x}{T^\alpha}B(\alpha,\sigma)
    +
    \frac{\alpha(x^i-\bar x)}{NT^\alpha}
    B(\alpha,1-\alpha).
\end{align*}
The right-hand side is constant in $t$, so \eqref{eq:hard_stationarity_condition} holds. Proposition~\ref{prop:hard_sufficient_stationarity} therefore shows that $\bu^*$ is a deterministic Nash equilibrium. By Proposition~\ref{prop:deterministic_reduction}, it is also a Nash equilibrium in $\prod_{i=1}^N\mathcal A_\alpha(x^i)$, and uniqueness follows from Proposition~\ref{prop:uniqueness_NE}.
\end{proof}

\begin{remark}[Extension to strategies of bounded variation]\label{rem:equilibrium_bounded_variation}
The inventories induced by Theorem~\ref{thm:hard_equilibrium_explicit} form the unique Nash equilibrium in the framework of~\cite[Section~6]{campbell2026randomization} under full liquidation and without additional trading costs. To account for our use of average order flow, we take $G(t)=t^{-\alpha}/N$ for $t>0$ in their framework. The equilibrium inventories are deterministic and absolutely continuous, with finite total variation by \eqref{eq:L1_control_by_energy}. Since $dX_t^{i,*}=-u_t^{i,*}\,dt$ by \eqref{eq:inventory_def}, the finite energy of $u^{i,*}$ in \eqref{eq:fin_energy} ensures admissibility under~\cite[Definition~6.2]{campbell2026randomization}.

It remains to show that no trader can lower their expected execution cost by a unilateral deviation, even if the deviating strategy has a singular continuous component. Fix trader $i$, keep the other traders' strategies unchanged and let $X^i$ be any admissible inventory process with $X^i_{0-}=x^i$ and $X_T^i=0$. Since sales reduce inventory, the change in trader $i$'s signed sales measure is
\[
    \nu(dt):=-dX_t^i-u_t^{i,*}\,dt
    =dX_t^{i,*}-dX_t^i.
\]
Both strategies liquidate the same initial inventory, so $\nu([0,T])=0$ almost surely. Moreover, $\nu$ has no atoms, including at $0$ and $T$, since finite energy excludes jumps by~\cite[Remark~6.3]{campbell2026randomization}.

We substitute $-dX_t^i=u_t^{i,*}\,dt+\nu(dt)$ into the cost functional in~\cite[Proposition~6.6, eq.~(6.2)]{campbell2026randomization} and subtract the equilibrium cost. The two cross terms in the self-impact cost coincide by symmetry of the kernel, so combining them replaces the factor $1/(2N)$ by $1/N$ in the linear term. Using \eqref{eq:price_impact_op}, \eqref{eq:adj_op_defn} and $\sum_{j\ne i}u^{j,*}=N\bar u^*-u^{i,*}$, we find that the coefficient of $\nu(dt)$ in the linear term is
\[
    \underbrace{\frac1N\Big((\Kop u^{i,*})_t+(\Kadj u^{i,*})_t\Big)}_{\text{self-impact}}
    +\underbrace{\Big((\Kop\bar u^*)_t-\frac1N(\Kop u^{i,*})_t\Big)}_{\text{impact of the other traders}}
    =(\Kop\bar u^*)_t+\frac1N(\Kadj u^{i,*})_t.
\]
Thus the change in trader $i$'s expected execution cost is
\[
    \E\left[
        \int_{(0,T)}
        \left((\Kop\bar u^*)_t+\frac1N(\Kadj u^{i,*})_t\right)\nu(dt)
        +\frac1{2N}\int_{[0,T]^2}|t-s|^{-\alpha}\,\nu(ds)\,\nu(dt)
    \right].
\]
The mixed-energy bound in~\cite[Lemma~8.7]{campbell2026randomization} ensures absolute integrability and justifies the use of Fubini's theorem.

The measure $\nu$ may charge sets of Lebesgue measure zero, so an almost-everywhere stationarity condition would not suffice. The Abel integral identities \eqref{eq:phi_constant_identity} and \eqref{eq:psi_adjoint_constant_identity} hold for every $t\in(0,T)$. Together with \eqref{eq:average_equilibrium_rate_proof}, they give \eqref{eq:hard_stationarity_condition} pointwise on $(0,T)$.  Since $\nu$ has no atoms at the endpoints, the linear term equals $m_i\nu((0,T))=m_i\nu([0,T])=0$ $\mathbb P$-a.s. By~\cite[Lemma~6.4]{campbell2026randomization}, the quadratic term is nonnegative and is strictly positive whenever $\nu\ne0$. Hence no admissible deviation lowers the expected cost. Uniqueness follows from~\cite[Theorems~5.1 and~6.8]{campbell2026randomization}.
\end{remark}
\begin{proof}[Proof of Corollary~\ref{cor:hard_objective_explicit}]
By \eqref{eq:average_equilibrium_rate_proof}, $\bar u^*=\bar x\phi_{\alpha,\sigma}$. Substituting the equilibrium rates and using \eqref{eq:interaction_constants}, we obtain
\begin{align*}
    J(u^{i,*};\bu^{*,-i})
    &=
    -\bar x^2
    \langle\phi_{\alpha,\sigma},\Kop\phi_{\alpha,\sigma}\rangle
    -\bar x(x^i-\bar x)
    \langle\psi_\alpha,\Kop\phi_{\alpha,\sigma}\rangle\\
    &=
    -\frac{\alpha N B(\alpha,\sigma)}{(N+1)T^\alpha}\bar x^2
    +\frac{\alpha B(\alpha,1-\alpha)}{T^\alpha}
        \bar x(\bar x-x^i).
\end{align*}
This proves \eqref{eq:hard_objective_explicit}.
\end{proof}

\section{Proof of Theorem~\ref{thm:regularized_equilibrium}}\label{app:reg_equilibrium_construction}

We first prove Proposition~\ref{prop:regularized_first_order_conditions} and then establish the properties of the normalized profiles used to construct the equilibria.

Recall from Lemma~\ref{lem:wellposedness_interaction}\ref{lem:wellposedness_interaction_L2} in Appendix~\ref{app:kernel_estimates} that $\Kop$ and $\Kadj$ are bounded on $L^2(0,T)$, with
\[
    \max\{\|\Kop f\|_2,\|\Kadj f\|_2\}
    \le \frac{T^{1-\alpha}}{1-\alpha}\|f\|_2,
    \qquad f\in L^2(0,T).
\]
The same lemma gives $L^2(0,T)\subseteq\cD_\alpha$, so the adjoint relation \eqref{eq:lem_power_identities_op_adjoint} applies.

\begin{proof}[Proof of Proposition~\ref{prop:regularized_first_order_conditions}]
Let $h\in L^2(0,T)$ satisfy $\int_0^T h_t\,dt=0$. Then $u^i+\theta h$ is admissible for every $\theta\in\R$. The adjoint relation gives
\[
    \left.\frac{d}{d\theta}J(u^i+\theta h;\bu^{-i})\right|_{\theta=0}
    =-\langle h,\Kop\bar u+N^{-1}\Kadj u^i\rangle.
\]
The derivative at $\theta=0$ of the additional instantaneous cost is $2\eps\langle h,u^i\rangle$. For the Dirac cost, the average rate changes from $\bar u$ to $\bar u+\theta N^{-1}h$, so the product rule gives the derivative $\eps\langle h,\bar u+N^{-1}u^i\rangle$. Subtracting these derivatives yields
\begin{align*}
    \left.\frac{d}{d\theta}J_{\mathrm C}(u^i+\theta h;\bu^{-i})\right|_{\theta=0}
    &=-\langle h,\Kop\bar u+N^{-1}\Kadj u^i+2\eps u^i\rangle,\\
    \left.\frac{d}{d\theta}J_{\mathrm D}(u^i+\theta h;\bu^{-i})\right|_{\theta=0}
    &=-\Big\langle h,\Kop\bar u+N^{-1}\Kadj u^i+\eps\bar u+\frac{\eps}{N}u^i\Big\rangle.
\end{align*}

By \eqref{eq:regularized_young_bound}, the functions paired with $h$ belong to $L^2(0,T)$. A function in this space is orthogonal to every direction with integral zero if and only if it is constant a.e. Indeed, choosing $h$ as the function minus its time average makes the inner product equal to $\|h\|_2^2$; the converse follows from $\int_0^T h_t\,dt=0$. Thus vanishing of the first variation in every feasible direction is equivalent to \eqref{eq:reg_hard_foc} or \eqref{eq:dirac_hard_foc}, respectively. This condition is necessary at a maximum and sufficient by the strict concavity established in Lemma~\ref{lem:strict_concavity}.
\end{proof}

\begin{lemma}[Normalized profiles]\label{lem:reg_normalized_profiles}
For every $\eta>0$, there exist unique functions $\mathfrak f_\eta,\mathfrak g_\eta\in L^2(0,T)$ satisfying \eqref{eq:regularized_normalized_average} and \eqref{eq:regularized_deviation_equation}, respectively. Moreover, $\mathfrak g_\eta$ admits the continuous and strictly positive representative on $[0,T]$ given by \eqref{eq:regularized_normalized_deviation}.
\end{lemma}

\begin{proof}
Fix $\eta>0$. \eqref{eq:regularized_young_bound} implies that $\eta\Id+\Kop+N^{-1}\Kadj$ and $\eta\Id+\Kadj$ are bounded on $L^2(0,T)$. The adjoint relation and Proposition~\ref{prop:powerlaw_admissible} give, for every $h\in L^2(0,T)$,
\begin{align*}
    \langle h,(\eta\Id+\Kop+N^{-1}\Kadj)h\rangle
    &=\eta\|h\|_2^2+(1+N^{-1})Q_\alpha(h)
    \ge\eta\|h\|_2^2,\\
    \langle h,(\eta\Id+\Kadj)h\rangle
    &=\eta\|h\|_2^2+Q_\alpha(h)
    \ge\eta\|h\|_2^2.
\end{align*}
The associated bilinear forms are therefore bounded and coercive. By the Lax--Milgram theorem, both operators are invertible, so there are unique $r_\eta,s_\eta\in L^2(0,T)$ satisfying
\begin{equation}\label{eq:regularized_unit_rhs_profiles}
    (\eta\Id+\Kop+N^{-1}\Kadj)r_\eta=1,
    \qquad
    (\eta\Id+\Kadj)s_\eta=1.
\end{equation}
Taking the inner product of each equation with its solution gives
\begin{equation}\label{eq:app_positive_normalization}
    \begin{aligned}
    \int_0^T r_\eta(t)\,dt
    &=\eta\|r_\eta\|_2^2+(1+N^{-1})Q_\alpha(r_\eta)>0,\\
    \int_0^T s_\eta(t)\,dt
    &=\eta\|s_\eta\|_2^2+Q_\alpha(s_\eta)>0,        
    \end{aligned}
\end{equation}
since neither solution is zero. Hence
\[
    \mathfrak f_\eta=\frac{r_\eta}{\int_0^T r_\eta(t)\,dt},
    \qquad
    \mathfrak g_\eta=\frac{s_\eta}{\int_0^T s_\eta(t)\,dt}
\]
satisfy the required equations and normalizations. On the other hand, invertibility implies that any solution with a constant right-hand side is a scalar multiple of $r_\eta$ or $s_\eta$, respectively. Normalization fixes that scalar, proving uniqueness.

To obtain the explicit deviation profile, set $\beta:=1-\alpha\in(0,1)$. We first solve the forward Volterra equation on $[0,\infty)$, then recover $s_\eta$ on $[0,T]$ by reversing time:
\[
    \eta z(\tau)+\int_0^\tau(\tau-r)^{\beta-1}z(r)\,dr=1,
    \qquad \tau\ge0.
\]
Write $\widehat z(p):=\int_0^\infty e^{-p\tau}z(\tau)\,d\tau$ for $p>0$. The integral term is a convolution, and the Laplace transform of $\tau^{\beta-1}$ is $\Gamma(\beta)p^{-\beta}$. Thus the transform of a solution must satisfy
\[
    (\eta+\Gamma(\beta)p^{-\beta})\widehat z(p)=\frac1p,
    \qquad
    \widehat z(p)=\frac1\eta\frac{p^{\beta-1}}{p^\beta+\Gamma(\beta)/\eta}.
\]
To identify the inverse transform, we use \cite[eq.~(2.11)]{FrancescoMainardi2014DiscreteandContinuousDynamicalSystems-B}. Writing $\beta$ for the paper's order parameter $\alpha$, its function $e_\beta(r)$ corresponds to our $E_{\beta,1}(-r^\beta)$. In our notation, the identity reads
\[
    \int_0^\infty e^{-qr}E_{\beta,1}(-r^\beta)\,dr
    =\frac{q^{\beta-1}}{q^\beta+1},
    \qquad q>0.
\]
Set $c:=(\Gamma(\beta)/\eta)^{1/\beta}$ and substitute $r=c\tau$. Applying the identity with $q=p/c$ gives
\begin{align*}
    \int_0^\infty e^{-p\tau}\frac1\eta
        E_{\beta,1}\big(-\Gamma(\beta)\tau^\beta/\eta\big)\,d\tau
    &=
    \frac1{\eta c}\int_0^\infty e^{-(p/c)r}
        E_{\beta,1}(-r^\beta)\,dr\\
    &=
    \frac1{\eta c}\frac{(p/c)^{\beta-1}}{(p/c)^\beta+1}\\
    &=
    \frac1\eta\frac{p^{\beta-1}}{p^\beta+\Gamma(\beta)/\eta}.
\end{align*}
The convolution theorem and uniqueness of the Laplace transform therefore show that the function $\tau\mapsto\eta^{-1}E_{\beta,1}(-\Gamma(\beta)\tau^\beta/\eta)$ solves the forward equation. Reversing time through the substitution $r=T-s$ and using uniqueness in \eqref{eq:regularized_unit_rhs_profiles} yields
\[
    s_\eta(t)=z(T-t)
    =\frac1\eta E_{\beta,1}\big(-\Gamma(\beta)(T-t)^\beta/\eta\big),
    \qquad t\in[0,T].
\]
Using the series definition \eqref{eq:mittag-leffler-fcts} and its uniform convergence on $[0,T]$, we integrate term by term to obtain
\begin{align*}
    \int_0^T s_\eta(t)\,dt
    &=
    \frac1\eta\sum_{n=0}^\infty
    \frac{(-\Gamma(\beta)/\eta)^n}{\Gamma(\beta n+1)}
    \int_0^T(T-t)^{\beta n}\,dt\\
    &=
    \frac1\eta\sum_{n=0}^\infty
    \frac{(-\Gamma(\beta)/\eta)^nT^{\beta n+1}}
         {\Gamma(\beta n+2)}\\
    &=
    \frac{T}{\eta}E_{\beta,2}\big(-\Gamma(\beta)T^\beta/\eta\big),
\end{align*}
where we used $\Gamma(\beta n+2)=(\beta n+1)\Gamma(\beta n+1)$. Finally, dividing by this positive integral and substituting back $\beta=1-\alpha$ proves \eqref{eq:regularized_normalized_deviation}.

We now verify strict positivity. Since $E_{\beta,1}(0)=1$, the positive normalization in \eqref{eq:app_positive_normalization} gives
\begin{equation}\label{eq:endpoint_value}
    \mathfrak g_\eta(T)=\frac{s_\eta(T)}{\int_0^T s_\eta(t)\,dt}=\frac{1}{\eta\int_0^T s_\eta(t)\,dt}>0.
\end{equation}
Define
\begin{equation}\label{eq:deviation_mixture_density}
    \varpi_\alpha(r):=\frac{\sin(\pi\alpha)}{\pi}\frac{r^{-\alpha}}{(r^{1-\alpha}-\cos(\pi\alpha))^2+\sin^2(\pi\alpha)},\qquad r>0.
\end{equation}
The exponential-mixture representation in \cite[eqs.~(2.12)--(2.13)]{FrancescoMainardi2014DiscreteandContinuousDynamicalSystems-B}, with order $\beta=1-\alpha$ and time argument $c(T-t)$, gives
\begin{equation}\label{eq:deviation_exponential_mixture}
    \mathfrak g_\eta(t)=\mathfrak g_\eta(T)\int_0^\infty e^{-cr(T-t)}\varpi_\alpha(r)\,dr,\qquad 0\le t<T.
\end{equation}
Since $0<\alpha<1$, the numerator and denominator in \eqref{eq:deviation_mixture_density} are strictly positive. Hence $\varpi_\alpha(r)>0$ for every $r>0$, and \eqref{eq:deviation_exponential_mixture} proves $\mathfrak g_\eta(t)>0$ for $t<T$. Together with the endpoint value \eqref{eq:endpoint_value}, this establishes strict positivity on $[0,T]$. Continuity follows from the defining series.
\end{proof}

\begin{proof}[Proof of Theorem~\ref{thm:regularized_equilibrium}]
By Lemma~\ref{lem:reg_normalized_profiles}, each rate in \eqref{eq:regularized_equilibrium_strategy} and \eqref{eq:dirac_equilibrium_strategy} is deterministic, square-integrable, and has integral $\bar x+(x^i-\bar x)=x^i$. Thus it belongs to $\mathcal A_2^{\mathrm{det}}(x^i)$. The same lemma establishes continuity and strict positivity of $\mathfrak g_\eta$ on $[0,T]$. Since $\sum_{i=1}^N(x^i-\bar x)=0$, averaging eliminates the deviation terms.

For the instantaneous-cost game, write $u^i=u^{i,\eps,\mathrm C,*}$ and $\bar u=\bar u^{\eps,\mathrm C,*}$. The left-hand side of \eqref{eq:reg_hard_foc} decomposes as
\[
    \Kop\bar u+N^{-1}\Kadj u^i+2\eps u^i
    =(2\eps\Id+\Kop+N^{-1}\Kadj)\bar u
      +N^{-1}(2N\eps\Id+\Kadj)(u^i-\bar u).
\]
Here $\bar u=\bar x\mathfrak f_{2\eps}$ and $u^i-\bar u=(x^i-\bar x)\mathfrak g_{2N\eps}$, so both terms on the right are constant a.e. by \eqref{eq:regularized_normalized_average} and \eqref{eq:regularized_deviation_equation}.

For the Dirac game, write $u^i=u^{i,\eps,\mathrm D,*}$ and $\bar u=\bar u^{\eps,\mathrm D,*}$. Similarly,
\begin{align*}
    \Kop\bar u+N^{-1}\Kadj u^i+\eps\bar u+\frac{\eps}{N}u^i
    =
    \big((1+N^{-1})\eps\Id+\Kop+N^{-1}\Kadj\big)\bar u+N^{-1}(\eps\Id+\Kadj)(u^i-\bar u).
\end{align*}
Now $\bar u=\bar x\mathfrak f_{(1+N^{-1})\eps}$ and $u^i-\bar u=(x^i-\bar x)\mathfrak g_\eps$, so the right-hand side is again constant a.e.

Proposition~\ref{prop:regularized_first_order_conditions} therefore shows that both profiles are deterministic Nash equilibria. Proposition~\ref{prop:deterministic_reduction} extends them to Nash equilibria in $\prod_{i=1}^N\mathcal A_2(x^i)$, and Proposition~\ref{prop:uniqueness_NE} gives uniqueness.
\end{proof}

\section{Proof of Theorem~\ref{thm:regularized_zero_friction_limit}}\label{app:proof_sec_regularized}

We first establish the energy-space estimates needed to pass to the limit, then prove convergence of the normalized profiles.

\begin{proposition}[Energy space and continuity estimates]\label{prop:reg_energy_space}
The symmetric bilinear form $(\cdot,\cdot)_\alpha$ defined in \eqref{eq:symmetric_energy_form} is an inner product satisfying $(f,f)_\alpha=Q_\alpha(f)$ and induces the norm $\|f\|_{\cH_\alpha}:=Q_\alpha(f)^{1/2}$ on $\cD_\alpha$. Let $\cH_\alpha$ be the Hilbert completion of $\cD_\alpha$ under this norm. Then:
\begin{enumerate}[label=(\roman*),ref=(\roman*)]
    \item\label{prop:reg_energy_space_density}
    $L^2(0,T)$ is dense in $\cH_\alpha$.

    \item\label{prop:reg_energy_space_pairings}
    The causal and adjoint bilinear forms appearing in \eqref{eq:lem_power_identities_op_adjoint} extend uniquely and continuously to $\cH_\alpha\times\cH_\alpha$. Using the same notation for these extensions, we have
    \begin{equation}\label{eq:reg_energy_pairing_bound}
        \max\{|\langle f,\Kop g\rangle|,|\langle f,\Kadj g\rangle|\}
        \le \frac{\|f\|_{\cH_\alpha}\|g\|_{\cH_\alpha}}{\sin(\pi\alpha/2)},
        \qquad f,g\in\cH_\alpha.
    \end{equation}
    The extensions agree with the original integral pairings when restricted to $\cD_\alpha\times\cD_\alpha$ and satisfy
    \[
        \langle f,\Kadj g\rangle=\langle g,\Kop f\rangle,
        \qquad
        \langle f,\Kop f\rangle=\langle f,\Kadj f\rangle=\|f\|_{\cH_\alpha}^2.
    \]

    \item\label{prop:reg_energy_space_inventory}
    There is a constant $C_{\alpha,T}>0$ such that, for every $f\in\cD_\alpha$,
    \begin{equation}\label{eq:reg_cumulative_energy_bound}
        \sup_{0\le t\le T}\left|\int_0^t f_s\,ds\right|
        \le C_{\alpha,T}\|f\|_{\cH_\alpha}.
    \end{equation}
    Hence the cumulative-trading map $f\mapsto(t\mapsto\int_0^t f_s\,ds)$ extends uniquely to a bounded linear map from $\cH_\alpha$ into $C([0,T])$. In particular, the mass functional 
    \begin{equation}\label{eq:mass_func}
        \Lambda(f):=\int_0^T f_t\,dt, 
    \end{equation}
    extends continuously to $\cH_\alpha$.
\end{enumerate}
\end{proposition}

\begin{proof}
Lemma~\ref{lem:wellposedness_interaction}\ref{lem:wellposedness_interaction_cross}--\ref{lem:wellposedness_interaction_convex} shows that $\cD_\alpha$ is a vector space and that $(f,g)_\alpha$ is well defined. Symmetry and bilinearity follow from the integral formula, while positive definiteness follows from Proposition~\ref{prop:powerlaw_admissible}. Thus $(\cdot,\cdot)_\alpha$ is an inner product and its completion is a Hilbert space.

For part~\ref{prop:reg_energy_space_density}, recall from Lemma~\ref{lem:wellposedness_interaction}\ref{lem:wellposedness_interaction_L2} that $L^2(0,T)\subseteq\cD_\alpha$. Let $f\in\cD_\alpha$ and set $f_m:=f\mathbf 1_{\{|f|\le m\}}\in L^2(0,T)$. Dominated convergence gives $E_\alpha(f-f_m)\to0$, since the defining integrand converges to zero a.e. and is bounded by the integrable function $|t-s|^{-\alpha}|f_t||f_s|$. Therefore
\[
    \|f-f_m\|_{\cH_\alpha}^2
    =Q_\alpha(f-f_m)
    \le \frac12E_\alpha(f-f_m)
    \longrightarrow0.
\]
Since $\cD_\alpha$ is dense in its completion, this proves the density of $L^2(0,T)$ in $\cH_\alpha$.

For part~\ref{prop:reg_energy_space_pairings}, we first derive a Fourier representation of the causal pairing on $L^2(0,T)$ and use it to prove the energy-norm bound \eqref{eq:reg_energy_pairing_bound}. We then extend both pairings to $\cH_\alpha$ by density and verify that these extensions agree with the original integral pairings on $\cD_\alpha$.

Fix $f,g\in L^2(0,T)$ and denote their zero extensions to $\R$ by $f_e,g_e$. Then $f_e,g_e\in L^1(\R)\cap L^2(\R)$. We use the Fourier-transform convention \eqref{eq:fourier_convention}.

For $\delta>0$, introduce the integrable kernel $k_\delta(t):=e^{-\delta t}t^{-\alpha}\mathbf 1_{(0,\infty)}(t)$. Its Fourier transform is
\[
    \widehat k_\delta(\xi)
    =\int_0^\infty e^{-(\delta+i\xi)t}t^{-\alpha}\,dt
    =\Gamma(1-\alpha)(\delta+i\xi)^{\alpha-1},
\]
where the power uses the principal branch; see also \cite[Section~3, p.~19]{SabzikarMeerschaertChen.15}.

The definition of convolution gives the first equality below; the convolution theorem and Plancherel's identity give the second:
\begin{align*}
    \int_0^T f_t\int_0^t e^{-\delta(t-s)}(t-s)^{-\alpha}g_s\,ds\,dt
    &=\int_\R f_e(t)(k_\delta*g_e)(t)\,dt\\
    &=\frac1{2\pi}\int_\R
        \overline{\widehat{f_e}(\xi)}\,\widehat{g_e}(\xi)
        \widehat k_\delta(\xi)\,d\xi.
\end{align*}
For $\xi\ne0$, as $\delta\downarrow0$, the modulus of $\delta+i\xi$ tends to $|\xi|$ and its argument tends to $\pi\operatorname{sgn}(\xi)/2$. Hence
\[
    \widehat k_\delta(\xi)\longrightarrow
    m_\alpha(\xi):=\Gamma(1-\alpha)|\xi|^{\alpha-1}
        e^{-i\pi(1-\alpha)\operatorname{sgn}(\xi)/2}.
\]

We justify passage to the limit on both sides by dominated convergence. On the time side, the absolute integrand is bounded by $(t-s)^{-\alpha}|f_t||g_s|$, which is integrable over $0<s<t<T$ by \eqref{eq:deterministic_mixed_energy_bound}. On the Fourier side,
\[
    |\widehat k_\delta(\xi)|
    \le \Gamma(1-\alpha)|\xi|^{\alpha-1},
    \qquad \xi\ne0.
\]
The product $|\widehat{f_e}(\xi)\widehat{g_e}(\xi)||\xi|^{\alpha-1}$ is integrable: near zero, the Fourier transforms are bounded, since $f_e,g_e\in L^1(\R)$, and $\alpha>0$; for $|\xi|\ge1$, $|\xi|^{\alpha-1}\le1$ and Cauchy--Schwarz applies to $\widehat{f_e},\widehat{g_e}\in L^2(\R)$. Letting $\delta\downarrow0$ therefore gives
\begin{equation}\label{eq:reg_causal_fourier_representation}
    \langle f,\Kop g\rangle
    =\frac1{2\pi}\int_\R
        \overline{\widehat{f_e}(\xi)}\,\widehat{g_e}(\xi)
        m_\alpha(\xi)\,d\xi.
\end{equation}

We now use this representation to obtain the energy-norm bound. For a real-valued $h\in L^2(0,T)$, denote its zero extension by $h_e$. Then $|\widehat{h_e}|^2$ is even, while the imaginary part of $m_\alpha$ is odd. Taking $f=g=h$ in \eqref{eq:reg_causal_fourier_representation} gives
\[
    Q_\alpha(h)
    =\frac1{2\pi}\int_\R
        |\widehat{h_e}(\xi)|^2\Re m_\alpha(\xi)\,d\xi,
    \qquad
    \Re m_\alpha(\xi)=\sin(\pi\alpha/2)|m_\alpha(\xi)|.
\]
Using $|m_\alpha|=\Re m_\alpha/\sin(\pi\alpha/2)$ and applying Cauchy--Schwarz on $\R$ to the functions
\[
    \xi\mapsto|\widehat{f_e}(\xi)|\sqrt{\frac{\Re m_\alpha(\xi)}{2\pi}},
    \qquad
    \xi\mapsto|\widehat{g_e}(\xi)|\sqrt{\frac{\Re m_\alpha(\xi)}{2\pi}},
\]
whose squared $L^2(\R)$-norms are $Q_\alpha(f)$ and $Q_\alpha(g)$, respectively, we obtain
\[
    |\langle f,\Kop g\rangle|
    \le \frac{\|f\|_{\cH_\alpha}\|g\|_{\cH_\alpha}}{\sin(\pi\alpha/2)}.
\]
The adjoint relation gives the same bound for $\Kadj$. By density, both forms extend uniquely and continuously to $\cH_\alpha\times\cH_\alpha$, with the same bounds.

These extensions agree with the original integral pairings on $\cD_\alpha\times\cD_\alpha$. Indeed, for arbitrary $f,g\in\cD_\alpha$, let $f_m,g_m$ be the truncations used in part~\ref{prop:reg_energy_space_density}. The mixed-energy estimate \eqref{eq:deterministic_mixed_energy_bound} gives
\[
    |\langle f_m,\Kop g_m\rangle-\langle f,\Kop g\rangle|
    \le \sqrt{E_\alpha(f_m-f)E_\alpha(g_m)}
       +\sqrt{E_\alpha(f)E_\alpha(g_m-g)}
    \longrightarrow0,
\]
where $E_\alpha(g_m)\le E_\alpha(g)$. Since $f_m\to f$ and $g_m\to g$ in $\cH_\alpha$, continuity of the extended form shows that $\langle f_m,\Kop g_m\rangle$ also converges to its value at $(f,g)$. Uniqueness of the limit therefore identifies this value with the original integral pairing $\langle f,\Kop g\rangle$. The adjoint case follows by interchanging $f$ and $g$. The adjoint relation and the diagonal identities also extend by continuity, proving part~\ref{prop:reg_energy_space_pairings}.

For part~\ref{prop:reg_energy_space_inventory}, fix $t\in[0,T]$ and define $e_t(r):=(t-r)^{\alpha-1}$ for $0\le r<t$, and $e_t(r):=0$ for $t\le r\le T$. For $r<t$, the substitution $s=r+(t-r)y$ gives
\[
    (\Kadj e_t)_r
    =\int_r^t(s-r)^{-\alpha}(t-s)^{\alpha-1}\,ds
    =\int_0^1y^{-\alpha}(1-y)^{\alpha-1}\,dy
    =B(\alpha,1-\alpha).
\]
For $r\ge t$, the integral is zero. Since $e_t\ge0$, symmetry and Tonelli's theorem give
\[
    E_\alpha(e_t)
    =2\int_0^T e_t(r)(\Kadj e_t)_r\,dr
    =\frac{2B(\alpha,1-\alpha)}{\alpha}t^\alpha<\infty.
\]
Thus $e_t\in\cD_\alpha$ and $Q_\alpha(e_t)=B(\alpha,1-\alpha)t^\alpha/\alpha$. By the adjoint relation, for every $f\in\cD_\alpha$,
\[
    \int_0^t f_r\,dr
    =\frac{\langle e_t,\Kop f\rangle}{B(\alpha,1-\alpha)}.
\]
Applying \eqref{eq:reg_energy_pairing_bound} yields
\[
    \left|\int_0^t f_r\,dr\right|
    \le \frac{t^{\alpha/2}}{\sin(\pi\alpha/2)\sqrt{\alpha B(\alpha,1-\alpha)}}
        \|f\|_{\cH_\alpha}.
\]
Taking the supremum over $t\in[0,T]$ proves \eqref{eq:reg_cumulative_energy_bound}, with
\[
    C_{\alpha,T}
    :=\frac{T^{\alpha/2}}{\sin(\pi\alpha/2)\sqrt{\alpha B(\alpha,1-\alpha)}}.
\]

Since $\cD_\alpha\subset L^1(0,T)$, the cumulative integral of each $f\in\cD_\alpha$ is continuous. For $h\in\cH_\alpha$, choose $f_n\in\cD_\alpha$ with $f_n\to h$ in $\cH_\alpha$ and set $F_n(t):=\int_0^t f_n(s)\,ds$. By \eqref{eq:reg_cumulative_energy_bound},
\[
    \sup_{0\le t\le T}|F_n(t)-F_m(t)|
    \le C_{\alpha,T}\|f_n-f_m\|_{\cH_\alpha}
    \longrightarrow0
    \qquad\text{as }n,m\to\infty.
\]
Thus $(F_n)$ is Cauchy in $C([0,T])$ under the supremum norm. Completeness gives a uniform limit $F\in C([0,T])$. The same estimate shows that this limit is independent of the approximating sequence and satisfies
\[
    \sup_{0\le t\le T}|F(t)|
    \le C_{\alpha,T}\|h\|_{\cH_\alpha}.
\]
The assignment $h\mapsto F$ therefore defines a bounded linear extension of the cumulative-trading map, and density of $\cD_\alpha$ makes this extension unique. Finally, defining $\Lambda(h):=F(T)$ extends the original mass functional and gives $|\Lambda(h)|\le C_{\alpha,T}\|h\|_{\cH_\alpha}$, proving its continuity.
\end{proof}

We retain the bracket notation for the extended bilinear forms in Proposition~\ref{prop:reg_energy_space}\ref{prop:reg_energy_space_pairings} and the notation $\Lambda$ for the continuous extension of the mass functional defined in \eqref{eq:mass_func}.

\begin{lemma}[Convergence of the normalized profiles]\label{lem:reg_normalized_profile_convergence}
Let $\mathfrak f_\eta,\mathfrak g_\eta$ be the profiles in \eqref{eq:regularized_normalized_average}--\eqref{eq:regularized_normalized_deviation}, and let $\phi_{\alpha,\sigma},\psi_\alpha$ be as in \eqref{eq:powerlaw_basis_functions}. As $\eta\downarrow0$,
\begin{equation}\label{eq:reg_normalized_profile_limits}
    \|\mathfrak f_\eta-\phi_{\alpha,\sigma}\|_{\cH_\alpha}\longrightarrow0,
    \qquad
    \|\mathfrak g_\eta-\psi_\alpha\|_{\cH_\alpha}\longrightarrow0,
\end{equation}
and
\begin{equation}\label{eq:reg_normalized_profile_penalties}
    \eta\|\mathfrak f_\eta\|_2^2\longrightarrow0,
    \qquad
    \eta\|\mathfrak g_\eta\|_2^2\longrightarrow0.
\end{equation}
\end{lemma}

\begin{proof}
We treat the two profiles together. Write $h_\eta=\mathfrak f_\eta$ or $h_\eta=\mathfrak g_\eta$, with $h_0=\phi_{\alpha,\sigma}$ or $h_0=\psi_\alpha$, respectively, and set
\[
    a(v,w):=
    \begin{cases}
        \langle v,\Kop w\rangle+N^{-1}\langle v,\Kadj w\rangle,
            &\text{for the average profile } \mathfrak f_\eta,\\
        \langle v,\Kadj w\rangle,
            &\text{for the deviation profile } \mathfrak g_\eta.
    \end{cases}
\]
By Proposition~\ref{prop:reg_energy_space}, this form is continuous on $\cH_\alpha\times\cH_\alpha$ and satisfies $a(w,w)=\kappa\|w\|_{\cH_\alpha}^2$, where $\kappa=1+N^{-1}$ for the average profile and $\kappa=1$ for the deviation profile. Equations \eqref{eq:regularized_normalized_average} and \eqref{eq:regularized_deviation_equation} give a constant $m_\eta$ such that
\begin{equation}\label{eq:reg_profile_weak_equation}
    \eta\langle v,h_\eta\rangle+a(v,h_\eta)=m_\eta\Lambda(v),
    \qquad v\in L^2(0,T),
    \qquad \Lambda(h_\eta)=1.
\end{equation}

We first obtain uniform bounds. Let $q(t):=T^{-1}$, so $\Lambda(q)=1$. Testing \eqref{eq:reg_profile_weak_equation} with $h_\eta$ and with $q$ gives
\begin{equation}\label{eq:reg_profile_energy_identity}
    \eta\|h_\eta\|_2^2+\kappa\|h_\eta\|_{\cH_\alpha}^2
    =m_\eta
    =\eta\langle q,h_\eta\rangle+a(q,h_\eta).
\end{equation}
Cauchy--Schwarz followed by Young's inequality gives
\[
    \eta\langle q,h_\eta\rangle
    \le \eta\|q\|_2\|h_\eta\|_2
    \le \frac{\eta}{2}\|h_\eta\|_2^2
       +\frac{\eta}{2}\|q\|_2^2.
\]
Similarly, continuity of $a$ gives a constant $C_a>0$ such that
\[
    a(q,h_\eta)
    \le C_a\|q\|_{\cH_\alpha}\|h_\eta\|_{\cH_\alpha}
    \le \frac{\kappa}{2}\|h_\eta\|_{\cH_\alpha}^2
       +\frac{C_a^2}{2\kappa}\|q\|_{\cH_\alpha}^2,
\]
where the second inequality is Young's inequality. Substituting these estimates into \eqref{eq:reg_profile_energy_identity} and rearranging yields, for $0<\eta\le1$,
\[
    \frac{\eta}{2}\|h_\eta\|_2^2
    +\frac{\kappa}{2}\|h_\eta\|_{\cH_\alpha}^2
    \le \frac12\|q\|_2^2
       +\frac{C_a^2}{2\kappa}\|q\|_{\cH_\alpha}^2.
\]
Thus $\|h_\eta\|_{\cH_\alpha}$ and $\sqrt{\eta}\|h_\eta\|_2$ are uniformly bounded. For every fixed $v\in L^2(0,T)$, Cauchy--Schwarz gives
\begin{equation}\label{eq:lim_cost}
    |\eta\langle v,h_\eta\rangle|
    \le \sqrt{\eta}\|v\|_2
        \big(\sqrt{\eta}\|h_\eta\|_2\big)
    \longrightarrow0,
\end{equation}
since $\sqrt{\eta}\|h_\eta\|_2$ is bounded and $\sqrt{\eta}\|v\|_2\to0$.

We next identify the weak limits. Consider any sequence $\eta_n\to0$. The uniform bound in $\cH_\alpha$ gives a subsequence $\eta_{n_k}$ such that $h_{\eta_{n_k}}\rightharpoonup h$ in $\cH_\alpha$. Continuity of $\Lambda$ gives $\Lambda(h)=1$. By \eqref{eq:reg_profile_energy_identity}, \eqref{eq:lim_cost}, and weak convergence,
\[
    m_{\eta_{n_k}}
    =\eta_{n_k}\langle q,h_{\eta_{n_k}}\rangle
       +a(q,h_{\eta_{n_k}})
    \longrightarrow a(q,h).
\]
Passing to the limit in \eqref{eq:reg_profile_weak_equation} therefore gives $a(v,h)=a(q,h)\Lambda(v)$ for every $v\in L^2(0,T)$. Since $L^2(0,T)$ is dense in $\cH_\alpha$ and both sides are continuous in $v$, we obtain
\begin{equation}\label{eq:reg_profile_limit_equation}
    a(v,h)=a(q,h)\Lambda(v),
    \qquad v\in\cH_\alpha,
    \qquad \Lambda(h)=1.
\end{equation}

The identities \eqref{eq:phi_constant_identity} and \eqref{eq:psi_adjoint_constant_identity}, together with \eqref{eq:mass_phi_psi}, show that $h_0$ satisfies \eqref{eq:reg_profile_limit_equation}, first for $v\in\cD_\alpha$ and then for all $v\in\cH_\alpha$ by continuity. To show that $h=h_0$, subtract their equations and test with $d:=h-h_0$. Since $\Lambda(d)=0$,
\[
    \kappa\|d\|_{\cH_\alpha}^2
    =a(d,d)
    =\big(a(q,h)-a(q,h_0)\big)\Lambda(d)=0.
\]
Hence the weak limit is $h_0$. Testing its equation with $v=h_0$ also gives $a(q,h_0)=a(h_0,h_0)$, because $\Lambda(h_0)=1$. Therefore, along the same subsequence,
\[
    m_{\eta_{n_k}}
    \longrightarrow a(q,h_0)
    =\kappa\|h_0\|_{\cH_\alpha}^2.
\]

We now use the energy identity to upgrade weak convergence to norm convergence. Since the regularization term is nonnegative, \eqref{eq:reg_profile_energy_identity} gives
\[
    \limsup_{k\to\infty}\|h_{\eta_{n_k}}\|_{\cH_\alpha}^2
    \le \kappa^{-1}\lim_{k\to\infty}m_{\eta_{n_k}}
    =\|h_0\|_{\cH_\alpha}^2.
\]
On the other hand, weak lower semicontinuity gives
\[
    \|h_0\|_{\cH_\alpha}^2
    \le \liminf_{k\to\infty}\|h_{\eta_{n_k}}\|_{\cH_\alpha}^2.
\]
Thus the norms converge. Weak convergence also gives $(h_{\eta_{n_k}},h_0)_\alpha\to\|h_0\|_{\cH_\alpha}^2$, so
\[
    \|h_{\eta_{n_k}}-h_0\|_{\cH_\alpha}^2
    =\|h_{\eta_{n_k}}\|_{\cH_\alpha}^2+\|h_0\|_{\cH_\alpha}^2
       -2(h_{\eta_{n_k}},h_0)_\alpha
    \longrightarrow0.
\]
Returning to \eqref{eq:reg_profile_energy_identity}, we also obtain
\[
    \eta_{n_k}\|h_{\eta_{n_k}}\|_2^2
    =m_{\eta_{n_k}}-\kappa\|h_{\eta_{n_k}}\|_{\cH_\alpha}^2
    \longrightarrow0,
\]
because both terms in the difference converge to $\kappa\|h_0\|_{\cH_\alpha}^2$.

Every sequence $\eta_n\to0$ therefore has a subsequence along which both asserted limits hold. If either limit failed for the full family, there would be a sequence along which the corresponding nonnegative quantity stayed bounded away from zero, contradicting this conclusion. Hence both limits hold as $\eta\downarrow0$. Applying the argument to each profile proves the lemma.
\end{proof}

\begin{proof}[Proof of Theorem~\ref{thm:regularized_zero_friction_limit}]
Fix $\ell\in\{\mathrm C,\mathrm D\}$ and set
\[
    (\eta_f,\eta_g):=
    \begin{cases}
        (2\eps,2N\eps), & \ell=\mathrm C,\\
        ((1+N^{-1})\eps,\eps), & \ell=\mathrm D.
    \end{cases}
\]
The equilibrium formulas \eqref{eq:regularized_equilibrium_strategy} and \eqref{eq:dirac_equilibrium_strategy}, together with Theorem~\ref{thm:hard_equilibrium_explicit}, give
\[
    \|u^{i,\eps,\ell,*}-u^{i,*}\|_{\cH_\alpha}
    \le |\bar x|\|\mathfrak f_{\eta_f}-\phi_{\alpha,\sigma}\|_{\cH_\alpha}
       +|x^i-\bar x|\|\mathfrak g_{\eta_g}-\psi_\alpha\|_{\cH_\alpha}
    \longrightarrow0
\]
by the triangle inequality and Lemma~\ref{lem:reg_normalized_profile_convergence}.

For the quadratic regularization terms, the inequality $\|af+bg\|_2^2\le2a^2\|f\|_2^2+2b^2\|g\|_2^2$ gives
\begin{align*}
    \eps\|u^{i,\eps,\ell,*}\|_2^2
    \le
    2\bar x^2\frac{\eps}{\eta_f}
        \big(\eta_f\|\mathfrak f_{\eta_f}\|_2^2\big)+
    2(x^i-\bar x)^2\frac{\eps}{\eta_g}
        \big(\eta_g\|\mathfrak g_{\eta_g}\|_2^2\big)
    \longrightarrow0.
\end{align*}
Indeed, $\eps/\eta_f$ and $\eps/\eta_g$ are fixed positive constants, while both quantities in parentheses tend to zero by \eqref{eq:reg_normalized_profile_penalties}. This proves \eqref{eq:regularized_equilibrium_energy_convergence}. Averaging and applying the triangle inequality and convexity of the squared $L^2$ norm also give
\begin{align*}
    \|\bar u^{\eps,\ell,*}-\bar u^*\|_{\cH_\alpha}
    &\le N^{-1}\sum_{j=1}^N
        \|u^{j,\eps,\ell,*}-u^{j,*}\|_{\cH_\alpha}
    \longrightarrow0,\\
    \eps\|\bar u^{\eps,\ell,*}\|_2^2
    &\le N^{-1}\sum_{j=1}^N
        \eps\|u^{j,\eps,\ell,*}\|_2^2
    \longrightarrow0.
\end{align*}

The instantaneous cost vanishes because $\mathscr C_{\mathrm C}(u^{i,\eps,\mathrm C,*})=\eps\|u^{i,\eps,\mathrm C,*}\|_2^2$. For the Dirac cost, Cauchy--Schwarz gives
\[
    |\mathscr C_{\mathrm D}(u^{i,\eps,\mathrm D,*})|
    \le
    \big(\eps\|u^{i,\eps,\mathrm D,*}\|_2^2\big)^{1/2}
    \big(\eps\|\bar u^{\eps,\mathrm D,*}\|_2^2\big)^{1/2}
    \longrightarrow0,
\]
proving \eqref{eq:regularized_additional_cost_vanishes}. By continuity of the causal form in Proposition~\ref{prop:reg_energy_space}\ref{prop:reg_energy_space_pairings},
\[
    \langle u^{i,\eps,\ell,*},\Kop\bar u^{\eps,\ell,*}\rangle
    \longrightarrow
    \langle u^{i,*},\Kop\bar u^*\rangle.
\]
All equilibrium rates are deterministic, so taking the negative of this pairing and subtracting the vanishing additional cost proves \eqref{eq:regularized_equilibrium_objective_value_convergence}.

Finally, the inventory definitions and \eqref{eq:reg_cumulative_energy_bound} give
\[
    \sup_{0\le t\le T}|X_t^{i,\eps,\ell,*}-X_t^{i,*}|
    =
    \sup_{0\le t\le T}\left|\int_0^t
        (u_s^{i,\eps,\ell,*}-u_s^{i,*})\,ds\right|
    \le C_{\alpha,T}Q_\alpha(u^{i,\eps,\ell,*}-u^{i,*})^{1/2}
    \longrightarrow0.
\]
This proves \eqref{eq:inventory_uniform_bound_regularized} and \eqref{eq:inventory_uniform_convergence_regularized}.
\end{proof}

\section{Notation for the regularized profiles}\label{app:regularized_profile_notation}

For ease of reference, we collect the notation that we will use in the numerical approximation (Appendix~\ref{app:regularized_numerics}) and comparison (Appendix~\ref{app:proof_sec_regularization_comparison}) of the regularized profiles. The choices of $h_\eta,h_0$, and $\kappa$ are those introduced in the proof of Lemma~\ref{lem:reg_normalized_profile_convergence}. We also introduce the notation $\mathcal L$ for the corresponding integral operator, as specified below:

\begin{equation}\label{eq:regularized_profile_notation}
\begin{array}{c|cccc}
    \text{component} & \mathcal L & \kappa & h_\eta & h_0\\ \hline
    \text{average} & \Kop+N^{-1}\Kadj & 1+N^{-1} & \mathfrak f_\eta & \phi_{\alpha,\sigma}\\
    \text{deviation} & \Kadj & 1 & \mathfrak g_\eta & \psi_\alpha
\end{array}
\end{equation}
Here $\Kop$ and $\Kadj$ are defined in \eqref{eq:price_impact_op} and \eqref{eq:adj_op_defn}, the regularized profiles in \eqref{eq:regularized_normalized_average}--\eqref{eq:regularized_normalized_deviation}, and the unregularized profiles in \eqref{eq:powerlaw_basis_functions}. Each proof specifies the function space on which $\mathcal L$ acts. 

\section{Numerical approximation of the regularized equilibria}\label{app:regularized_numerics}

We describe the numerical scheme used to compute the inventory components in Section~\ref{sec:regularization_numerical_comparison}. We use piecewise-constant collocation at cell midpoints, integrating the weakly singular kernel exactly on each cell. This is a product-integration method; see \cite{Schneider1981,AtkinsonGrahamSloan1983} for background on this approach. The argument below establishes consistency, stability, and convergence for each fixed positive regularization parameter.

\subsection{Discretization and normalization}

Fix $\eta>0$ and choose a uniform grid with $M$ cells,
\[
    \Delta t:=T/M,\qquad t_j:=j\Delta t,\qquad I_j:=(t_{j-1},t_j],\qquad \tau_j:=(j-\tfrac12)\Delta t,\qquad j=1,\dots,M,
\]
and $t_0=0$. We use hats for discrete approximations of the operators $\Kop$ and $\Kadj$, defined in \eqref{eq:price_impact_op} and \eqref{eq:adj_op_defn}, respectively, and of the corresponding profiles. We suppress their dependence on $M$, except when comparing different grids.

To discretize the equations for $r_\eta$ and $s_\eta$ in \eqref{eq:regularized_unit_rhs_profiles}, we approximate each unknown function by a constant on every cell $I_j$. We collect these cell values in the vectors $\widehat{\boldsymbol r}_\eta=(\widehat r_{\eta,1},\dots,\widehat r_{\eta,M})^\top$ and $\widehat{\boldsymbol s}_\eta=(\widehat s_{\eta,1},\dots,\widehat s_{\eta,M})^\top$, and impose the equations at the midpoints $\tau_k$.

The matrices $\widehat{\Kop}$ and $\widehat{\Kadj}$ map the cell values of a piecewise-constant function to the values of its causal and adjoint integrals at the collocation points. Their $(k,j)$ entries are obtained by applying the corresponding operator to the cell indicator $\mathbf 1_{I_j}$ and evaluating at $\tau_k$. Integrating the kernels exactly gives
\begin{equation}\label{eq:num_product_weights}
\begin{aligned}
    (\widehat{\Kop})_{kj}
    &:=(\Kop\mathbf 1_{I_j})(\tau_k)
    =\frac{(\tau_k-t_{j-1})_+^{1-\alpha}-(\tau_k-t_j)_+^{1-\alpha}}{1-\alpha},\\
    (\widehat{\Kadj})_{kj}
    &:=(\Kadj\mathbf 1_{I_j})(\tau_k)
    =\frac{(t_j-\tau_k)_+^{1-\alpha}-(t_{j-1}-\tau_k)_+^{1-\alpha}}{1-\alpha},
    \qquad k,j=1,\dots,M,
\end{aligned}
\end{equation}
where $x_+:=\max\{x,0\}$. In particular, $(\widehat{\Kop})_{kk}=(\widehat{\Kadj})_{kk}=(\Delta t/2)^{1-\alpha}/(1-\alpha)$, and $\widehat{\Kadj}=\widehat{\Kop}^\top$.

The collocation equations therefore give the linear systems
\begin{equation}\label{eq:num_profile_systems}
    (\eta\Id+\widehat{\Kop}+N^{-1}\widehat{\Kadj})\widehat{\boldsymbol r}_\eta=\boldsymbol 1,
    \qquad
    (\eta\Id+\widehat{\Kadj})\widehat{\boldsymbol s}_\eta=\boldsymbol 1,
\end{equation}
where $\Id$ is the identity matrix and $\boldsymbol 1\in\R^M$ has all entries equal to one.

The second system is upper triangular. On sufficiently fine grids (see Proposition~\ref{prop:num_fixed_parameter_convergence} below), we define the discrete counterparts of the normalized profiles in \eqref{eq:regularized_normalized_average}--\eqref{eq:regularized_normalized_deviation} by
\begin{equation}\label{eq:num_normalized_rates}
    \widehat{\mathfrak f}_\eta(t):=\frac{\widehat r_{\eta,j}}{\Delta t\sum_{k=1}^M \widehat r_{\eta,k}},
    \qquad
    \widehat{\mathfrak g}_\eta(t):=\frac{\widehat s_{\eta,j}}{\Delta t\sum_{k=1}^M \widehat s_{\eta,k}},\qquad\text{for }t\in I_j.
\end{equation}
Both discrete profiles therefore integrate to one. To use a common notation for $\widehat{\mathfrak f}_\eta$ and $\widehat{\mathfrak g}_\eta$, we write $\widehat h_\eta$ for the discrete normalized profile corresponding to $h_\eta$ in \eqref{eq:regularized_profile_notation}.

The discrete inventory components $\widehat V_\eps^\ell$ and $\widehat W_\eps^\ell$ are obtained from \eqref{eq:component_definitions} by replacing $\mathfrak f_\eta,\mathfrak g_\eta$ with $\widehat{\mathfrak f}_\eta,\widehat{\mathfrak g}_\eta$. The required parameters are
\[
\begin{array}{c|cc}
    &\text{average component}&\text{deviation component}\\ \hline
    \mathrm C&2\eps&2N\eps\\
    \mathrm D&(1+N^{-1})\eps&\eps
\end{array}
\]
Write $\widehat h_{\eta,j}$ for the value of $\widehat h_\eta$ on $I_j$. Its inventory $\int_t^T \widehat h_\eta(s)\,ds$ has endpoint values
\begin{equation}\label{eq:num_inventory_reconstruction}
    \int_{t_k}^T \widehat h_\eta(s)\,ds=1-\Delta t\sum_{j=1}^k \widehat h_{\eta,j},\qquad k=0,\dots,M.
\end{equation}
Since the discrete rates are constant on each cell, their integrals are computed exactly by cumulative summation, giving piecewise-linear inventory paths. The inventory approximation therefore inherits the rate approximation error without an additional quadrature error.

\subsection{Consistency, stability, and convergence}

In this subsection, $\|\cdot\|_\infty$ denotes the norm on $L^\infty(0,T)$. For a bounded linear operator $\mathcal T$ on this space, we write
\[
    \|\mathcal T\|_{\mathrm{op}}:=\sup_{\|z\|_\infty\le1}\|\mathcal Tz\|_\infty.
\]

\begin{proposition}[Convergence at fixed regularization]\label{prop:num_fixed_parameter_convergence}
Fix $\eta>0$. For all sufficiently large $M$, both systems in \eqref{eq:num_profile_systems} are uniquely solvable and their normalization denominators are positive. There is a constant $C_\eta$, independent of $M$, such that
\begin{equation}\label{eq:num_rate_convergence}
    \|\widehat{\mathfrak f}_\eta-\mathfrak f_\eta\|_\infty+\|\widehat{\mathfrak g}_\eta-\mathfrak g_\eta\|_\infty\le C_\eta (\Delta t)^{1-\alpha}.
\end{equation}
For each fixed $\eps>0$ and $\ell\in\{\mathrm C,\mathrm D\}$, the corresponding inventory components therefore satisfy
\begin{equation}\label{eq:num_inventory_convergence}
    \|\widehat V_\eps^\ell-V_\eps^\ell\|_\infty+\|\widehat W_\eps^\ell-W_\eps^\ell\|_\infty\le C_\eps (\Delta t)^{1-\alpha},
\end{equation}
where $C_\eps$ is independent of $M$.
\end{proposition}

\begin{proof}
We treat the two profiles together, taking $\mathcal L$ and $\kappa$ as in \eqref{eq:regularized_profile_notation}. Let $\mathcal P:C([0,T])\to L^\infty(0,T)$ be the piecewise-constant midpoint interpolation operator, defined by $(\mathcal Pv)(t):=v(\tau_j)$ for $t\in I_j$. We apply this interpolation to the image of $\mathcal L$, defining $\widehat{\mathcal L}:=\mathcal P\mathcal L$ on $L^\infty(0,T)$.

First, we estimate the operator approximation. For $z\in L^\infty(0,T)$ and $0\le s<t\le T$, splitting the causal integral at $s$ gives
\begin{align*}
    |(\Kop z)(t)-(\Kop z)(s)|
    &\le\|z\|_\infty\left(\int_0^s[(s-r)^{-\alpha}-(t-r)^{-\alpha}]\,dr+\int_s^t(t-r)^{-\alpha}\,dr\right)\\
    &=\frac{\|z\|_\infty}{1-\alpha}\bigl(s^{1-\alpha}-t^{1-\alpha}+2(t-s)^{1-\alpha}\bigr)
    \le\frac{2}{1-\alpha}\|z\|_\infty|t-s|^{1-\alpha}.
\end{align*}
Applying this estimate to the time-reversed function $\widetilde z(r):=z(T-r)$ gives the same bound for $\Kadj$, since $(\Kadj z)(t)=(\Kop\widetilde z)(T-t)$ and $\|\widetilde z\|_\infty=\|z\|_\infty$. Hence, in both cases,
\begin{equation}\label{eq:num_operator_continuity}
    |(\mathcal Lz)(t)-(\mathcal Lz)(s)|
    \le\frac{2\kappa}{1-\alpha}\|z\|_\infty|t-s|^{1-\alpha},
    \qquad s,t\in[0,T].
\end{equation}
For $t\in I_j$, the definition of $\widehat{\mathcal L}$ gives $(\widehat{\mathcal L}z)(t)=(\mathcal Lz)(\tau_j)$. Since $|t-\tau_j|\le \Delta t/2$, applying \eqref{eq:num_operator_continuity} and taking the supremum over $\|z\|_\infty\le1$ gives
\begin{equation}\label{eq:num_operator_consistency}
    \|\widehat{\mathcal L}-\mathcal L\|_{\mathrm{op}}
    \le\frac{2\kappa}{1-\alpha}(\Delta t/2)^{1-\alpha}
    \longrightarrow0.
\end{equation}

We next establish stability. Direct integration of the kernels gives
\begin{equation}\label{eq:num_operator_uniform_bound}
    \|\mathcal Lz\|_\infty
    \le\frac{\kappa T^{1-\alpha}}{1-\alpha}\|z\|_\infty.
\end{equation}
By \eqref{eq:num_operator_continuity} and \eqref{eq:num_operator_uniform_bound}, the family $\{\mathcal Lz:\|z\|_\infty\le1\}$ is equicontinuous and uniformly bounded on $[0,T]$. Arzel\`a--Ascoli therefore makes this family relatively compact in $C([0,T])$. Since uniform convergence implies convergence in $L^\infty(0,T)$, $\mathcal L$ is compact on $L^\infty(0,T)$.

To prove invertibility of $\eta\Id+\mathcal L$, let $z\in L^\infty(0,T)$ satisfy $(\eta\Id+\mathcal L)z=0$. Since $z\in L^2(0,T)$, the adjoint relation \eqref{eq:lem_power_identities_op_adjoint} gives
\[
    0=\langle z,(\eta\Id+\mathcal L)z\rangle
    =\eta\|z\|_2^2+\kappa Q_\alpha(z).
\]
Both terms are nonnegative by Proposition~\ref{prop:powerlaw_admissible}, so $\eta>0$ implies $z=0$. The Fredholm alternative \cite[Theorem~6.6(c)]{Brezis.11} states that an injective compact perturbation of the identity on a Banach space is surjective. Since $\mathcal L$ is compact, applying this result to $\Id+\eta^{-1}\mathcal L$ shows that $\eta\Id+\mathcal L$ is bijective. The bounded inverse theorem \cite[Corollary~2.7]{Brezis.11} then shows that $(\eta\Id+\mathcal L)^{-1}$ is bounded on $L^\infty(0,T)$.

We now transfer invertibility to the discrete operator. By \eqref{eq:num_operator_consistency}, for all sufficiently large $M$,
\[
    \|(\eta\Id+\mathcal L)^{-1}\|_{\mathrm{op}}
    \|\widehat{\mathcal L}-\mathcal L\|_{\mathrm{op}}<\frac12.
\]
Using the factorization
\begin{equation}\label{eq:app_factorization}
    \eta\Id+\widehat{\mathcal L}
    =(\eta\Id+\mathcal L)
      \bigl[\Id+(\eta\Id+\mathcal L)^{-1}(\widehat{\mathcal L}-\mathcal L)\bigr],
\end{equation}
the Neumann-series theorem \cite[Theorem~2.14]{Kress.14} shows that the operator in brackets is invertible, with inverse norm at most $2$. Inverting \eqref{eq:app_factorization} and using the submultiplicativity of the operator norm therefore gives
\begin{equation}\label{eq:num_discrete_stability}
    \|(\eta\Id+\widehat{\mathcal L})^{-1}\|_{\mathrm{op}}
    \le2\|(\eta\Id+\mathcal L)^{-1}\|_{\mathrm{op}}.
\end{equation}

Let $z_\eta:=(\eta\Id+\mathcal L)^{-1}1$ and $\widehat z_\eta:=(\eta\Id+\widehat{\mathcal L})^{-1}1$. By uniqueness in $L^2(0,T)$, $z_\eta$ agrees with $r_\eta$ or $s_\eta$ in \eqref{eq:regularized_unit_rhs_profiles}. The discrete equation forces $\widehat z_\eta$ to be constant on each cell, and its coefficients give the unique solution of the corresponding system in \eqref{eq:num_profile_systems}. Subtracting the continuous and discrete equations gives
\[
    (\eta\Id+\widehat{\mathcal L})(\widehat z_\eta-z_\eta)=(\eta\Id+\mathcal L)z_\eta-(\eta\Id+\widehat{\mathcal L})z_\eta=(\mathcal L-\widehat{\mathcal L})z_\eta.
\]
Combining \eqref{eq:num_operator_consistency} and \eqref{eq:num_discrete_stability}, we obtain
\[
    \|\widehat z_\eta-z_\eta\|_\infty
    \le2\|(\eta\Id+\mathcal L)^{-1}\|_{\mathrm{op}}
        \|\widehat{\mathcal L}-\mathcal L\|_{\mathrm{op}}
        \|z_\eta\|_\infty
    =O((\Delta t)^{1-\alpha}).
\]

It remains to normalize the profiles. Since $z_\eta$ agrees with $r_\eta$ or $s_\eta$ in \eqref{eq:regularized_unit_rhs_profiles}, the positive normalization \eqref{eq:app_positive_normalization} gives
\[
    \int_0^T z_\eta(t)\,dt>0.
\]
Moreover,
\[
    \left|\int_0^T\bigl(\widehat z_\eta(t)-z_\eta(t)\bigr)\,dt\right|\le T\|\widehat z_\eta-z_\eta\|_\infty\longrightarrow0.
\]
Hence, for sufficiently large $M$,
\begin{equation}\label{eq:ineq_app_sum_int}
    \int_0^T\widehat z_\eta(t)\,dt\ge\frac12\int_0^T z_\eta(t)\,dt>0.    
\end{equation}
This proves positivity of the normalization denominators. Therefore, using the triangle inequality and \eqref{eq:ineq_app_sum_int}, we obtain
\begin{align*}
    \left\|\frac{\widehat z_\eta}{\int_0^T\widehat z_\eta(t)\,dt}-\frac{z_\eta}{\int_0^T z_\eta(t)\,dt}\right\|_\infty
    \le\quad&\frac{2}{\int_0^T z_\eta(t)\,dt}\|\widehat z_\eta-z_\eta\|_\infty\\
    &+ \frac{2\|z_\eta\|_\infty}{\bigl(\int_0^T z_\eta(t)\,dt\bigr)^2}
        \left|\int_0^T\bigl(\widehat z_\eta(t)-z_\eta(t)\bigr)\,dt\right|
    =O((\Delta t)^{1-\alpha}).
\end{align*}
Applying this estimate to both profiles proves \eqref{eq:num_rate_convergence}.

Finally, for either choice of $h_\eta$ in \eqref{eq:regularized_profile_notation} and its discrete approximation $\widehat h_\eta$,
\[
    \sup_{0\le t\le T}\left|\int_t^T\bigl(\widehat h_\eta(s)-h_\eta(s)\bigr)\,ds\right|\le T\|\widehat h_\eta-h_\eta\|_\infty.
\]
Using the parameter choices in \eqref{eq:component_definitions} therefore proves \eqref{eq:num_inventory_convergence}.
\end{proof}

\section{Proofs for Section~\ref{sec:regularization_numerical_comparison}}
\label{app:proof_sec_regularization_comparison}

\begin{proof}[Proof of Corollary~\ref{cor:cost_dirac_exact_rescalings}]
The definitions in \eqref{eq:component_definitions} give, for every $t\in[0,T]$,
\begin{align*}
    V_{\frac{(N+1)\eps}{2N}}^{\mathrm C}(t)&=\int_t^T\mathfrak f_{(1+N^{-1})\eps}(s)\,ds=V_\eps^{\mathrm D}(t),\\
    W_{\frac{\eps}{2N}}^{\mathrm C}(t)&=\int_t^T\mathfrak g_\eps(s)\,ds=W_\eps^{\mathrm D}(t).\qedhere
\end{align*}
\end{proof}

\begin{proof}[Proof of Proposition~\ref{prop:comparison_deviation_sandwich}]
For $\eta>0$, define the time-reversed cumulative profile
\begin{equation}\label{eq:comparison_cumulative_profile}
    \mathfrak G_\eta(x):=\int_{T-x}^T\mathfrak g_\eta(s)\,ds,\qquad x\in[0,T].
\end{equation}
By \eqref{eq:regularized_deviation_equation} and \eqref{eq:component_definitions},
\begin{equation}\label{eq:comparison_cumulative_components}
    \mathfrak G_\eta(0)=0,\qquad \mathfrak G_\eta(T)=1,\qquad W_\eps^{\mathrm C}(t)=\mathfrak G_{2N\eps}(T-t),\qquad W_\eps^{\mathrm D}(t)=\mathfrak G_\eps(T-t).
\end{equation}

By Theorem~\ref{thm:regularized_equilibrium}, $\mathfrak g_\eta$ is continuous and strictly positive on $[0,T]$. With $c=(\Gamma(1-\alpha)/\eta)^{1/(1-\alpha)}$ as defined in the proof of Lemma~\ref{lem:reg_normalized_profiles}, differentiating \eqref{eq:comparison_cumulative_profile} and then the representation \eqref{eq:deviation_exponential_mixture} with $t=T-x$ under the integral sign gives, for $0<x<T$,
\begin{equation}\label{eq:comparison_cumulative_derivatives}
\begin{aligned}
    \mathfrak G_\eta'(x)&=\mathfrak g_\eta(T-x)>0,\\
    \mathfrak G_\eta''(x)&=-c\mathfrak g_\eta(T)\int_0^\infty r e^{-cxr}\varpi_\alpha(r)\,dr<0.
\end{aligned}
\end{equation}
The second inequality uses $c>0$, the positive endpoint value \eqref{eq:endpoint_value}, and the strict positivity of the density in \eqref{eq:deviation_mixture_density}. Differentiation under the integral is justified by dominated convergence locally for $x>0$: near zero, $r\varpi_\alpha(r)=O(r^{1-\alpha})$, while the exponential factor gives an integrable bound at infinity. Thus $\mathfrak G_\eta$ is strictly increasing and strictly concave. Since its endpoint values are zero and one, it lies strictly above the chord joining them:
\begin{equation}\label{eq:comparison_cumulative_chord}
    \mathfrak G_\eta(x)>\frac{x}{T},\qquad 0<x<T.
\end{equation}
Taking $\eta=2N\eps$ and $x=T-t$ in \eqref{eq:comparison_cumulative_chord}, and using \eqref{eq:comparison_cumulative_components}, proves the first inequality in \eqref{eq:comparison_deviation_sandwich}.

We now show that, for every fixed $x\in(0,T)$, the map $\eta\mapsto\mathfrak G_\eta(x)$ is strictly decreasing on $(0,\infty)$. Setting $t=T-x$ and substituting $y=T-s$ in the adjoint integral in \eqref{eq:regularized_deviation_equation}, then using \eqref{eq:comparison_cumulative_derivatives}, gives
\begin{equation}\label{eq:constant_int_Eq}
    \eta\mathfrak G_\eta'(x)+\int_0^x(x-y)^{-\alpha}\mathfrak G_\eta'(y)\,dy\quad\text{is constant a.e. on }[0,T].
\end{equation}
Since $\mathfrak G_\eta'(x)=\mathfrak g_\eta(T-x)$ is continuous and the kernel $r^{-\alpha}$ is integrable on $(0,T)$, both terms in \eqref{eq:constant_int_Eq} are continuous. Hence the equality holds for every $x\in[0,T]$.

We have $\mathfrak G_\eta\in C^1([0,T])\cap C^\infty((0,T))$. The first assertion follows from \eqref{eq:comparison_cumulative_derivatives} and continuity of $\mathfrak g_\eta$. The second follows from \eqref{eq:regularized_normalized_deviation}: the function $E_{1-\alpha,1}$ is entire, as stated in \cite[Section~2, eq.~(2.1)]{FrancescoMainardi2014DiscreteandContinuousDynamicalSystems-B}, and $x\mapsto x^{1-\alpha}$ is smooth for $x>0$.

To control the second derivative near zero, use \eqref{eq:comparison_cumulative_derivatives} and \eqref{eq:regularized_normalized_deviation}, and differentiate the defining series \eqref{eq:mittag-leffler-fcts} term by term for $x>0$. The identity $\Gamma(z+1)=z\Gamma(z)$ gives
\begin{equation}\label{eq:comparison_cumulative_second_derivative}
    \mathfrak G_\eta''(x)=\mathfrak g_\eta(T)\sum_{n=1}^\infty\frac{(-c^{1-\alpha})^n x^{n(1-\alpha)-1}}{\Gamma(n(1-\alpha))}=-\frac{\mathfrak g_\eta(T)}{\eta}x^{-\alpha}+O(x^{1-2\alpha}),\qquad x\downarrow0,
\end{equation}
where we used $c^{1-\alpha}=\Gamma(1-\alpha)/\eta$. Termwise differentiation is justified by uniform convergence of the differentiated series for $x\in(0,T)$. Since $1-\alpha>0$, \eqref{eq:comparison_cumulative_second_derivative} implies $\mathfrak G_\eta''(x)=O(x^{-\alpha})$. This bound is integrable near zero, and the series gives smoothness near every positive $x$, including $T$. Hence $\mathfrak G_\eta''\in L^1(0,T)$. Applying the fundamental theorem of calculus on $[\delta,y]$ and letting $\delta\downarrow0$, using continuity of $\mathfrak G_\eta'$ at zero, gives
\begin{equation}\label{eq:comparison_cumulative_fundamental}
    \mathfrak G_\eta'(y)=\mathfrak G_\eta'(0)+\int_0^y\mathfrak G_\eta''(r)\,dr,\qquad y\in[0,T].
\end{equation}
In particular, $\mathfrak G_\eta'$ is absolutely continuous.

We now differentiate \eqref{eq:constant_int_Eq}. To handle its integral term, substitute \eqref{eq:comparison_cumulative_fundamental} and apply Fubini's theorem:
\begin{equation}\label{eq:comparison_cumulative_integral}
\begin{aligned}
    \int_0^x(x-y)^{-\alpha}\mathfrak G_\eta'(y)\,dy
    &=\frac{x^{1-\alpha}}{1-\alpha}\mathfrak G_\eta'(0)+\int_0^x\mathfrak G_\eta''(r)\int_r^x(x-y)^{-\alpha}\,dy\,dr\\
    &=\frac{x^{1-\alpha}}{1-\alpha}\mathfrak G_\eta'(0)+\frac1{1-\alpha}\int_0^x(x-r)^{1-\alpha}\mathfrak G_\eta''(r)\,dr.
\end{aligned}
\end{equation}
Fubini applies because $\mathfrak G_\eta''\in L^1(0,T)$ and the inner integral is bounded by $T^{1-\alpha}/(1-\alpha)$. Differentiating \eqref{eq:comparison_cumulative_integral} gives
\begin{equation}\label{eq:comparison_cumulative_integral_derivative}
    \frac{d}{dx}\int_0^x(x-y)^{-\alpha}\mathfrak G_\eta'(y)\,dy=x^{-\alpha}\mathfrak G_\eta'(0)+\int_0^x(x-r)^{-\alpha}\mathfrak G_\eta''(r)\,dr,\qquad 0<x<T.
\end{equation}
There is no upper boundary contribution from the integral in \eqref{eq:comparison_cumulative_integral}, since $(x-r)^{1-\alpha}$ vanishes at $r=x$. Differentiation is justified by splitting the integral away from $r=x$ and near $r=x$: on the first part, $\mathfrak G_\eta''$ is integrable and the kernel is smooth in $x$; on the second, $\mathfrak G_\eta''$ is smooth and the differentiated kernel $(x-r)^{-\alpha}$ is integrable.

Using \eqref{eq:comparison_cumulative_integral_derivative} to differentiate \eqref{eq:constant_int_Eq}, whose right-hand side is constant, yields
\begin{equation}\label{eq:comparison_cumulative_equation}
    \eta\mathfrak G_\eta''(x)+\mathscr D_\alpha\mathfrak G_\eta(x)=0,\qquad \mathscr D_\alpha h(x):=x^{-\alpha}h'(0)+\int_0^x(x-y)^{-\alpha}h''(y)\,dy,
\end{equation}
for $0<x<T$.

Fix $0<\mu<\nu$ and set $h:=\mathfrak G_\nu-\mathfrak G_\mu$. Subtracting \eqref{eq:comparison_cumulative_equation} at $\eta=\mu$ from the same equation at $\eta=\nu$ and collecting the second-derivative terms gives
\begin{equation}\label{eq:comparison_cumulative_difference}
    \nu h''+\mathscr D_\alpha h=-(\nu-\mu)\mathfrak G_\mu''>0,\qquad h(0)=h(T)=0.
\end{equation}
The strict inequality follows from \eqref{eq:comparison_cumulative_derivatives}, and the boundary values follow from \eqref{eq:comparison_cumulative_components}. Suppose that $h$ is nonnegative somewhere in $(0,T)$. By continuity and its zero boundary values, $h$ attains a nonnegative global maximum at an interior point $x$, where $h'(x)=0$ and $h''(x)\le0$. We show that $\mathscr D_\alpha h(x)\le0$, contradicting \eqref{eq:comparison_cumulative_difference}.

Using the definition of $\mathscr D_\alpha$ in \eqref{eq:comparison_cumulative_equation}, truncate its integral at $x-\delta$, where $0<\delta<x$. Two integrations by parts give
\begin{equation}\label{eq:comparison_cumulative_ibp}
\begin{aligned}
    x^{-\alpha}h'(0)+\int_0^{x-\delta}\frac{h''(y)}{(x-y)^\alpha}\,dy
    &=\frac{h'(x-\delta)}{\delta^\alpha}-\alpha\int_0^{x-\delta}\frac{h'(y)}{(x-y)^{1+\alpha}}\,dy\\
    &=\frac{h'(x-\delta)}{\delta^\alpha}+\frac{\alpha(h(x)-h(x-\delta))}{\delta^{1+\alpha}}-\frac{\alpha h(x)}{x^{1+\alpha}}\\
    &\quad-\alpha(1+\alpha)\int_0^{x-\delta}\frac{h(x)-h(y)}{(x-y)^{2+\alpha}}\,dy.
\end{aligned}
\end{equation}
The lower boundary term in the first integration cancels $x^{-\alpha}h'(0)$. For the second integration, we use $h'(y)=-\frac{d}{dy}(h(x)-h(y))$ and $h(0)=0$. The behavior at zero is controlled by \eqref{eq:comparison_cumulative_second_derivative}, which gives $h''(y)=O(y^{-\alpha})$. At the upper endpoint, Taylor's formula and $h'(x)=0$ give
\begin{equation}\label{eq:comparison_cumulative_taylor}
    h'(x-\delta)=O(\delta),\qquad h(x)-h(x-\delta)=O(\delta^2).
\end{equation}
By \eqref{eq:comparison_cumulative_taylor}, the first two terms in the final expression in \eqref{eq:comparison_cumulative_ibp} tend to zero as $\delta\downarrow0$, and its final integrand is $O((x-y)^{-\alpha})$ near $y=x$. Passing to the limit in \eqref{eq:comparison_cumulative_ibp} therefore yields
\begin{equation}\label{eq:comparison_cumulative_maximum}
    \mathscr D_\alpha h(x)=-\frac{\alpha h(x)}{x^{1+\alpha}}-\alpha(1+\alpha)\int_0^x\frac{h(x)-h(y)}{(x-y)^{2+\alpha}}\,dy\le0.
\end{equation}
The inequality in \eqref{eq:comparison_cumulative_maximum} follows from $h(x)\ge0$ and $h(x)\ge h(y)$ for every $y\in[0,x]$. Together with $h''(x)\le0$, it contradicts \eqref{eq:comparison_cumulative_difference}. Hence
\begin{equation}\label{eq:comparison_cumulative_monotonicity}
    \mathfrak G_\nu(x)<\mathfrak G_\mu(x),\qquad 0<\mu<\nu,\quad 0<x<T.
\end{equation}

It remains to compare with the unregularized profile. Lemma~\ref{lem:reg_normalized_profile_convergence} and the continuity estimate \eqref{eq:reg_cumulative_energy_bound}, together with the unit-mass normalizations and the formula for $\psi_\alpha$ in \eqref{eq:powerlaw_basis_functions}, give
\begin{equation}\label{eq:comparison_cumulative_limit}
    \mathfrak G_\eta(x)=1-\int_0^{T-x}\mathfrak g_\eta(s)\,ds\longrightarrow1-\int_0^{T-x}\psi_\alpha(s)\,ds=\left(\frac{x}{T}\right)^\alpha,\qquad \eta\downarrow0.
\end{equation}
For fixed $\eta>0$, \eqref{eq:comparison_cumulative_monotonicity} gives $\mathfrak G_\eta(x)<\mathfrak G_{\eta/2}(x)<\mathfrak G_\mu(x)$ whenever $0<\mu<\eta/2$. Letting $\mu\downarrow0$ and using \eqref{eq:comparison_cumulative_limit} gives $\mathfrak G_\eta(x)<\mathfrak G_{\eta/2}(x)\le(x/T)^\alpha$. Combining this bound with \eqref{eq:comparison_cumulative_chord} and \eqref{eq:comparison_cumulative_monotonicity} yields
\[
    \frac{x}{T}<\mathfrak G_{2N\eps}(x)<\mathfrak G_\eps(x)<\left(\frac{x}{T}\right)^\alpha,\qquad 0<x<T.
\]
Substituting $x=T-t$ and using \eqref{eq:comparison_cumulative_components} and the expression for $W_0$ in \eqref{eq:comparison_limiting_inventories} proves \eqref{eq:comparison_deviation_sandwich}.

For $1\le p<\infty$, \eqref{eq:comparison_deviation_sandwich} gives $0<W_0-W_\eps^{\mathrm D}<W_0-W_\eps^{\mathrm C}$ on $(0,T)$. Raising these errors to the power $p$ and integrating proves the strict $L^p$ comparison. For $p=\infty$, the smaller error is continuous, positive in $(0,T)$, and zero at both endpoints. It therefore attains its positive maximum at an interior point, where \eqref{eq:comparison_deviation_sandwich} shows that the larger error is strictly greater. This proves the strict sup-norm comparison.
\end{proof}

\begin{proof}[Proof of Proposition~\ref{prop:comparison_L2_rates}]
We treat the two profiles together, using $\mathcal L,h_\eta,h_0$ from \eqref{eq:regularized_profile_notation}. Lemma~\ref{lem:wellposedness_interaction}\ref{lem:wellposedness_interaction_L2} gives boundedness of these operators on $L^2(0,T)$ and the inclusion $L^2(0,T)\subseteq\cD_\alpha$. By the adjoint relation \eqref{eq:lem_power_identities_op_adjoint} and Proposition~\ref{prop:powerlaw_admissible},
\begin{equation}\label{eq:comparison_rate_operator_positivity}
    \langle z,(\Kop+N^{-1}\Kadj)z\rangle=(1+N^{-1})Q_\alpha(z)>0,\qquad \langle z,\Kadj z\rangle=Q_\alpha(z)>0
\end{equation}
for every nonzero $z\in L^2(0,T)$.

Assume first that $h_0\in L^2(0,T)$. We show that $\eta\mapsto\|h_\eta-h_0\|_2$ is strictly increasing, then determine when this integrability condition holds. The normalized equations \eqref{eq:regularized_normalized_average}--\eqref{eq:regularized_deviation_equation}, the identities \eqref{eq:phi_constant_identity}--\eqref{eq:psi_adjoint_constant_identity}, and the normalizations \eqref{eq:mass_phi_psi} give constants $m_\eta,m_0\in\R$ such that
\begin{equation}\label{eq:comparison_rate_normalized_equations}
    (\eta\Id+\mathcal L)h_\eta=m_\eta,\qquad \mathcal Lh_0=m_0,\qquad \int_0^T h_\eta(t)\,dt=\int_0^T h_0(t)\,dt=1.
\end{equation}
Set $e_\eta:=h_\eta-h_0$. Subtracting the two operator equations in \eqref{eq:comparison_rate_normalized_equations} and dividing by $\eta$ yields
\begin{equation}\label{eq:comparison_rate_error_equation}
    \mathcal L(e_\eta/\eta)=\frac{m_\eta-m_0}{\eta}-h_\eta,\qquad \int_0^T e_\eta(t)\,dt=0.
\end{equation}
For $0<a<b$, let $z:=e_a/a-e_b/b$. Subtracting \eqref{eq:comparison_rate_error_equation} at $\eta=b$ from the same equation at $\eta=a$, and using $h_a-h_b=e_a-e_b$, gives
\[
    \mathcal Lz=\frac{m_a-m_0}{a}-\frac{m_b-m_0}{b}-(e_a-e_b).
\]
Since $z$ has integral zero by \eqref{eq:comparison_rate_error_equation}, taking the inner product with $z$ eliminates the constant terms. Using \eqref{eq:comparison_rate_operator_positivity}, we obtain
\begin{equation}\label{eq:comparison_rate_difference_pairing}
    0\le\langle z,\mathcal Lz\rangle=-\langle e_a/a-e_b/b,e_a-e_b\rangle.
\end{equation}
Expanding \eqref{eq:comparison_rate_difference_pairing}, multiplying by $ab$, and applying Cauchy--Schwarz gives
\begin{equation}\label{eq:comparison_rate_error_inequality}
    b\|e_a\|_2^2+a\|e_b\|_2^2\le(a+b)\langle e_a,e_b\rangle\le(a+b)\|e_a\|_2\|e_b\|_2.
\end{equation}
Rearranging \eqref{eq:comparison_rate_error_inequality} and factoring gives
\[
    (\|e_a\|_2-\|e_b\|_2)(b\|e_a\|_2-a\|e_b\|_2)\le0.
\]
If $\|e_a\|_2>\|e_b\|_2$, both factors would be positive because $b>a$. Hence $\|e_a\|_2\le\|e_b\|_2$.

We now exclude equality. If $\|e_a\|_2=\|e_b\|_2$, equality holds throughout \eqref{eq:comparison_rate_error_inequality}, so \eqref{eq:comparison_rate_difference_pairing} gives $\langle z,\mathcal Lz\rangle=0$. Strict positivity in \eqref{eq:comparison_rate_operator_positivity} implies $z=0$, hence $e_a/a=e_b/b$. Taking norms and using $a\ne b$ shows that both errors are zero. However, $e_\eta=0$ is impossible for any $\eta>0$: setting $h_\eta=h_0$ in \eqref{eq:comparison_rate_normalized_equations} would give $\eta h_0=m_\eta-m_0$, whereas both limiting profiles in \eqref{eq:powerlaw_basis_functions} are nonconstant. Therefore,
\begin{equation}\label{eq:comparison_rate_error_monotonicity}
    \|h_a-h_0\|_2<\|h_b-h_0\|_2,\qquad 0<a<b.
\end{equation}
Applying \eqref{eq:comparison_rate_error_monotonicity} with $(a,b)=((1+N^{-1})\eps,2\eps)$ for the average profile and $(a,b)=(\eps,2N\eps)$ for the deviation profile proves the stated comparisons whenever the corresponding limiting profile belongs to $L^2(0,T)$.

To identify the thresholds, the explicit formula \eqref{eq:powerlaw_basis_functions} gives
\[
    \psi_\alpha\in L^2(0,T)\quad\Longleftrightarrow\quad2(\alpha-1)>-1\quad\Longleftrightarrow\quad\alpha>\frac12.
\]
For $\phi_{\alpha,\sigma}$, the endpoint powers give square integrability precisely when $\sigma<1/2$ and $1-\alpha-\sigma<1/2$. The ratio in \eqref{eq:sigma_equation_equilibria} is strictly decreasing in $\sigma$, as shown in Appendix~\ref{app:equilibrium_powerlaw_identities}, and equals one at $\sigma=(1-\alpha)/2$. Since its value at the chosen $\sigma$ is $N^{-1}<1$, we have
\[
    \sigma>\frac{1-\alpha}{2},\qquad 0<1-\alpha-\sigma<\sigma.
\]
Thus $\phi_{\alpha,\sigma}\in L^2(0,T)$ if and only if $\sigma<1/2$. Expanding \eqref{eq:sigma_equation_equilibria}, subtracting $\cos(\pi\alpha)$, and dividing by $\sin(\pi\alpha)>0$ gives
\[
    \cot(\pi\sigma)=\frac{N^{-1}-\cos(\pi\alpha)}{\sin(\pi\alpha)}.
\]
Since $\sigma\in(0,1)$, the left-hand side is positive exactly when $\sigma<1/2$. The denominator is positive, and cosine is strictly decreasing on $(0,\pi)$, so
\[
    \sigma<\frac12\quad\Longleftrightarrow\quad N^{-1}>\cos(\pi\alpha)\quad\Longleftrightarrow\quad\alpha>\frac1\pi\arccos(N^{-1})=\alpha_c(N).
\]
At either threshold, the square of the corresponding limiting profile has a nonintegrable reciprocal singularity at an endpoint; below that threshold it is also nonintegrable. Every regularized profile belongs to $L^2(0,T)$ by Theorem~\ref{thm:regularized_equilibrium}. If its difference from a limiting profile outside $L^2(0,T)$ were in $L^2(0,T)$, subtracting that difference from the regularized profile would place the limiting profile in $L^2(0,T)$ as well. This contradiction proves that both displayed errors for the corresponding component have infinite $L^2$ norm at or below its threshold.
\end{proof}

\section{Details for Section~\ref{sec:ow_powerlaw_numerical_comparison}}
\label{app:ow_powerlaw_comparison_details}

We derive the kernel calibration in \eqref{eq:ow_kernel_calibration} and give the OW inventory components used in \eqref{eq:ow_inventory_decomposition}.

\subsection{Calibration formulas}\label{app:ow_powerlaw_comparison_calibration_formulas}

For the kernels in Section~\ref{sec:ow_powerlaw_numerical_comparison}, direct integration in \eqref{eq:ow_kernel_moments} gives
\begin{equation}\label{eq:ow_appendix_kernel_moments}
\begin{aligned}
    M_{K_\alpha}&=\frac{T^{1-\alpha}}{1-\alpha},
    &m_{K_\alpha}&=T\frac{1-\alpha}{2-\alpha},\\
    M_{K_{\mathrm{OW}}}&=\lambda_{\mathrm{OW}}\frac{1-e^{-\rho T}}{\rho},
    &m_{K_{\mathrm{OW}}}&=\frac1\rho-\frac{T}{e^{\rho T}-1}.
\end{aligned}
\end{equation}
Equating the mean lags and then the masses in \eqref{eq:ow_appendix_kernel_moments} yields \eqref{eq:ow_kernel_calibration}. To establish uniqueness, differentiate the exponential mean lag with respect to $\rho$:
\begin{equation}\label{eq:ow_mean_lag_derivative}
    \frac{d}{d\rho}\left(\frac1\rho-\frac{T}{e^{\rho T}-1}\right)
    =-\frac1{\rho^2}+\frac{T^2}{4\sinh^2(\rho T/2)}<0,
\end{equation}
where the inequality follows from $\sinh y>y$ for $y>0$. Moreover,
\[
    \lim_{\rho\downarrow0}\left(\frac1\rho-\frac{T}{e^{\rho T}-1}\right)=\frac T2,
    \qquad
    \lim_{\rho\to\infty}\left(\frac1\rho-\frac{T}{e^{\rho T}-1}\right)=0.
\]
Since $0<\alpha<1$, the target mean lag $T(1-\alpha)/(2-\alpha)$ lies strictly between $0$ and $T/2$. Continuity and \eqref{eq:ow_mean_lag_derivative} therefore give a unique $\rho>0$. The mass condition in \eqref{eq:ow_kernel_calibration} then determines a unique $\lambda_{\mathrm{OW}}>0$.

To obtain the TWAP cost identity \eqref{eq:ow_twap_impact_comparison}, substitute $u_t^i=x^i/T$ and $\bar u_t=\bar x/T$ into the transient-impact term of \eqref{eq:objective_def}. For either kernel $G$, the substitution $r=t-s$ and Fubini's theorem give
\begin{equation}\label{eq:ow_twap_cost_derivation}
\begin{aligned}
    \int_0^T\frac{x^i}{T}\int_0^t G(t-s)\frac{\bar x}{T}\,ds\,dt
    &=\frac{x^i\bar x}{T^2}\int_0^T\int_0^t G(r)\,dr\,dt\\
    &=\frac{x^i\bar x}{T^2}\int_0^T(T-r)G(r)\,dr
    =\frac{x^i\bar x}{T^2}M_G(T-m_G).
\end{aligned}
\end{equation}
Fubini applies because $G\in L^1(0,T)$. The final equality uses \eqref{eq:ow_kernel_moments}, so matching the two moments gives the same transient-impact cost for each trader. TWAP inventories are continuous at the endpoints and hence incur no block costs.

\subsection{OW inventory components}\label{app:ow_inventory_components}

The impact in \cite{CampbellNutz2026} is driven by aggregate order flow. Thus the impact coefficient $\lambda$ and decay rate $\beta$ in that reference correspond to $\lambda_{\mathrm{OW}}/N$ and $\rho$, respectively, under our average-order-flow convention. With this substitution, \cite[Theorem~4.5]{CampbellNutz2026} prescribes the additional endpoint costs
\begin{equation}\label{eq:ow_endpoint_block_costs}
    \frac{\lambda_{\mathrm{OW}}(N-1)}{4N}(\Delta X_0^{i,\mathrm{OW}})^2
    +\frac{\lambda_{\mathrm{OW}}}{4N}(\Delta X_T^{i,\mathrm{OW}})^2,
\end{equation}
where $\Delta X_t^{i,\mathrm{OW}}:=X_t^{i,\mathrm{OW}}-X_{t-}^{i,\mathrm{OW}}$ denotes the jump of an OW inventory path and $X_{0-}^{i,\mathrm{OW}}=x^i$. The factors $1/4$ in \eqref{eq:ow_endpoint_block_costs} include the factor $1/2$ in the block-cost definition of \cite[eq.~(5)]{CampbellNutz2026}.

The same theorem gives the decomposition \eqref{eq:ow_inventory_decomposition}. Rewriting its average component by dividing numerator and denominator by $e^{\rho(N+1)T/(N-1)}$ and collecting terms yields
\begin{equation}\label{eq:ow_average_component_explicit}
    V_{\mathrm{OW}}(t)
    =\frac{N\left[(N+1)\rho(T-t)+2\left(1-e^{-\rho\frac{N+1}{N-1}(T-t)}\right)\right]}
    {N\left[(N+1)(\rho T+1)+2\right]-(N-1)e^{-\rho\frac{N+1}{N-1}T}},
    \qquad t\in[0,T].
\end{equation}
The deviation component is
\begin{equation}\label{eq:ow_deviation_component_explicit}
    W_{\mathrm{OW}}(t)=1-\frac{\rho t}{1+\rho T},\qquad 0\le t<T,
    \qquad W_{\mathrm{OW}}(T)=0.
\end{equation}
As in Section~\ref{sec:ow_powerlaw_numerical_comparison}, values at $0$ are taken after the initial block, with $V_{\mathrm{OW}}(0-)=W_{\mathrm{OW}}(0-)=1$.

Equation~\eqref{eq:ow_average_component_explicit} gives $0<V_{\mathrm{OW}}(0)<1$ and $V_{\mathrm{OW}}(T-)=V_{\mathrm{OW}}(T)=0$. Equation~\eqref{eq:ow_deviation_component_explicit} gives $W_{\mathrm{OW}}(0)=1$ and $W_{\mathrm{OW}}(T-)=1/(1+\rho T)$. Thus the average component has only an initial block, and the deviation component has only a terminal block.

For the parameters in \eqref{eq:ow_calibrated_parameters}, the normalized initial and terminal block sizes are approximately $0.245$ and $0.255$, respectively. Differentiating \eqref{eq:ow_average_component_explicit} shows that the continuous rate $-V_{\mathrm{OW}}'(t)$ increases from approximately $0.716$ to $0.870$, below the TWAP rate $1/T=1$. Hence the initial block creates the inventory lead over TWAP, and subsequent continuous trading reduces that lead to zero at $T$.

For the deviation components, \eqref{eq:ow_deviation_component_explicit} and \eqref{eq:comparison_limiting_inventories} give
\[
    W_{\mathrm{OW}}(t)-L(t)=\frac{t}{T(1+\rho T)}>0,
    \qquad
    W_0(t)=\left(\frac{T-t}{T}\right)^\alpha>\frac{T-t}{T}=L(t),
    \qquad 0<t<T.
\]
The power-law average component behaves differently near $T$. Integrating the endpoint behavior of $\phi_{\alpha,\sigma}$ in \eqref{eq:powerlaw_basis_functions}, using \eqref{eq:comparison_limiting_inventories}, gives
\begin{equation}\label{eq:ow_comparison_powerlaw_tail}
    V_0(t)\sim\frac{((T-t)/T)^{\alpha+\sigma}}{(\alpha+\sigma)B(1-\sigma,\alpha+\sigma)},
    \qquad t\uparrow T.
\end{equation}
Since $\sigma\in(0,1-\alpha)$ by Theorem~\ref{thm:hard_equilibrium_explicit}, \eqref{eq:ow_comparison_powerlaw_tail} implies $V_0(t)/L(t)\to\infty$. In particular, $V_0(t)>L(t)$ sufficiently close to $T$, as stated in Section~\ref{sec:ow_powerlaw_numerical_comparison}.

\bibliographystyle{abbrv}
\bibliography{stochfin.bib}

\end{document}